\documentclass[a4paper,fleqn]{cas-dc}
\usepackage{makecell}
\usepackage[english]{babel}
\usepackage{amsthm}
\usepackage{subfigure}
\usepackage{multirow}
\usepackage{graphicx}
\usepackage{float}
\usepackage{url}
\usepackage{cuted}
\usepackage{caption}
\usepackage{amssymb}
\usepackage{amsmath}
\usepackage{tikz}
\usepackage{algorithm}
\usepackage{algpseudocode}
\usepackage[numbers]{natbib}
\usepackage[titletoc,title]{appendix}
\usepackage{float}
\usepackage[section]{placeins}

\def\tsc#1{\csdef{#1}{\textsc{\lowercase{#1}}\xspace}}
\tsc{WGM}
\tsc{QE}

\begin{document}
\let\WriteBookmarks\relax
\def\floatpagepagefraction{1}
\def\textpagefraction{.001}

\title [mode = title]{QUBO Optimization Method for Fault Location in Distribution Networks and Application to Coherent Ising Machine}  
\shorttitle{QUBO Method for Distribution Network Fault Location}
\shortauthors{B. Wang et al.}
%

\author[1]{Baonan Wang}
\author[1]{Jiawei Lu }\corref{cor1}
\author[2]{Dan ZHANG}
\author[3]{Guodong CHEN}
\author[1]{Xiaoting YANG}
\author[4]{Jiangwei JU}
\author[4]{Yin MA}
\cortext[cor1]{Corresponding author}

\affiliation[1]{organization={Faculty of Artificial Intelligence},
            addressline={Shanghai University of Electric Power}, 
            city={Shanghai},
            postcode={201306}, 
            country={China}}
\affiliation[2]{organization={Institute of Logistics Science and Engineering},
            addressline={Shanghai Maritime University}, 
            city={Shanghai},
            postcode={201306}, 
            country={China}}
\affiliation[3]{organization={Shanghai Electric Group Transmission and Distribution Equipment Co., Ltd},
            city={Shanghai},
            postcode={200002}, 
            country={China}}
\affiliation[4]{organization={Beijing QBoson Quantum Technology Co., Ltd},
            city={Beijing},
            postcode={100020}, 
            country={China}}


\begin{abstract}
Accurate and rapid fault location in distribution networks is crucial for enhancing grid reliability and operational efficiency. However, the combinatorial optimization problem in large-scale systems poses significant computational challenges for traditional methods. This paper proposes a unified Quadratic Unconstrained Binary Optimization (QUBO) modeling paradigm that formulates fault location in distribution networks as a QUBO model, ensuring compatibility with exact mathematical solvers. Furthermore, to overcome the prohibitive computational complexity in large-scale distribution networks, this paper formally defines a novel, solver-agnostic Decoupled Optimization Model (DOM) and presents the workflow for its practical engineering deployment. DOM limits the potentially faulty sections to specific independent regions by dividing the distribution network structure into several independent regions and assigning priorities. This model achieves an architectural innovation that significantly reduces model complexity in terms of both variable scale and coupling strength. Experimental results demonstrate that DOM effectively enhances solvability in multi-section fault scenarios and exhibits superior robustness, fault-tolerance, and topological adaptability. Finally, to validate its solver-agnosticism across various solvers and algorithms in large-scale cases, the proposed DOM is tested using classical algorithms and a representative hardware platform, the Coherent Ising Machine (CIM). Tests show that distribution network cases with up to 906 nodes can be effectively mapped to a significantly reduced Q matrix containing only 249 decision variables. Furthermore, both the Gurobi solver and CIM maintain 100\% accuracy, demonstrating the scalability and solver-agnosticism of DOM in large-scale cases. This paper provides critical empirical support for the engineering deployment of large-scale distribution network fault location and offers a promising technical pathway for solving complex combinatorial optimization challenges in power systems.

\end{abstract}




\maketitle

\section{Introduction}
Fault location in distribution networks refers to the precise and rapid identification of fault locations within the distribution system. Delays in locating faults can escalate into more severe issues, including equipment damage, power system instability, regional outages, and threats to personal safety \cite{1}. As the critical interface between the power grid and end-users, the distribution network is characterized by broad geographical coverage, complex topology, and limited automation\cite{2,3,4}. In large-scale distribution network scenarios, the coupling among massive sections results in a combinatorial explosion of the search space, rendering traditional optimization and analytical methods ineffective. Specifically, traditional heuristic algorithms struggle to address these challenges, as their inherent randomness makes it difficult to guarantee both localization accuracy and computational efficiency. Therefore, developing a novel mathematical modeling framework that is compatible with high-performance exact solvers and capable of reducing model coupling is the key to enhancing the performance of fault location in practical engineering applications.

In this context, an optimization paradigm represented by the Quadratic Unconstrained Binary Optimization (QUBO) model has recently gained widespread attention in power system optimization. The primary advantage of QUBO model lies in its ability to map discrete state variables into an energy minimization landscape, enabling it to be directly resolved by exact mathematical solvers such as Gurobi and CPLEX. This approach effectively mitigates the issues of low localization efficiency and solution instability caused by the inherent randomness of traditional heuristic algorithms \cite{5}. Furthermore, the QUBO model is naturally compatible with quantum hardware-based solving platforms. Ref. \cite{6} proposed a QUBO formulation for optimal reconfiguration of distribution grids aimed at minimizing power losses. By converting topological connectivity constraints into penalty terms and leveraging the relationships between variables to simplify the loss expression, this paper successfully constructed a highly resource-efficient QUBO framework. Ref. \cite{7} formulated the complex optimal grid partitioning problem into a QUBO model. However, this paper revealed that as the network scale expands, the resulting strongly coupled mathematical structure significantly escalates the computational difficulty, thereby severely limiting the model's scalability in large-scale networks. Ref. \cite{8} proposed converting the mixed-integer linear programming (MILP) model of unit commitment into a QUBO model. By further integrating the alternating direction method of multipliers (ADMM) to construct a distributed coordination framework, this paper applied the framework to the highly complex unit commitment optimization. Ref. \cite{9} proposed an optimal resource allocation approach for power systems that integrates the QUBO model with the HHL algorithm. By leveraging the QUBO framework, this paper successfully mapped the discrete dispatch decisions of distributed energy resources into an energy minimization problem, effectively enhancing system resilience and restoration efficiency under complex constraints. Ref. \cite{10} proposed applying integer slack (IS) and binary expansion methods to transform the grid partitioning problem into a QUBO model, providing an effective approach for handling inequality constraints. Compared with traditional slack methods, this approach successfully avoids complex iterative processes. Ref. \cite{11} proposed formulating the optimal power flow problem—incorporating linear multiphase network modeling, discrete flexibility resources, renewable generation placement and sizing, and grid upgrade decisions—into a QUBO model, and provided a corresponding solution method.

However, with the evolution of modern power systems, the surge in power demand and the integration of renewable energy have led to increasingly complex operational scenarios, imposing higher requirements on computational power. For instance, Ref. \cite{12} proposed mapping probabilistic optimal power flow (POPF) into a multi-parametric linear program (MPLP), highlighting that direct mapping of the power grid into underlying optimization models without complexity reduction would result in prohibitive resource overhead and computational difficulty. Consequently, developing a QUBO modeling approach for distribution network fault location that is compatible with high-performance solvers while effectively reducing model complexity has become an urgent challenge. To address this, this paper proposes a QUBO-based modeling method for fault location in distribution networks and designs a complexity-reduction framework from the architectural level. Finally, the effectiveness of the proposed model and solution method is validated through the Coherent Ising Machine (CIM), a representative implementation platform. The main contributions of this paper are as follows:

(1) \textbf{A Unified QUBO Modeling Paradigm for Fault Location in Distribution Networks:} This paper proposes a systematic mapping method to transform the distribution network fault location problem into QUBO framework. This paradigm translates discrete fault identification into a rigorous mathematical optimization task, ensuring full compatibility with exact solvers such as Gurobi. By leveraging deterministic solving mechanisms, it effectively overcomes the inherent randomness and local optima traps of traditional heuristic algorithms, significantly enhancing localization accuracy and computational efficiency in complex scenarios.

(2) \textbf{Decoupled Optimization Model (DOM) for Fault Location in Distribution Networks:} This paper first proposed and formally defined DOM for fault location in distribution networks, which is a novel, solver-agnostic modeling paradigm. By partitioning the global fault search space into localized, independent sub-domains, DOM achieves an architectural innovation over traditional QUBO models. Its core advantages and features include: (i) Significant complexity reduction, involving both the number of decision variables and the matrix coupling strength; (ii) Enhanced solvability and stability in complex multi-section fault scenarios; (iii) Considerable robustness when the input number of faulty sections differs from the actual number; (iv) Superior fault-tolerance performance capable of handling distorted information; (v) Robust topological adaptability for distribution networks containing tie-switches. Since DOM mitigates mapping complexity at the fundamental modeling level, any classical algorithm or solver can benefit from it. The introduction of DOM effectively alleviates the contradiction between current hardware capacity and the demands of large-scale combinatorial optimization, paving a new pathway for real-time, precise fault location in complex engineering environments that balances versatility and efficiency.

(3) \textbf{Validation of DOM on Real Hardware:} Leveraging the Coherent Ising Machine (CIM) as a representative hardware platform, this paper conducts extensive real-hardware application tests on both small-scale and large-scale cases to validate the solver-agnosticism and scaling potential of the proposed DOM. The real-hardware results provide critical empirical support and an efficient technical implementation pathway for the engineering deployment of large-scale distribution network fault location.

The core content of each chapter in this paper is summarized below:

\textbf{Related work:} An analysis of existing fault location methods in distribution networks reveals their limitations, motivating the contributions of this paper.

\textbf{Mathematical modeling of fault location in distribution networks:} The fault location problem in distribution networks is mathematically formulated to support the subsequent development of the QUBO model.

\textbf{Optimization method for fault location in distribution network based on QUBO model:} A QUBO-based formulation is proposed for the fault location in distribution networks. Additionally, DOM is introduced to refine and extend the original formulation, with its construction procedure also provided.

\textbf{Performance evaluation of DOM:} Experiments are conducted on DOM across five dimensions—complexity reduction, multi-section fault applicability, robustness, fault-tolerance, and topological adaptability—to validate its superiority through comparison with the original QUBO model. Furthermore, a deployment-ready workflow is provided to bridge the gap between DOM modeling and practical engineering application.

\textbf{Implementation and validation of DOM via Coherent Ising Machine:} Real-hardware application tests of the CIM are conducted across small-scale and large-scale test cases to validate the potential of the proposed DOM (when implemented on the CIM platform) for scalability, solver-agnosticism and engineering deployability.

\textbf{Conclusion \& Prospect}: Concludes by summarizing the main contributions and outlining potential directions for future research.

\section{Related work}
In recent years, fault location in distribution networks has garnered significant attention for its effectiveness and accuracy. Existing research on fault section location methods primarily focuses on two categories: direct algorithms and intelligent algorithms.

\subsection{Fault location in distribution networks based on direct algorithms}
Direct algorithms were among the first methods used for fault location in distribution networks, delivering solutions through systematic computational steps without reliance on auxiliary tools or transformations, ensuring transparency.

Among direct algorithms, the matrix algorithm \cite{13,14}, a classical method, utilizes the fault matrix and network description matrix to represent fault information and node numbering. Faulty equipment is identified by comparing the state values of sections on either side of the feeder terminals. While the matrix algorithm is straightforward to model and achieves high fault identification accuracy, it lacks fault tolerance and is highly sensitive to distorted signals.

\subsection{Fault location in distribution networks based on artificial intelligence algorithms}

In addition to direct algorithms, researchers have also proposed utilizing intelligent algorithms to address fault location in distribution networks. These approaches can be broadly categorized into two main classes: Artificial intelligence (AI) algorithms and intelligent optimization algorithms.

AI algorithms simulate or implement intelligence, enabling computers to perform tasks typically requiring human cognition through data learning, reasoning, and decision-making. In current research on fault location in distribution networks using AI algorithms, Ref. \cite{15} employed a Convolutional Neural Network (CNN) for fault classification in a distribution network with distributed power supplies. The CNN extracted features from three-phase voltage and current signals under fault conditions to facilitate fault detection. Ref. \cite{16} evaluated the prediction accuracy, computation time, processor usage, and memory usage of a hybrid method combining discrete wavelet transform and neural networks in an IEEE 34-node system. Ref. \cite{17} introduced parameter-optimized variational mode decomposition to analyze electrical signals from the main transformer, using a compressed pixel matrix as input to a CNN. This hybrid approach enabled automated fault feature extraction. Additionally, Ref. \cite{18} implemented a Random Forest Regressor for real-time fault location detection, demonstrating robust generalization and improved accuracy with the enhanced model. Although the aforementioned AI algorithms yield satisfactory fault location results, they rely on extensive data training and parameter tuning, rendering them suboptimal in resource expenditure and solution efficiency.

\subsection{Fault location in distribution networks based on intelligent optimization algorithms}
In addition to AI algorithms, intelligent optimization algorithms have also been extensively studied. Intelligent optimization algorithms solve optimization problems through heuristic and metaheuristic principles, drawing inspiration from nature. These algorithms exhibit self-learning, self-adaptation, and global search capabilities.

In current research on fault location in distribution networks using intelligent optimization algorithms, Ref. \cite{19} introduced an artificial bee colony algorithm enhanced by the sticky bacteria algorithm for fault location in DC distribution networks. Ref. \cite{20} presents an improved binary Gaining–Sharing Knowledge (IBGSK) algorithm with a binary mutation operator for fault location in distribution networks. Numerical experiments show that, compared with the original GSK and 12 state-of-the-art metaheuristic algorithms, IBGSK converges faster and yields higher-quality, more robust solutions. Ref. \cite{21} proposed an enhanced Gray Wolf optimization algorithm with dynamically updated weights, demonstrating superior performance. Ref. \cite{22} designed a fault location process using the fruit fly optimization algorithm to identify optimal solutions, supported by a simulation model. Ref. \cite{23} incorporated chaos theory into the particle swarm algorithm, achieving precise fault location in distributed generation networks. Compared to traditional particle swarm and genetic algorithms, the chaotic particle swarm algorithm exhibited greater location efficiency and improved convergence. Ref. \cite{24} introduced a quantum ant colony algorithm for fault location in distribution networks by integrating the ant colony optimization (ACO) with quantum rotation gates. Ref. \cite{25} applies an improved cuckoo search (ICS) algorithm to fault location in distribution networks and shows that, compared with the original cuckoo search algorithm, an improved binary particle swarm optimization algorithm, and an adaptive genetic algorithm, ICS converges faster and achieves higher accuracy. 
Although the intelligent optimization algorithms in the aforementioned references are general-purpose and fault-tolerant, they face two key challenges. First, the fault location model is complex, and large-scale distribution network localization with multiple variables is inherently difficult. Second, the model relies on logical operations, and the algorithm's inherent randomness causes unstable fault identification, leading to misjudgments and reduced localization accuracy.

In summary, existing methods for fault location in distribution networks yield satisfactory results but struggle to meet the dual requirements of high accuracy and efficiency, particularly for large-scale networks. Addressing these challenges requires a reformulation of the problem and the introduction of new computational tools suitable for next-generation optimization paradigms.

\section{Mathematical modeling of fault location in distribution networks}
The traditional fault location principle in distribution networks operates as follows: First, a Feeder Terminal Unit (FTU) is installed at each node in the distribution network to collect current data. When a phase-to-phase short-circuit fault occurs in the system, the FTU transmits the collected data to the data acquisition and monitoring system, where the fault information is collated and analyzed. However, single-phase short-circuit ground faults are challenging to detect using the FTU due to the low current magnitude at the time of the fault. Finally, a location algorithm is invoked to achieve automated fault handling.

To facilitate the invocation of the location algorithm, the fault location problem must be transformed into a combinatorial optimization problem. This transformation involves three steps: Firstly, determine the mathematical representations of nodes and sections, which includes coding these elements. Then, define the intrinsic connection between sections and nodes by constructing the switching function. Finally, Formulate the fitness function using minimum set theory and approximation methods to optimize the fault location process.

\subsection{Encoding method}
The current data collected by the FTU at each node is compared with the preset rectified current, generating two binary-coded results. If the section i is faulty, its state ${x}_{i}$ is 1; if the section i is normal, its state ${x}_{i}$ is 0.

Since the integration of distributed power sources (DG) alters the direction of currents in the distribution network, it is essential to define the positive direction of power flow. In this context, the positive direction is defined as the flow of power from the system power source to distributed power sources or the end of the feeder. Let ${I}_{i}$  represent the current information collected by the node $i$ from the FTU. If the collected information indicates overcurrent and the fault current direction aligns with the positive direction, the fault is classified as a positive direction fault, and the node state ${I}_{i}$ is assigned a value of 1. Conversely, if the collected information indicates overcurrent but the fault current direction opposes the positive direction, the fault is classified as an negative direction fault, and the node state ${I}_{i}$ is assigned a value of -1. If the collected information is normal, the condition is classified as a non-fault state, and the node state ${I}_{i}$ is assigned a value of 0. The node coding method is expressed in Eq. (1):

\begin{equation}
{I}_{i}=\left\{\begin{matrix}1,
 & Positive \ Direction\  Fault\\-1,
 & Negative \ Direction\  Fault\\ 0,
 & Normal
\end{matrix}\right.
\end{equation}

\begin{figure}
\centering\includegraphics[width=\linewidth]{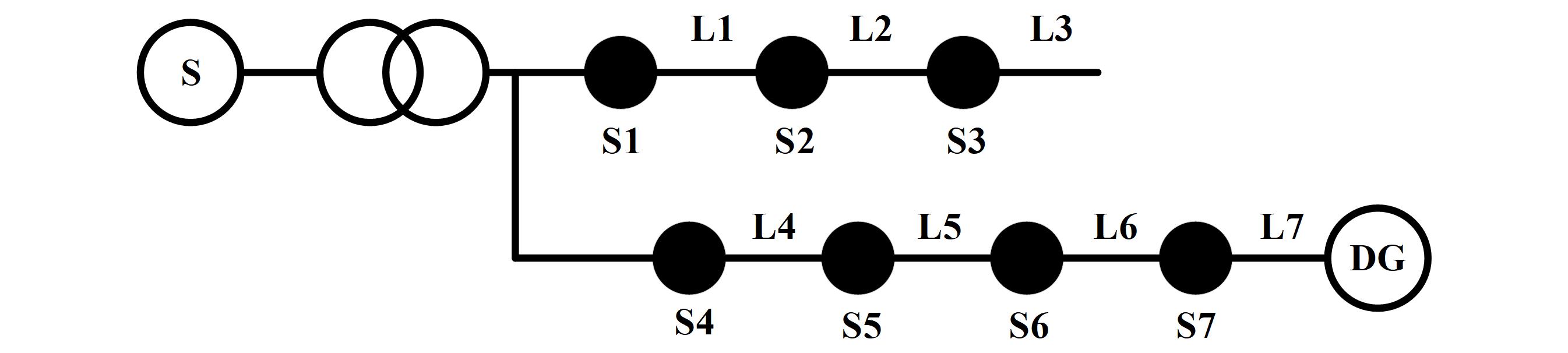}
\caption{Distribution network diagram of 7 nodes with distributed power.}
\end{figure}

As shown in Fig. 1, $S$ represents the main power supply, DG denotes the distributed power supply, ${S}_{1}$ to ${S}_{7}$ indicate the nodes equipped with FTUs, and ${L}_{1}$ to ${L}_{7}$ represent the feeder sections. If a fault occurs in section ${L}_{2}$, it is referred to as a single-section fault in ${L}_{2}$. According to the defined direction, the FTU upload information at points ${S}_{1}$ to ${S}_{7}$ is ${I}_{1}$ to ${I}_{7}$ which is [1, 1, 0, -1, -1, -1, -1]. If faults occur simultaneously in sections ${L}_{2}$ and ${L}_{6}$, it is referred to as a double-section fault in ${L}_{2}$ and ${L}_{6}$. In this case, the FTU upload information ${I}_{1}$ to ${I}_{7}$ is [1, 1, 0, 1, 1, 1, -1].

\subsection{Switching function}
The switching function defines the internal relationship between the section and the node in the distribution network. In a power distribution network with distributed power sources, the switching function is expressed as follows:

\begin{equation}
{I}_{i,up}(x)=\{\displaystyle\sum_{up}[{k}_{up}(1-\displaystyle\sum_{m}^{M}{x}_{m})]
\} \times \displaystyle\sum_{n}^{N}{x}_{n}
\end{equation}

\begin{equation}
{I}_{i,dw}(x)=\{\displaystyle\sum_{dw}[{k}_{dw}(1-\displaystyle\sum_{n}^{N}{x}_{n})]
\} \times \displaystyle\sum_{m}^{M}{x}_{m}
\end{equation}

\begin{equation}
{I}_{i}^{*}(x)={I}_{i,up}(x)-{I}_{i,dw}(x)
\end{equation}

In Eqs. (2)–(4), node ${S}_{i}$ serves as the demarcation point, The segment from the power source to node $Si$ is defined as the upstream, while the remainder corresponds to the downstream. $up$ representing the upstream power source; $dw$ representing the downstream power source, $\sum$ representing logical OR. ${I}_{i,up}(x)$ denotes the switching function in the upstream section; ${I}_{i,dw}(x)$ denotes the switching function in the downstream section; ${I}_{i}^{*}(x)$ denotes the overall switching function, which determined by both its upstream and downstream segments. ${x}_{m}$ denotes the state of the section ${L}_{m}$ between node ${S}_{i}$ and the upstream power source; ${x}_{n}$ denotes the state of the section ${L}_{n}$ between node ${S}_{i}$ and the downstream power source. $M$ denotes the total number of sections in upstream segment node ${S}_{i}$; $N$ denotes the total number of sections in downstream segment of node ${S}_{i}$. ${k}_{up}$ denotes the upstream power factor; ${k}_{dw}$ denotes the downstream power factor. These factors takes the value 1 when the power supply is connected and 0 when it is disconnected. The switching expectation value derived from the switching function must correspond to the actual state value uploaded by the FTU.

\subsection{Fitness function}
The fitness function for the fault location in distribution networks is as follows:

\begin{equation}
    F=\displaystyle\sum_{i=1}^{P}|{I}_{i}-{I}_{i}^{*}|+w\displaystyle\sum_{i=1}^{P}({x}_{i})
\end{equation}
where $P$ denotes the number of nodes in the distribution network, equivalent to the number of sections; ${I}_{i}$ represents the actual state encoded from the fault current information collected by the FTU using Eq. (1), serving as the algorithm's input data; ${I}_{i}^{*}$ is the desired state derived from the switching function i calculated in Eq. (4); $w$ is the weighting coefficient, set to 0.5. To prevent misjudgment due to one-value-multiple-solution issues during algorithm iteration, following the theory of minimum fault set, $\displaystyle\sum_{i=1}^{P}({x}_{i})$ is introduced, which is the sum of the states of all sections.

In summary, the fault location model is formulated as a binary combinatorial optimization problem:

\begin{equation}
\min F(x) \quad \text{s.t. } x = [x_1, x_2, \ldots, x_P]^{\mathrm{T}} \in \{0,1\}^P .
\end{equation}

where $x=[{x}_{1},{x}_{2}\cdot \cdot \cdot {x}_{P}]\in {\{0,1\}}^{P}$  represents the binary fault states of the $P$ sections as a vector of decision variables, and $F(x)$ denotes the objective fitness function.

\section{Optimization method for fault location in distribution networks based on QUBO model}

\subsection{QUBO model}
Since fault location in distribution networks is essentially a minimization-based combinatorial optimization problem containing only 0-1 binary variables, it is highly suitable for transformation into a Quadratic Unconstrained Binary Optimization (QUBO) model. The QUBO model addresses quadratic unconstrained binary optimization problems, necessitating the construction of an objective function specific to the QUBO framework. The expression defining the QUBO model is provided in Eq. (7):

\begin{equation}
    f(x) = \sum_{i=1}^{N} Q_{ii} x_{i} + \sum_{1 \le i < j \le N} Q_{ij} x_{i} x_{j}
\end{equation}

where $x$ is a 0-1 binary variable, ${Q}_{ii}$ and ${Q}_{ij}$ represent the primary and quadratic coefficients of the QUBO model, respectively. $N$ is the number of variables.

Since the squared form of the variable $x$ is simplified to its primary form during QUBO model construction ${x}_{i}^{2}={x}_{i}$, the model is expressed as follows\cite{11}:

\begin{equation}
    f(x)={X}^{T}QX
\end{equation}
where $X={[{x}_{1},{x}_{2}\cdots{x}_{N}]}^{T}$, $N$ denotes the number of 0-1 binary variables, $Q$ is the coefficient matrix of the QUBO model, composed of ${Q}_{ii}$ and ${Q}_{ij}$.

\subsection{QUBO model construction method for fault location in distribution networks}
The transformation of the fault location in distribution network problem into a QUBO model involves constructing the overall objective function using the switching functions of individual nodes. The final objective function is derived by reducing all terms to primary and quadratic forms, thereby enabling the construction of the QUBO model. The construction of the QUBO model is specifically divided into the following two steps:

\textbf{Step 1:} Construction of switching function for each node. From Eqs. (2)–(4), the switching function expressions include logical symbols, whereas Eq. (7) implies that the objective function may not contain such symbols. Meanwhile, the switching function in Eq. (4) is overly complex, which can significantly affect the accuracy and efficiency of the fault location. To construct an objective function of QUBO model compatible with quantum computer, also to simplify the switching function, this paper introduces an improved switching function. A distributed power casting coefficient, ${k}_{i}$, is introduced for node $i$. This coefficient represents the presence of DG access in the downstream section of node $i$ and is defined as follows:

\begin{equation}
{k}_{i}=1-\displaystyle\prod_{d=1}^{D}(1-{k}_{d})
\end{equation}
where ${k}_{d}$ denotes the grid-connection state of the d-th DG in the downstream section of node $i$, taking a value of 1 if connected to the distribution network and 0 otherwise; $D$ represents the total number of DGs in the downstream section of node $i$.

In this case, the new improved switching function is defined as follows:

\begin{equation}
    {I}_{i}^{*}(x)=\displaystyle\sum_{{n}_{2}\in {N}_{2}}{x}_{{n}_{2}}-{k}_{i}\displaystyle\sum_{{n}_{1}\in {N}_{1}}{x}_{{n}_{1}}
\end{equation}

where ${x}_{{n}_{1}}$ and  ${x}_{{n}_{2}}$ represent the state values of the ${n}_{1}$-th and ${n}_{2}$-th feeder sections in the upstream and downstream parts of the node $i$, respectively; ${N}_{1}$ and ${N}_{2}$ denote the sets of indices for feeder sections in the upstream and downstream parts of node $i$ of the distribution network.

It is necessary to clarify the validity conditions of the switching function in Eq. (10). Fundamentally, Eq. (10) is derived by replacing the non-linear logical OR operations in the original switching functions with algebraic summations to ensure compatibility with the QUBO model. Under the single-section fault scenario (where only one section state is 1), the algebraic summation is mathematically equivalent to the logical OR, making Eq. (10) an exact representation. However, in multi-section fault scenarios, the algebraic sum may evaluate to values greater than 1 (or less than -1), meaning Eq. (10) acts as a heuristic approximation introduced specifically for QUBO compatibility. The specific impact of this algebraic approximation on multi-section fault localization accuracy will be further evaluated through the preliminary simulation experiments below.

\textbf{Step 2:} Construction of the objective function. Eq. (5) contains logical symbols, such as absolute values, which are not algebraically computable. Furthermore, Eq. (7) implicitly prohibits the inclusion of absolute values in the objective function. Therefore, this paper replaces the absolute value operation with the square operation. The final term in the expression is designed to prevent misidentification in fault location. $w$ is the factor for preventing misjudgment and fixed at 0.5, $n$ denotes the assumed number of faulty sections. Following these changes, the objective function of QUBO model is:
\begin{equation}
    F(x)=\displaystyle\sum_{i=1}^{P}{({I}_{i}-{I}_{i}^{*})}^{2}+(w(\displaystyle\sum_{i=1}^{P}{x}_{i})-n*w)^{2}
\end{equation}

In the simulation experiments of this paper, the factor $n$ is set to the true number of faulty sections in each test case (e.g., $n=1$ for single-section faults, $n=2$ for double-section faults, and so on). The objective is to verify whether the proposed model can correctly locate under the condition that the number of faulty sections is known, and to evaluate the effectiveness of the model as well as the performance of the algorithm.

Through the above steps, the objective function for fault location in distribution networks, namely the QUBO model's objective function, is established. Thus, fault location in distribution networks can be mapped into a form that is amenable to solution by quantum computing techniques\cite{26}.

Obviously, the QUBO model of fault location in distribution networks formulated in this paper has ${2}^{N}$ possible solution vectors, and the required computational time grows exponentially with the number of sections in distribution network $N$, indicating that it is an NP-hard problem on classical computers.

\begin{figure}
\centering\includegraphics[width=\linewidth]{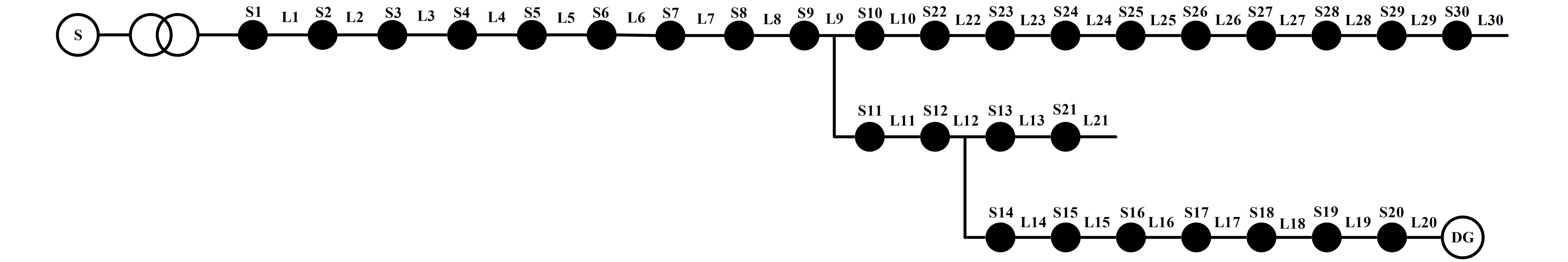}
\caption{Simplified distribution network diagram of Industrial Park line I.}
\end{figure}

The network structure of Industrial Park Line I, displayed in Fig. 2, is derived by retaining key load nodes and simplifying the original distribution network. This diagram comprises 30 nodes. In the case of a fault in section 8, the node encoding determined from Eq. (1) is ${I}_{1}$ to ${I}_{30}$ is [1, 1, 1, 1, 1, 1, 1, 1, -1, 0, -1, -1, 0, -1, -1, -1, -1, -1, -1, -1, 0, 0, 0, 0, 0, 0, 0, 0, 0, 0]. From Eq. (10), ${I}_{1}^{*}$ to ${I}_{30}^{*}$ is derived. Based on Eq. (11), the objective function of the QUBO model is expressed as follows:

\begin{equation}
\begin{split}
F&={({I}_{1}-{I}_{1}^{*})}^{2}+{({I}_{2}-{I}_{2}^{*})}^{2}+\cdots+{({I}_{30}-{I}_{30}^{*})}^{2}\\
&+{(0.5({x}_{1}+{x}_{2}+\cdots+{x}_{30})-0.5)}^{2}
\end{split}
\end{equation}

The simplification of Eq. (12) yields the objective function of the QUBO model.

To validate the QUBO model objective function for fault location in distribution networks proposed in this subection, preliminary experiments were conducted on a 7 nodes distribution network with distributed power (Fig. 1). The experiments employed the qbsolv solver. The test cases included a single fault in section 3 and faults in sections ${L}_{2}$ and ${L}_{6}$ to verify the model’s feasibility for both single-section and multi-section faults. The results showed that the fault in section 3 was successfully located, while those in sections ${L}_{2}$ and ${L}_{6}$ were not correctly identified. The output for sections ${L}_{2}$ and ${L}_{6}$ indicated faults in sections ${L}_{2}$, ${L}_{6}$, and ${L}_{7}$. Therefore, the model is currently applicable only to single-sections faults, as it does not effectively capture the parallel superposition effect when multiple sections fault simultaneously.

\subsection{Establishment of decoupled optimization model}
As discussed in the subsection 4.2, the QUBO model objective function in equation (11) has two key issues: limited adaptability for multi-fault location and excessive variables usage, which complicates decomposition. As the number of nodes in the distribution network increases, the number of variables required for fault location also grows, which not only prevents the model from handling multi-section faults but also increases computational time. Inspired by the decoupling approach for single-source distribution networks presented in Ref. \cite{27}, this paper proposes a Decoupled Optimization Model (DOM) for fault location and constructs its objective function to address the QUBO model’s limitations in handling multi-section faults.

DOM mitigates the original QUBO model's inability to capture the parallel superposition characteristics of distribution networks. By segmenting the topology into independent regions, DOM replaces the global switching function in the original QUBO model with a new switching function based on regional independence. This approach effectively resolves the limitations of the original model concerning parallel superposition. Before detailing the steps for constructing DOM, this paper presents the key definitions used within this model.

\textbf{DOM:}
DOM is a mathematical model for fault location in distribution networks, based on regional hierarchical decoupling and integrating algebraic relationships with optimization theory. The core concept involves considering the superposition characteristics of current signals at T-coupling nodes. Through regional division and priority encoding of the network structure, distributed sub-models for fault location are generated. This approach improves the accuracy of multi-fault location and reduces the complexity of the original QUBO model.

DOM is based on seven core concepts: coupling nodes, independent regions, priority, the priority structure identification matrix, the overcurrent vector set, the fault region determination matrix, and the fault identification coefficient matrix.

\textbf{Coupling nodes:}
Coupling nodes are distribution network nodes that connect two or more feeder sections, linking the upstream with multiple downstream sections and forming T-shaped or more complex structures.

\textbf{Independent regions:}
In DOM, to address fault information superposition caused by T-coupling nodes, the distribution network is divided into decoupled substructures, termed independent regions (denoted as $\{{B}_{1},{B}_{2},...{B}_{n}\}$). Each independent region consists of multiple sections. The division rules for these regions are as follows:

(1) If the starting point of a feeder is connected to a power source node and its endpoint to a coupling node, the feeder forms an independent region.

(2) If the feeder connects two coupling nodes, it forms an independent region.

(3) If the feeder has no downstream nodes at its endpoint, the segment between it and the coupling node forms an independent region.

\textbf{Priority:}
In DOM, the distribution network is divided into decoupled independent regions $\{{B}_{1},{B}_{2},...{B}_{n}\}$. To accurately analyze the source and propagation of fault signals across these regions, the priority relationship between them must be defined. Priority determines whether a fault in one region influences another, thereby filtering out interference from fault information. In this paper, priority is represented by Roman numerals, with smaller numbers indicating higher priority. The priorities of two independent regions ${B}_{i}$ and ${B}_{j}$ satisfy the following properties:

(1) If independent regions ${B}_{i}$ and ${B}_{j}$ are adjacent and the current flows from region ${B}_{i}$ to region ${B}_{j}$, the priority of region ${B}_{j}$ is equal to the priority of region ${B}_{i}$ plus 1, where the adjacency implies that there exists at least one physical section directly connecting a node in independent region $B_i$ to a node in $B_j$.

(2) If no current interaction exists between two independent regions, their priorities are equal.

\textbf{Priority Ranking Vector:}
In DOM, a Priority Ranking Vector , denoted as $R$, is introduced in this paper to quantify the priority of the independent regions. Each element ${r}_{i}$ within the vector represents the priority of the corresponding independent region. The ranking starts from the number 1, where a smaller value corresponds to a higher priority.

\textbf{Priority structure identification matrix:}
In DOM, to mitigate interference from current coupling between independent regions in fault location, a Priority Structure Identification Matrix, denoted as $P\in {\{0,1\}}^{J\times J}$, is introduced, where $J$ represents the number of independent regions. The element ${p}_{ji}$ in the j-th row and i-th column of matrix $P$ is defined as follows:

\begin{equation}
    {p}_{ji}=\left\{\begin{matrix}1,
 &if \ \ {R}_{j}-{R}_{i}=1 \ and \ Region \ {B}_{j}  \ is\ adjacent \ to \  {B}_{i}      \\ 
 0,& else
\end{matrix}\right.
\end{equation}

Additionally, the diagonal elements of matrix $P$ are set to 1 to retain information within each region. The elements of matrix $P$ depend solely on the topology of the distribution network and are independent of the FTU upload information.

\textbf{Overcurrent vector set:}
In DOM, an overcurrent vector set, denoted as $G=({g}_{1},{g}_{2},...{g}_{n})^{T}$, is introduced to capture real-time fault data for each independent region of the distribution network. Each component ${g}_{i}$ of $G$ represents the overcurrent information for independent region ${B}_{i}$ and is defined as follows:

\begin{equation}
    {g}_{i}=\left\{\begin{matrix}1,
 &if\ overcurrent\ condition\ is\ detected\ in\ {B}_{i}\\ 
 0,& else
\end{matrix}\right.
\end{equation}

The overcurrent vector set $G$ is typically reported by the FTU.

\textbf{Fault region determination matrix:}
In DOM, a fault region determination matrix, denoted as $D\in {\{0,1\}}^{J\times J}$, is introduced to filter interference from higher-priority regions, where $J$ represents the number of independent regions. This matrix effectively selects elements from the priority structure identification matrix $P$, with each element $d_{ji}$ defined as follows:

\begin{equation}
    d_{ij} = 
    \begin{cases}
        0, & \begin{aligned}
                &if  \exists k \in \{1, 2, \dots, J\}  \ such \  that \\
                &\quad g_k = 1 \  and \  k \neq j \  and \  p_{kj} = 1
             \end{aligned} \\
        p_{ij}, & otherwise
    \end{cases}
\end{equation}

The matrix $D$ is derived from the priority structure identification matrix $P$ and the overcurrent vector set $G$. It filters out independent regions affected by upstream faults, utilizing their overcurrent information. Some regions generate overcurrent signals not due to local faults, but because of fault currents from upstream regions. This approach reduces the number of sections considered, thereby lowering the variable count in the objective function. This construction of matrix $D$ is fundamental to the construction of DOM.

\textbf{Fault identification coefficient matrix:}
In DOM, a fault identification coefficient matrix, denoted as $C=({c}_{1},{c}_{2},...{c}_{J})^{T}$, is introduced to identify the independent regions involved in fault location. This matrix is derived by multiplying the fault region determination matrix $D$ by the overcurrent vector set $G$:

\begin{equation}
    C=D\times G
\end{equation}

The definition of each element ${c}_{i}$ in matrix $C$ is as follows:

\begin{equation}
    {c}_{i}=\left\{\begin{matrix}1,
 &if\ {c}_{i}\ is\ a\ valid\ fault\ region\\ 
 0,& else
\end{matrix}\right.
\end{equation}

In DOM, matrix $C$ determines the inclusion of independent regions in the final objective function, in line with the model's ultimate goal. Only regions where ${c}_{i}=1$ are included in the objective function for computation.

Based on the definitions of DOM-related concepts, the construction process for DOM is as follows:

\textbf{Step 1:} Divide the distribution network into independent regions, assign priorities to each region, and number them arbitrarily, get the total number of nodes $q$ and independent regions $m$ in distribution networks. The numbering order does not need to follow the priority sequence.

\textbf{Step 2:} Introduce the fault identification coefficient matrix $C$, construct the switching function for each independent region, and derive the objective function expression for the QUBO model of fault location in distribution networks with undetermined parameters, as shown in Eq. (18).

\begin{equation}
\begin{split}
F(x)&={c}_{1}[\displaystyle\sum_{i}^{{l}_{1}}{B}_{i}(x)]+{c}_{2}[\displaystyle\sum_{i}^{{l}_{2}}{B}_{i}(x)]+\cdots\\
&+{c}_{J}[\displaystyle\sum_{i}^{{l}_{J}}{B}_{i}(x)]+{(w*\displaystyle\sum_{i}^{P'}{x}_{i}-n*w)^{2}}\\
\end{split}
\end{equation}

In Eq. (18), ${c}_{i}$ is the element in matrix $C$, $P'$ represents the total number of sections from independent regions where ${c}_{i}=1$ in matrix $C$. ${B}_{i}(x)={[{I}_{i}-{I}_{i}^{*}(x)]}^{2}$, represents the objective function of the i-th independent region. The initial value of $i$ is determined by the minimum section number contained in the independent region. ${I}_{i}$ represents the actual state, ${I}_{i}^{*}$ is the improved switching function of node $i$ according to Eq. (10). $J$ is the number of independent regions, ${l}_{J}$ specifies the number of nodes in the m-th independent region. When the number of faulty sections is $n$, $w*n=0.5*n$. Eq. (18) is unique for each distribution network. By determining matrix $C$ and number $P'$ for different fault scenarios and substituting them into Eq. (18), the objective function of DOM for each scenario is derived.

The switching function construction method in Eq. (18) follows the improved switching function in Eq. (11). In Eq. (18), however, the switching function applies only to sections within the independent region, while in Eq. (11), it includes all sections across the entire distribution network.

\textbf{Steps 3:} Determine the priority ranking vector $R$ and priority structure identification matrix $P$.

Step 1-3 are common procedures executed only once per distribution network. Step 4 generate scenario-specific DOM based on the uploaded FTU information and the overcurrent vector set $G$.

\textbf{Step 4:} Determine the fault region determination matrix $D$, then determine $C$ and $P'$ using $C=D\times G$. Substituting them into the expression in Eq. (18) to construct DOM of specific fault scenario in distribution network.

In summary, the pseudocode of DOM's construction is shown in Algorithm 1 (steps 2-4). It is worth noting that the independent region partitioning and priority assignment in Step 1 is a one-time, preparatory process based strictly on the distribution network topology. Since the power grid infrastructure remains fixed during routine operations, this process is typically completed a priori before executing Algorithm 1, thereby introducing no real-time computational overhead during the online fault location phase. For instance, regarding the distribution network structure illustrated in Fig. 2, a configuration table can be manually constructed to assist in regional partitioning and priority assignment, as tabulated in Tab. 1.

\begin{table*}
\centering
\caption{Priority assignment and variable association based on independent regions}
\label{Tab1}
\begin{tabular}{cccc}
\hline

Independent region & Priority & Node & Downstream sections \\
\hline
1 & \ I & ${S}_{1}$ & ${x}_{1},{x}_{2},{x}_{3},{x}_{4},{x}_{5},{x}_{6},{x}_{7},{x}_{8},{x}_{9}$ \\
1 & \ I & ${S}_{2}$ & ${x}_{2},{x}_{3},{x}_{4},{x}_{5},{x}_{6},{x}_{7},{x}_{8},{x}_{9}$ \\
1 & \ I & ${S}_{3}$ & ${x}_{3},{x}_{4},{x}_{5},{x}_{6},{x}_{7},{x}_{8},{x}_{9}$ \\
1 & \ I & ${S}_{4}$ & ${x}_{4},{x}_{5},{x}_{6},{x}_{7},{x}_{8},{x}_{9}$ \\
1 & \ I & ${S}_{5}$ & ${x}_{5},{x}_{6},{x}_{7},{x}_{8},{x}_{9}$ \\
1 & \ I & ${S}_{6}$ & ${x}_{6},{x}_{7},{x}_{8},{x}_{9}$ \\
1 & \ I & ${S}_{7}$ & ${x}_{7},{x}_{8},{x}_{9}$ \\
1 & \ I & ${S}_{8}$ & ${x}_{8},{x}_{9}$ \\
1 & \ I & ${S}_{9}$ & ${x}_{9}$ \\
2 & \ II & ${S}_{10}$ & ${x}_{10},{x}_{22},{x}_{23},{x}_{24},{x}_{25},{x}_{26},{x}_{27},{x}_{28},{x}_{29},{x}_{30}$ \\
2 & \ II & ${S}_{22}$ & ${x}_{22},{x}_{23},{x}_{24},{x}_{25},{x}_{26},{x}_{27},{x}_{28},{x}_{29},{x}_{30}$ \\
2 & \ II & ${S}_{23}$ & ${x}_{23},{x}_{24},{x}_{25},{x}_{26},{x}_{27},{x}_{28},{x}_{29},{x}_{30}$ \\
2 & \ II & ${S}_{24}$ & ${x}_{24},{x}_{25},{x}_{26},{x}_{27},{x}_{28},{x}_{29},{x}_{30}$ \\
2 & \ II & ${S}_{25}$ & ${x}_{25},{x}_{26},{x}_{27},{x}_{28},{x}_{29},{x}_{30}$ \\
2 & \ II & ${S}_{26}$ & ${x}_{26},{x}_{27},{x}_{28},{x}_{29},{x}_{30}$ \\
2 & \ II & ${S}_{27}$ & ${x}_{27},{x}_{28},{x}_{29},{x}_{30}$ \\
2 & \ II & ${S}_{28}$ & ${x}_{28},{x}_{29},{x}_{30}$ \\
2 & \ II & ${S}_{29}$ & ${x}_{29},{x}_{30}$ \\
2 & \ II & ${S}_{30}$ & ${x}_{30}$ \\
3 & \ II & ${S}_{11}$ & ${x}_{11},{x}_{12}$ \\
3 & \ II & ${S}_{12}$ & ${x}_{12}$ \\
4 & \ III & ${S}_{13}$ & ${x}_{13},{x}_{21}$ \\
4 & \ III & ${S}_{21}$ & ${x}_{21}$ \\
5 & \ III & ${S}_{14}$ & ${x}_{14},{x}_{15},{x}_{16},{x}_{17},{x}_{18},{x}_{19},{x}_{20}$ \\
5 & \ III & ${S}_{15}$ & ${x}_{15},{x}_{16},{x}_{17},{x}_{18},{x}_{19},{x}_{20}$ \\
5 & \ III & ${S}_{16}$ & ${x}_{16},{x}_{17},{x}_{18},{x}_{19},{x}_{20}$ \\
5 & \ III & ${S}_{17}$ & ${x}_{17},{x}_{18},{x}_{19},{x}_{20}$ \\
5 & \ III & ${S}_{18}$ & ${x}_{18},{x}_{19},{x}_{20}$ \\
5 & \ III & ${S}_{19}$ & ${x}_{19},{x}_{20}$ \\
5 & \ III & ${S}_{20}$ & ${x}_{20}$ \\

\hline
\end{tabular}
\end{table*}

\begin{algorithm}[t]
    \caption{Construction of DOM}

    \begin{algorithmic}[1]
    
        \renewcommand{\algorithmicrequire}{\textbf{Input:}}

        \Require Topology diagram of the distribution network, number of nodes in distribution network $\boldsymbol{q}$, node current information uploaded by FTU, overcurrent vector set $\boldsymbol{G}$, number of independent regions $\boldsymbol{J}$ along with the priority ranking vector $\boldsymbol{R}$.
        
        \State Initialize $J \times J$ zero matrices $\boldsymbol{P}$, $\boldsymbol{D}$ and $J\times1$ zero vector $C$.
        \State Construct the QUBO objective function with undetermined parameters $F(x)=\displaystyle\sum_{i=1}^{J}{c}_{i}[\displaystyle\sum_{j}^{{l}_{i}}{B}_{j}(x)]+(w*\displaystyle\sum_{k}^{P'}{x}_{k}-n*w)^{2}$, corresponding to Eq. (18).
        
        \For{$i$ \textbf{in range}($\boldsymbol{J}$)} \ \ //get matrix $P$
            \For{$j$ \textbf{in range}($\boldsymbol{J}$)}
                \If{$i==j$}
                    \State ${P}_{ji}=1$;
                \Else
                    \If{${R}_{j}-{R}_{i}=1 \textbf{ and } B_j \text{ is adjacent to } B_i$}
                        \State ${P}_{ji}=1$;
                    \EndIf
                \EndIf
            \EndFor
        \EndFor

        \State $D=P.copy()$
        \For{$k$ \textbf{in range}($\boldsymbol{J}$)} \ \ //get matrix $D$
            \If{${G}_{k}==1$}
                \For{$j$ \textbf{in range}($\boldsymbol{J}$)}
                    \If{$j\neq k \ and \ {P}_{kj}==1$}
                        \State $D[:,j]=0$
                    \EndIf
                \EndFor
            \EndIf
        \EndFor

        \State $C=D\times G$ \ \ //get matrix $C$
        \State Based on matrix $C$, the total number of sections involved in subsequent computations is assigned to $P'$.
        \State Substitute the obtained $C$ and $P'$ into $F(x)=\displaystyle\sum_{i=1}^{J}{c}_{i}[\displaystyle\sum_{j}^{{l}_{i}}{B}_{j}(x)]+(w*\displaystyle\sum_{k}^{P'}{x}_{k}-n*w)^{2}$

        \renewcommand{\algorithmicensure}{\textbf{Output:}}
        \Ensure Objective function of DOM.
    \end{algorithmic}
\end{algorithm}

As observed from Algorithm 1, excluding the decoupling process of the distribution network (i.e., partitioning independent regions and prioritizing), the time complexity of the entire DOM construction consists of only three parts: the construction of matrices $P$, $D$, and $C$. Specifically, the formulation of matrix $P$ requires traversing an $J \times J$ matrix, resulting in a time complexity of $O({J}^{2})$. Matrix $D$ is generated through two nested outer for-loops, running in $\mathcal{O}(J^2)$ steps. However, the operation $D[:, j] = 0$ requires traversing all elements within a specific column of the matrix, thereby exhibiting a time complexity of ${O}(J)$. Therefore, the overall time complexity of the construction of matrix $D$ is ${O}(J^3)$. The construction of matrix $C$ is performed by multiplying an $J \times J$ matrix with an $J\times1$ vector, which takes $O({J}^{2})$. Therefore, the overall time complexity of the DOM construction is $O({J}^{3})$. Given this polynomial-time complexity, the process can be efficiently executed on classical computers.

Based on Eq. (18), DOM still belongs to the QUBO model, retaining the characteristics of a QUBO model. The key distinction lies in the incorporation of regional priorities, which allocate fault-prone segments to specific independent regions. These regions are typically subsets of the overall distribution network, enabling the model to address multi-node faults while reducing the number of variables. As a result, DOM remains suitable for implementation on a quantum computer.

Similarly, the objective function of DOM is formulated using the actual distribution network structure of Industrial Park Line I, as described in subection 4.2. The priority division diagram is illustrated in Fig. 3.

\begin{figure}
\centering\includegraphics[width=\linewidth]{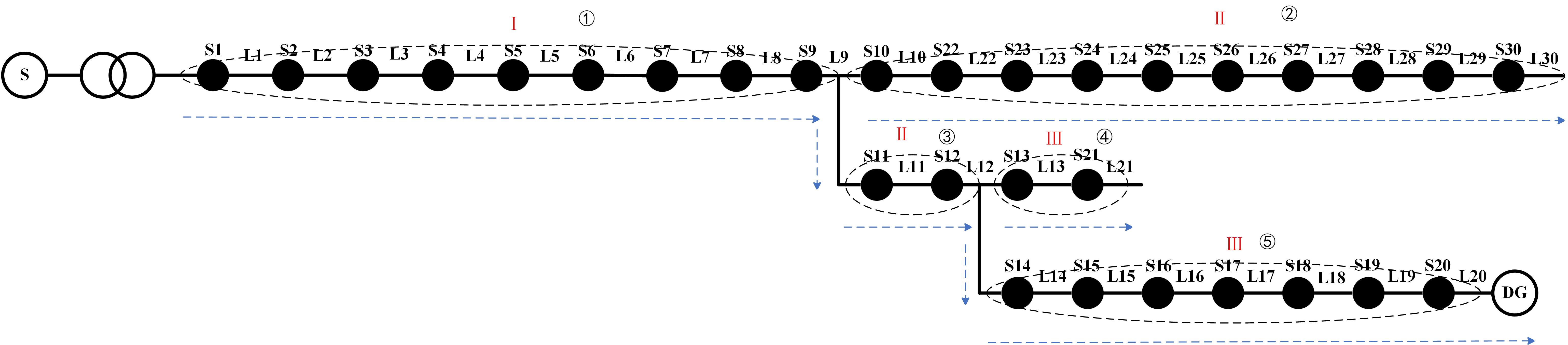}
\caption{Decoupled distribution network diagram of Industrial Park line I.}
\end{figure}

The dashed lines in Fig. 3 delineate the independent regions, with red Roman numerals indicating priority levels, numerical labels identifying independent regions, blue arrows denoting current direction, black solid circles representing nodes, and DG signifying distributed power supplies. The regions are categorized as follows:

\textbf{Priority I:} Nodes S1–S9 form the first independent region.

\textbf{Priority II:} Nodes S10 and S22–S30 constitute the second independent region, while Nodes S11 and S12 form the third.

\textbf{Priority III:} Nodes S13 and S21 comprise the fourth independent region, and Nodes S14–S20 form the fifth.

In total, five independent regions are defined across three priority levels. Using Eq. (18), the QUBO model expression of Line I in the county industrial park is derived as follows:

\begin{equation}
\begin{split}
    F(x)&={c}_{1}[\displaystyle\sum_{i=1}^{9}{B}_{i}(x)]+{c}_{2}[{B}_{10}(x)+\displaystyle\sum_{i=22}^{30}{B}_{i}(x)]+\\
    &{c}_{3}[{B}_{11}(x)+{B}_{12}(x)]+{c}_{4}[{B}_{13}(x)+{B}_{21}(x)]+\\
    &{c}_{5}[\displaystyle\sum_{i=14}^{20}{B}_{i}(x)]+{[w*\sum {x}_{i}-n*w]}^{2}
\end{split}
\end{equation}

The priority ranking vector $R={\begin{pmatrix}
 1&  2& 2 & 3 & 3
\end{pmatrix}}^{T}$ and the priority structure identification matrix $P$ is:

\begin{equation}
    P=\begin{pmatrix}
 1& 0 & 0 & 0  & 0 \\ 
 1& 1 & 0 & 0  & 0 \\ 
 1& 0 & 1 & 0  & 0\\ 
 0& 0 & 1 & 1  & 0\\ 
 0& 0 & 1 & 0  & 1
\end{pmatrix}
\end{equation}

Take the fault of sections ${L}_{13}$ and ${L}_{17}$ as an example, the set of overcurrent information vectors for independent regions $G={\begin{pmatrix}
 1&  0& 1 & 1 & 1
\end{pmatrix}}^{T}$. Combine $G$ and $P$ to construct the fault region determination matrix $D$:

\begin{equation}
    D=\begin{pmatrix}
 0& 0 & 0 & 0  & 0 \\ 
 0& 1 & 0 & 0  & 0 \\ 
 0& 0 & 0 & 0  & 0\\ 
 0& 0 & 0 & 1  & 0\\ 
 0& 0 & 0 & 0  & 1
\end{pmatrix}
\end{equation}

Determine the independent region fault identification matrix $C={\begin{pmatrix}
 0&  0& 0 & 1 & 1\end{pmatrix}}^{T}$ based on $D \times G$, fault-prone sections are confined to two independent regions: the fourth and fifth. By substituting matrix $C$, the objective function of DOM is obtained as follows:

\begin{equation}
\begin{split}
    F(x)&=[{B}_{13}(x)+{B}_{21}(x)]\\
    &+[\displaystyle\sum_{i=14}^{20}{B}_{i}(x)]+
    {(0.5*(\displaystyle\sum_{i=13}^{21}{x}_{i})-1)^{2}}\\
    \end{split}
\end{equation}

Following the DOM construction process, this paper presents simulation experiments conducted again for the 7 nodes distribution network with distributed power, faults in sections ${L}_{2}$ and ${L}_{6}$, as detailed in subsection 4.2. The objective function of the original QUBO model for this case is as follows:

\begin{equation}
\begin{split}
    F=&{[(1-({x}_{1}+{x}_{2}+{x}_{3})]}^{2}+{[(1-({x}_{2}+{x}_{3})]}^{2}+{(0-{x}_{3})}^{2}\\
&+{[1-(({x}_{4}+{x}_{5}+{x}_{6}+{x}_{7})-({x}_{1}+{x}_{2}+{x}_{3}))]}^{2}\\
&+{[1-(({x}_{5}+{x}_{6}+{x}_{7})-({x}_{1}+{x}_{2}+{x}_{3}+{x}_{4}))]}^{2}\\
&+{[1-(({x}_{6}+{x}_{7})-({x}_{1}+{x}_{2}+{x}_{3}+{x}_{4}+{x}_{5}))]}^{2}\\
&+{[-1-({x}_{7}-({x}_{1}+{x}_{2}+{x}_{3}+{x}_{4}+{x}_{5}+{x}_{6}))]}^{2}\\
&+{[0.5*({x}_{1}+{x}_{2}+{x}_{3}+{x}_{4}+{x}_{5}+{x}_{6}+{x}_{7})-1]}^{2}
\end{split}
\end{equation}

After decoupled optimization, the DOM objective function is as follows:

\begin{equation}
\begin{split}
    F=&{[(1-({x}_{1}+{x}_{2}+{x}_{3})]}^{2}\\
    &+{[(1-({x}_{2}+{x}_{3})]}^{2}+{(0-{x}_{3})}^{2}\\
&+{[1-({x}_{4}+{x}_{5}+{x}_{6}+{x}_{7})]}^{2}\\
&+{[1-(({x}_{5}+{x}_{6}+{x}_{7})-{x}_{4})]}^{2}\\
&+{[1-(({x}_{6}+{x}_{7})-({x}_{4}+{x}_{5}))]}^{2}\\
&+{[-1-({x}_{7}-({x}_{4}+{x}_{5}+{x}_{6}))]}^{2}\\
&+{[0.5*({x}_{1}+{x}_{2}+{x}_{3}+{x}_{4}+{x}_{5}+{x}_{6}+{x}_{7})-1]}^{2}
\end{split}
\end{equation}

In the qbsolv solver, the DOM objective function in Eq. (24) successfully identified faults, offering preliminary validation of its feasibility for multi-section fault localization.

\section{Performance evaluation of DOM}
\subsection{Comparison between the original QUBO model and DOM}

The D-Wave quantum computer, recognized as the most widely commercialized quantum annealer, has been extensively studied and tested across both research and industrial domains\cite{28}, its primary input is QUBO model. This chapter employs the qbsolv solver provided by D-Wave for experimental validation. (In this paper, the qbsolv solver is used in a purely classical mode and runs locally, without any connection to a D-Wave quantum annealer. Its core solution strategy is a tabu-search-based local-search heuristic, but the input is still QUBO model). The analyzed distribution networks in this subsection include a 9 nodes with distributed power, a 16 nodes with distributed power, a 20 nodes with single power, a 33 nodes with single power and IEEE 33 nodes with distributed power. The topologies of these distribution networks are illustrated in Fig. 4(a)–(e).

\begin{figure}
\centering
\subfigure[9 nodes with distributed power.]{
\includegraphics[width=\linewidth]{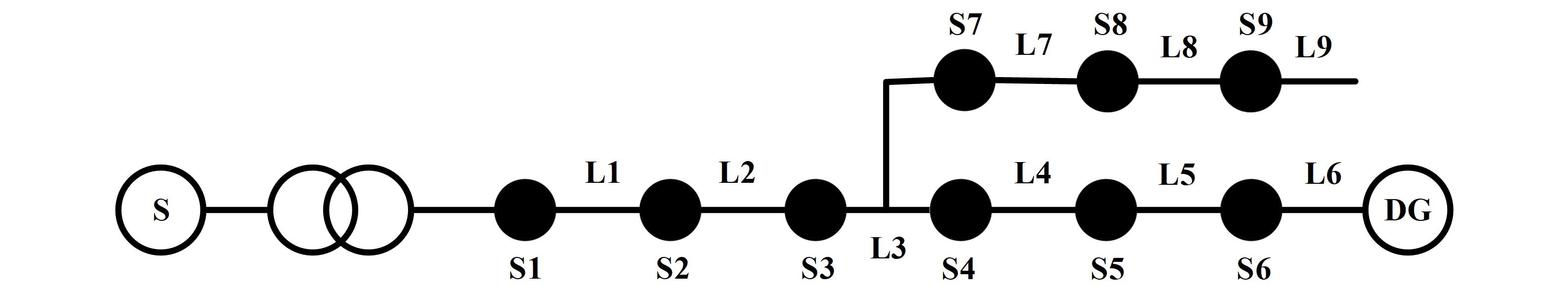}%
}
\subfigure[16 nodes with distributed power.]{\includegraphics[width=\linewidth]{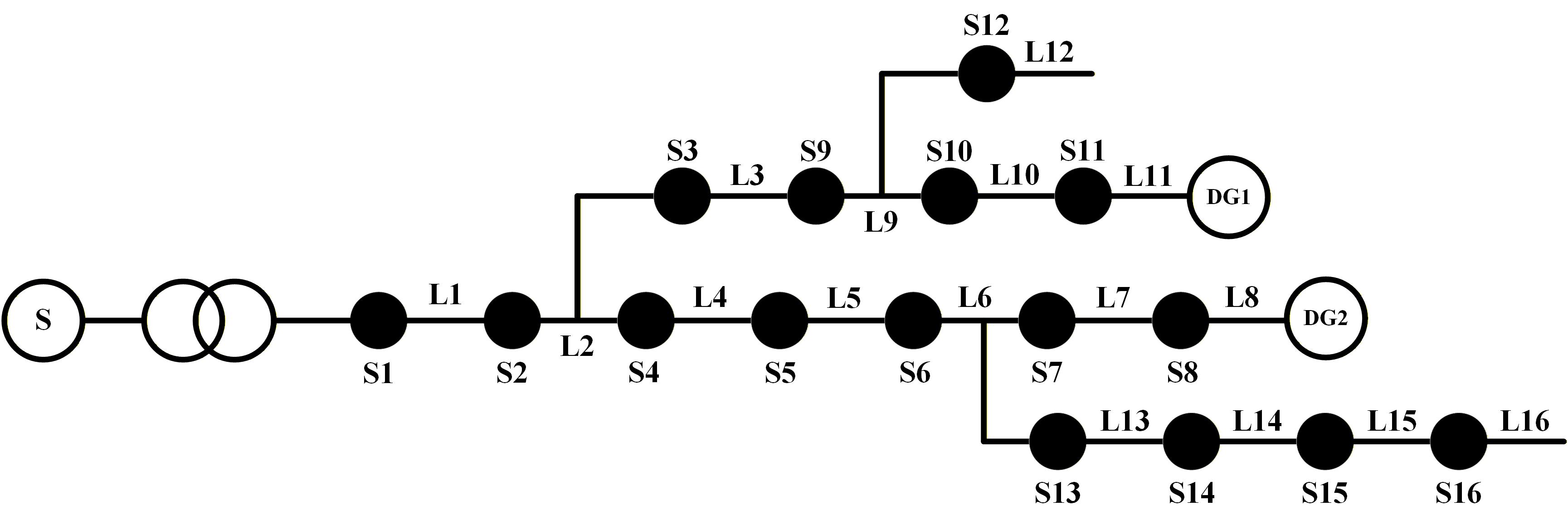}%
\centering
}
\subfigure[20 nodes with single power.]{\includegraphics[width=\linewidth]{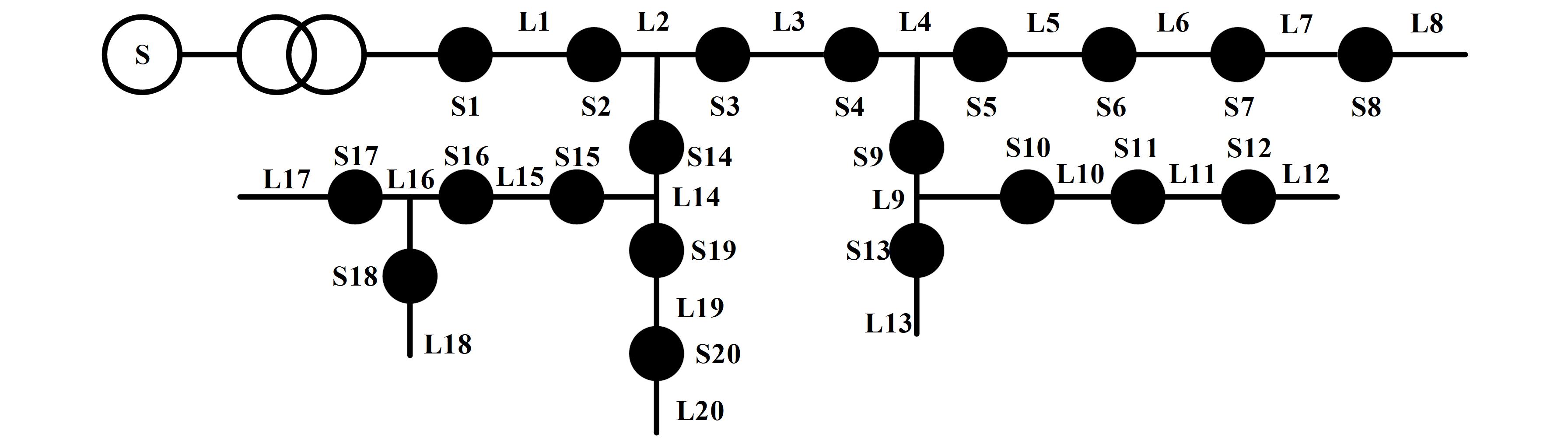}%
\centering
}
\subfigure[33 nodes with single power.]{\includegraphics[width=\linewidth]{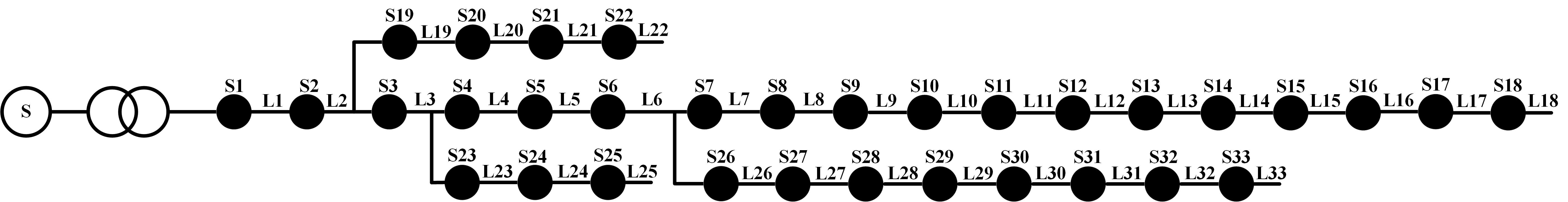}%
\centering
}
\subfigure[IEEE 33 nodes with distributed power.]{\includegraphics[width=\linewidth]{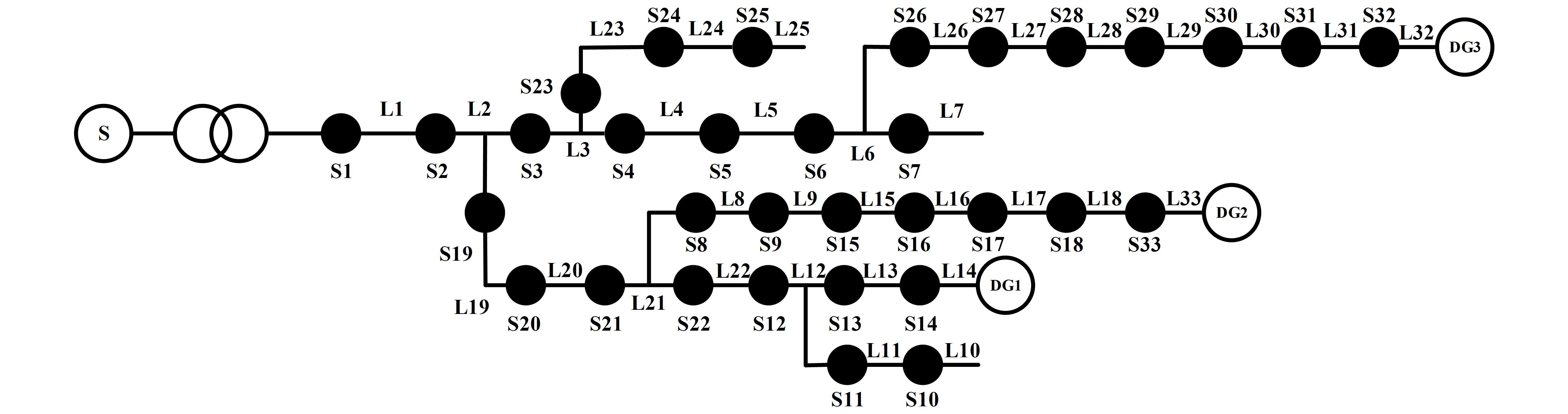}%
\centering
}
\caption{Distribution network diagram.}
\label{fig5}
\end{figure}

The distribution network in Fig. 4(a) comprises 9 nodes and a single distributed power source (DG). Fig. 4(b) includes 16 nodes with two distributed power sources, DG1 and DG2. Fig. 4(c) depicts a network of 20 nodes without distributed power sources, Fig. 4(d) depicts a network of 33 nodes without distributed power sources, while Fig. 4(e) illustrates 33 nodes with three distributed power sources: DG1, DG2, and DG3. As the number of nodes in the distribution networks in Fig. 4(a)–(e) progressively increases. The distribution networks are divided into independent regions and prioritized, resulting in the decoupled distribution network, as depicted in Fig. 5(a)-(e).

\begin{figure}
\centering
\subfigure[9 nodes with distributed power.]{
\includegraphics[width=\linewidth]{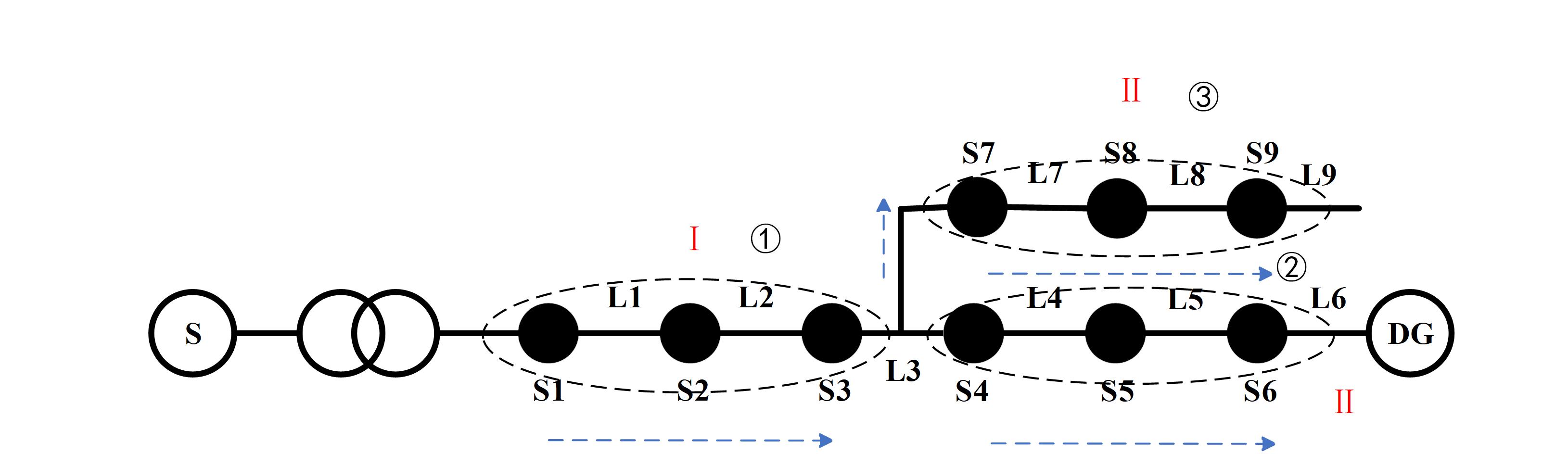}%
}
\subfigure[16 nodes with distributed power.]{\includegraphics[width=\linewidth]{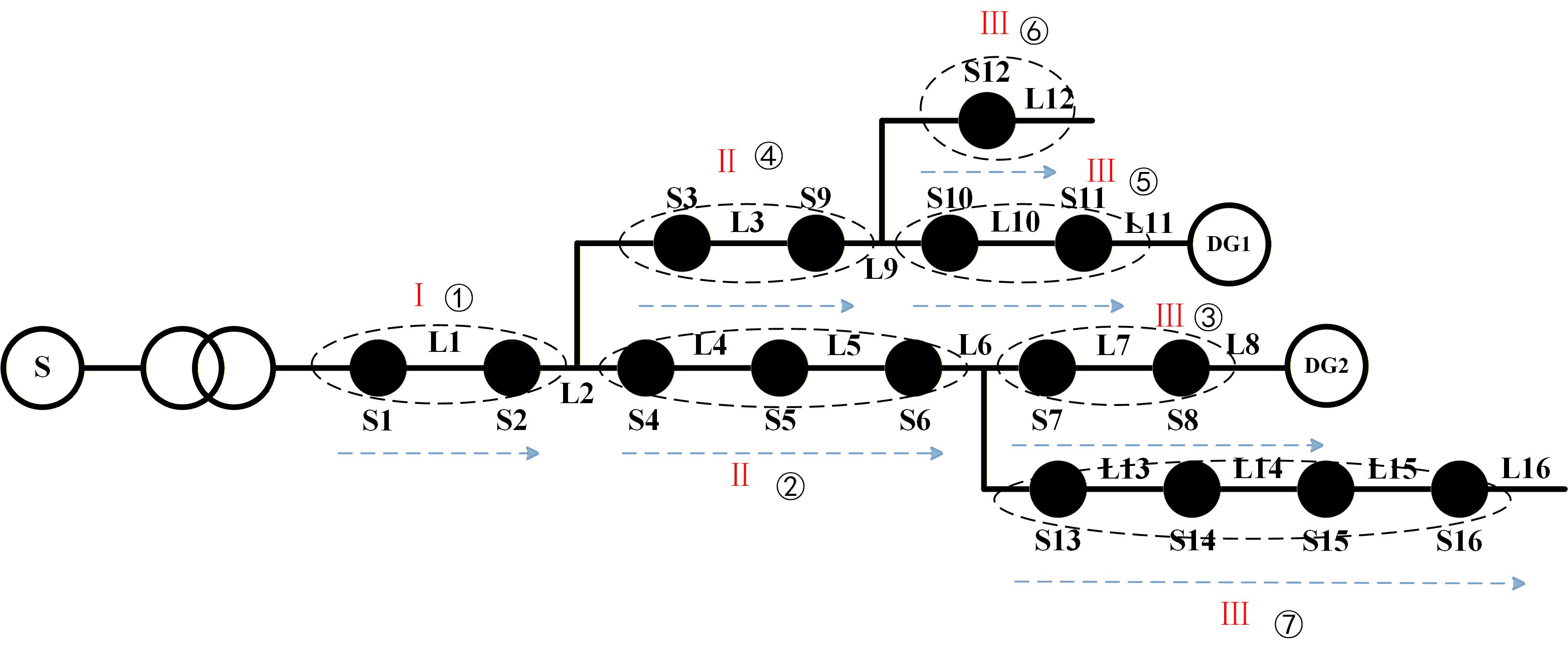}%
\centering
}
\subfigure[20 nodes with single power.]{\includegraphics[width=\linewidth]{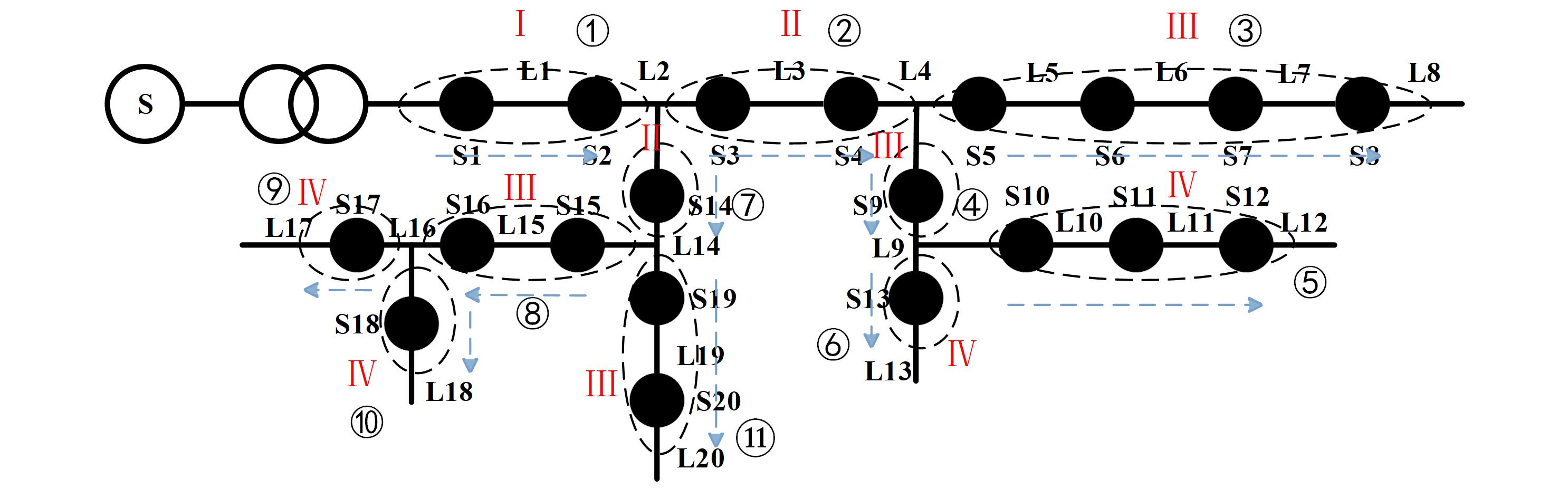}%
\centering
}
\subfigure[33 nodes with single power.]{\includegraphics[width=\linewidth]{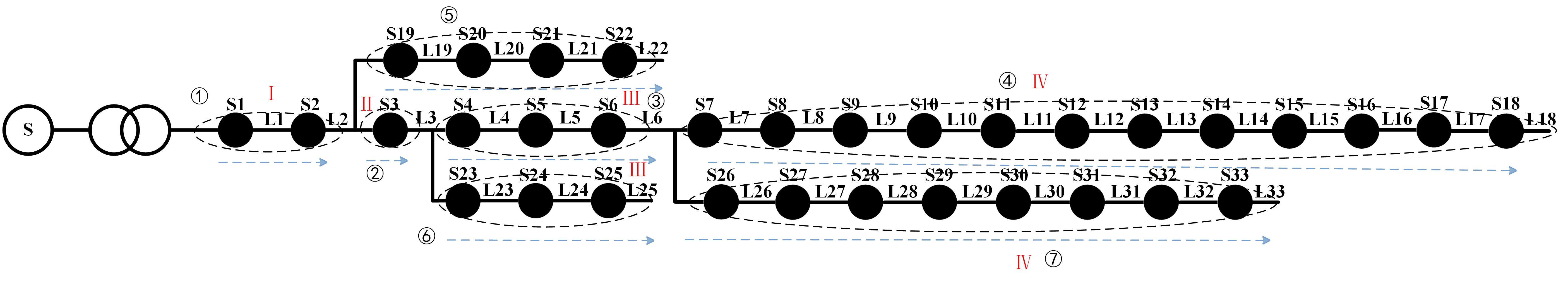}%
\centering
}
\subfigure[IEEE 33 nodes with distributed power.]{\includegraphics[width=\linewidth]{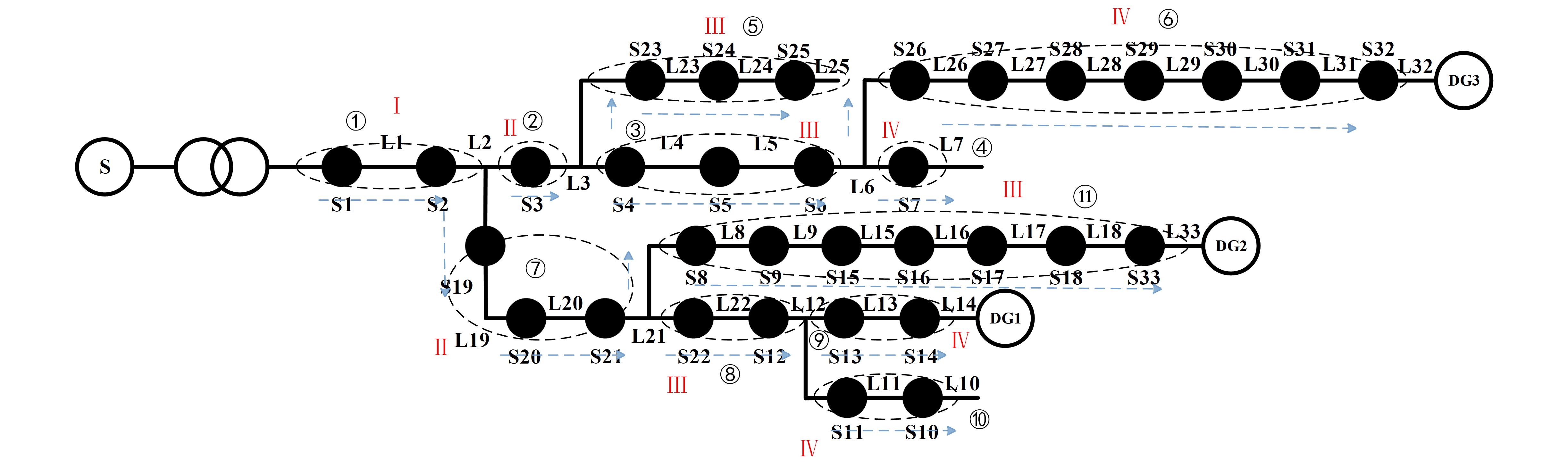}%
\centering
}
\caption{Decoupled distribution network diagram.}
\label{fig6}
\end{figure}

To compare DOM with the original QUBO model, three fault scenarios are examined: single-section, double-section, and multi-section faults(Number of faulty sections greater than or equal to 3). The specifics of these scenarios are outlined in Tab. 2-4.

\begin{table*}
\centering
\caption{Single-section fault scenarios in distribution networks}
\label{Tab1}
\begin{tabular}{cccc}
\hline

Fault scenario & Type of distribution network & Faulty section & DG access status \\
\hline
1 & \ \multirow{2}*{9 nodes with distributed power} & ${L}_{4}$ & \multirow{2}*{$k=1$} \\

2 & ~ & ${L}_{7}$ & ~ \\

3 & \multirow{2}*{16 nodes with distributed power} & ${L}_{12}$ & $k1=1, k2=1$\\

4 & ~ & ${L}_{14}$ & $k1=1, k2=0$\\

5 & \multirow{2}*{20 nodes with single power} & ${L}_{6}$ & \multirow{2}*{/} \\

6 & ~ & ${L}_{19}$ & ~ \\

7 & \multirow{2}*{33 nodes with single power} & ${L}_{6}$ & \multirow{2}*{/} \\

8 & ~ & ${L}_{23}$ & ~ \\

9 & \multirow{2}*{IEEE 33 nodes with distributed power} & ${L}_{22}$ & $k1=1, k2=k3=0$ \\

10 &~ & ${L}_{33}$ & $k1=k2=k3=1$\\

\hline
\end{tabular}
\end{table*}

\begin{table*}
\centering
\caption{Double-section fault scenarios in distribution networks}
\label{Tab2}
\begin{tabular}{cccc}
\hline

Fault scenario & Type of distribution network & Faulty sections & DG access status \\
\hline
11 & \ \multirow{2}*{9 nodes with distributed power} & ${L}_{4}, {L}_{9}$ & \multirow{2}*{$k=1$} \\

12 & ~ & ${L}_{5}, {L}_{8}$ & ~ \\

13 & \multirow{2}*{16 nodes with distributed power} & ${L}_{7}, {L}_{13}$ & $k1=1, k2=1$ \\

14 & ~ & ${L}_{8}, {L}_{11}$ & $k1=1, k2=0$\\

15 & \multirow{2}*{20 nodes with single power} & ${L}_{6}, {L}_{12}$ & \multirow{2}*{/} \\

16 & ~ & ${L}_{12}, {L}_{14}$ & ~ \\

17 & \multirow{2}*{33 nodes with single power} & ${L}_{8}, {L}_{22}$ & \multirow{2}*{/} \\

18 & ~ & ${L}_{25}, {L}_{33}$ & ~ \\

19 & \multirow{2}*{IEEE 33 nodes with distributed power} & ${L}_{13}, {L}_{25}$ & $k1=k2=k3=1$ \\

20 &~ & ${L}_{17}, {L}_{22}$ & $k1=k2=1, k3=0$\\

\hline
\end{tabular}
\end{table*}

\begin{table*}
\centering
\caption{Multi-section fault scenarios in distribution networks}
\label{Tab2}
\begin{tabular}{cccc}
\hline

Fault scenario & Type of distribution network & Faulty sections & DG access status \\
\hline
21 & \ \multirow{2}*{9 nodes with distributed power} & ${L}_{3}, {L}_{4}, {L}_{7}$ & $k=0$ \\

22 & ~ & ${L}_{3}, {L}_{4}, {L}_{9}$ & $k=1$ \\

23 & \multirow{2}*{16 nodes with distributed power} & ${L}_{7}, {L}_{10}, {L}_{15}$ & \multirow{2}*{$k1=1, k2=1$} \\

24 & ~ & ${L}_{8}, {L}_{11}, {L}_{12}, {L}_{14}$ & ~\\

25 & \multirow{2}*{20 nodes with single power} & ${L}_{7}, {L}_{10}, {L}_{15}, {L}_{20}$ & \multirow{2}*{/} \\

26 & ~ & ${L}_{8}, {L}_{12}, {L}_{13}, {L}_{17}, {L}_{18}$ & ~ \\

27 & \multirow{2}*{33 nodes with single power} & ${L}_{5}, {L}_{22}, {L}_{25}, $ & \multirow{2}*{/} \\

28 & ~ & ${L}_{10}, {L}_{19}, {L}_{24}, {L}_{30}$ & ~ \\

29 & \multirow{2}*{IEEE 33 nodes with distributed power} & ${L}_{5}, {L}_{12}, {L}_{23}$ & $k1=1, k2=k3=0$ \\

30 &~ & ${L}_{10}, {L}_{13}, {L}_{17}, {L}_{29}$ & $k1=k2=k3=1$\\

\hline
\end{tabular}
\end{table*}

In Tab. 2-4, $k$ indicates whether a DG is connected. When $k=1$, it indicates that the DG is connected; when $k=0$, it indicates that the distributed energy source is not connected.

Before conducting the experiments, a formal definition of fault location accuracy is established. It is defined as the proportion of independent trials in which the current optimal solution returned by the algorithm perfectly matches the actual fault location. The specific formula is shown in Eq. (25).

\begin{equation}
Accuracy = \frac{N_{success}}{N_{total}} \times 100\%
\end{equation}

where $N_{success}$ represents the number of trials in which the identified fault location perfectly matches the actual fault, and $N_{total}$ is the total number of independent trials. If a heuristic solver or algorithm returns multiple candidate solutions in a single trial, the optimal solution among them is selected as the criterion for determining whether the fault is accurately located.

This paper presents a statistical analysis of variables usage and accuracy across all fault scenarios in Tab. 2-4 (based on 40 trials) for both the original QUBO model and DOM. The results are presented in Fig. 6(a)-(c).

\begin{figure}
\centering
\subfigure[Single-section fault scenarios.]{
\includegraphics[width=8cm]{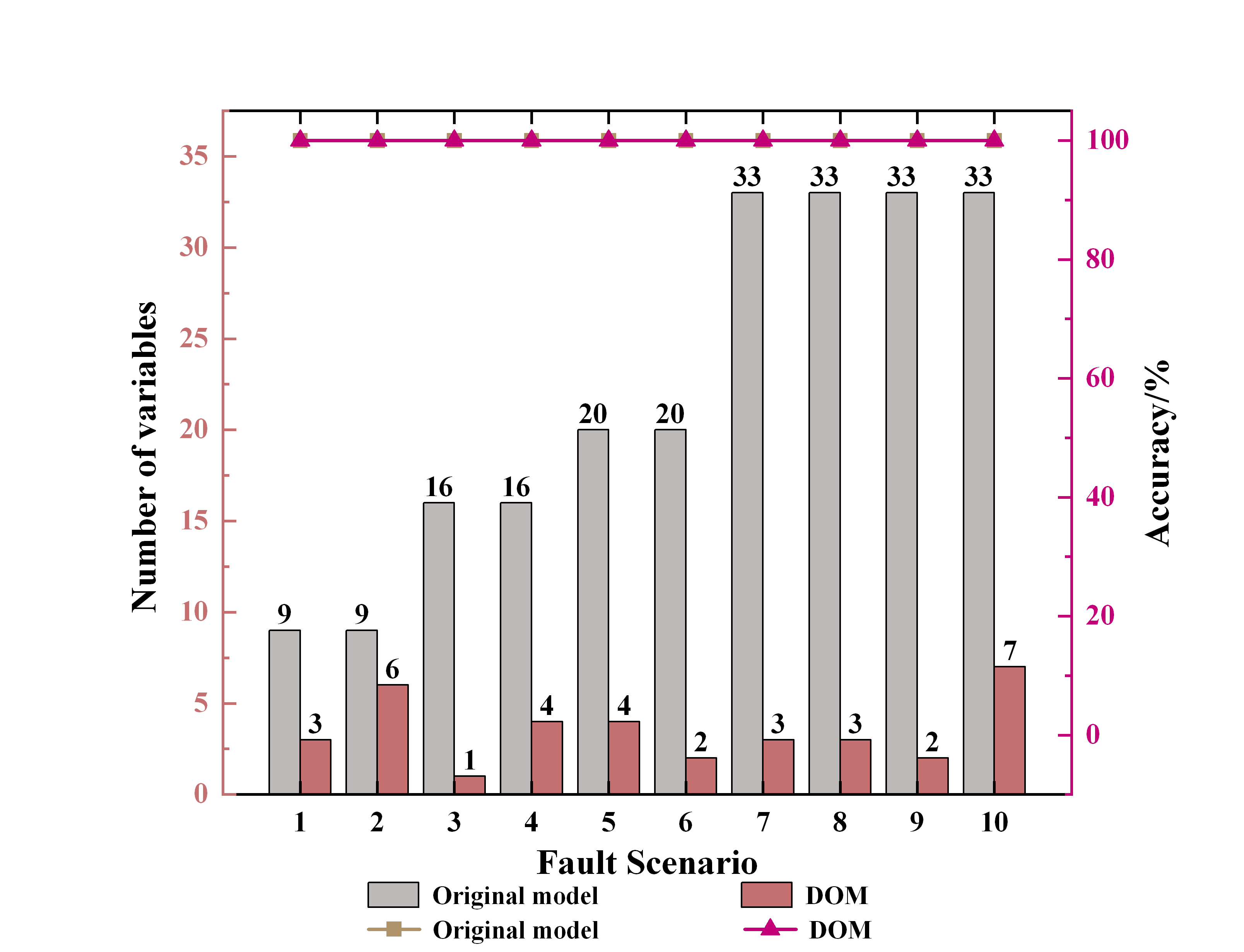}%
}
\subfigure[Double-section fault scenarios.]{\includegraphics[width=8cm]{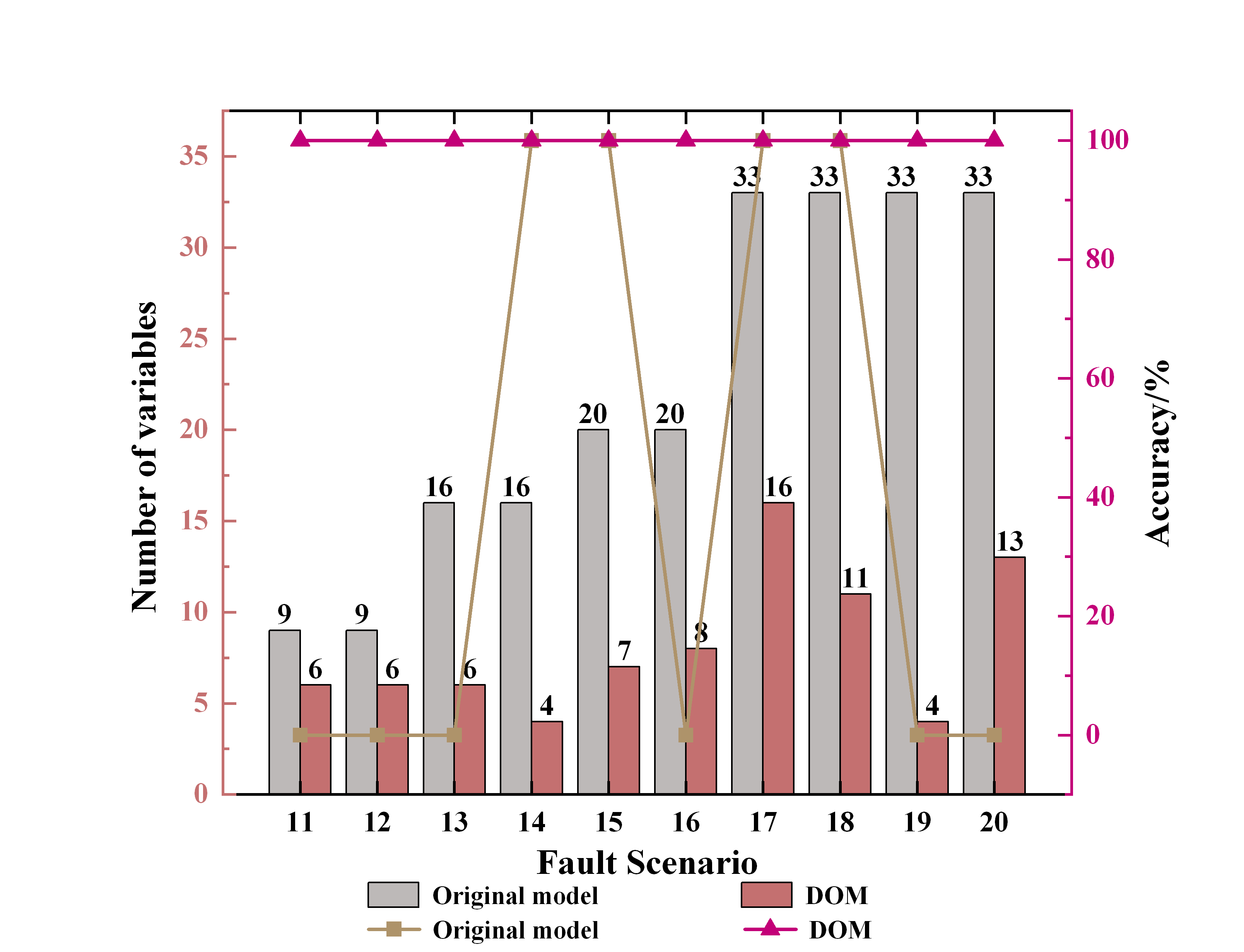}%
\centering
}
\subfigure[Multi-section fault scenarios.]{\includegraphics[width=8cm]{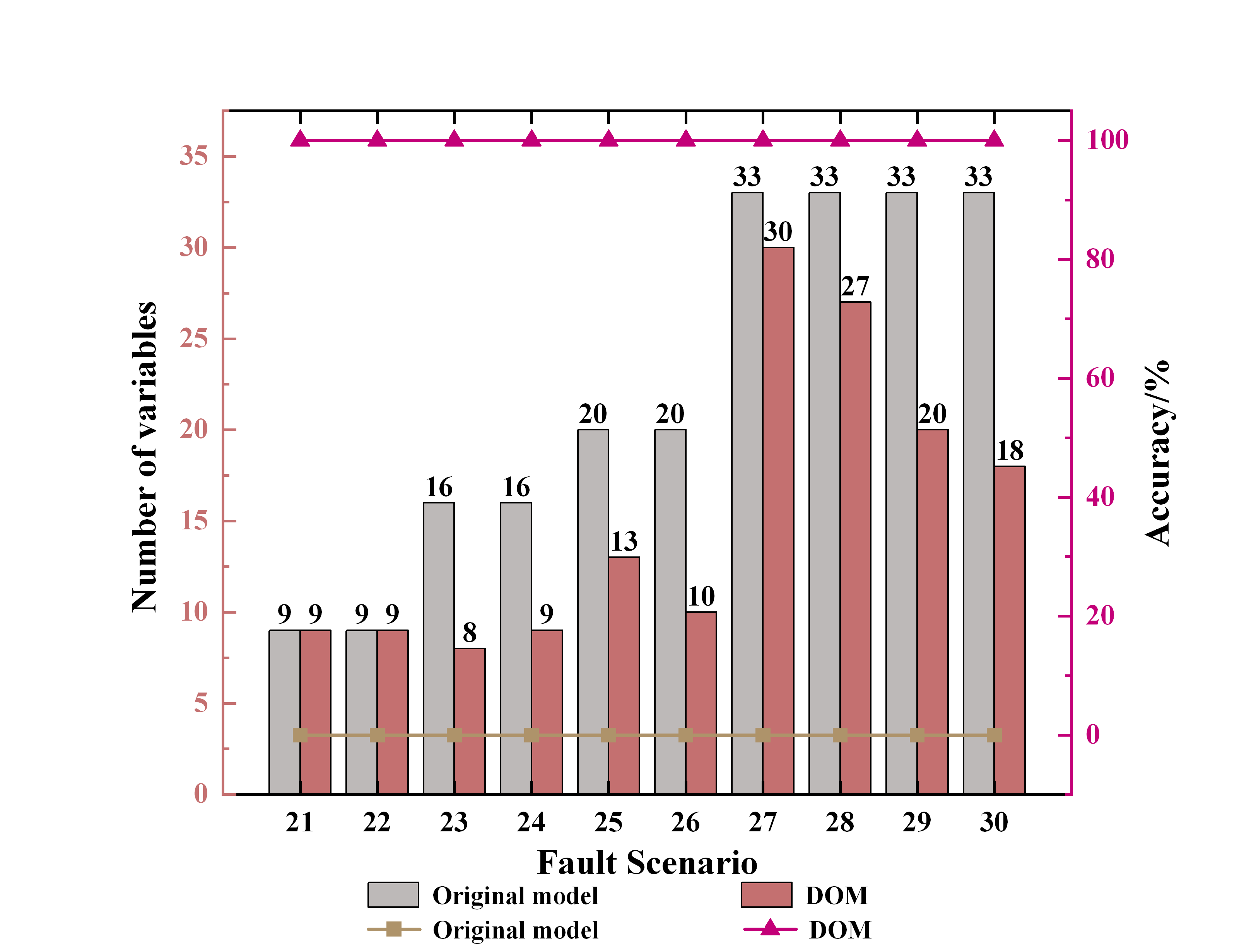}%
\centering
}

\caption{Comparison of variables and accuracy.}
\label{fig7}
\end{figure}

Based on the results in Fig. 6, DOM achieved 100\% accuracy across all fault scenarios, whereas the original model failed to locate faults in some double-section and all multi-section scenarios. This illustrates DOM’s ability to overcome the original model’s limitations in handling multi-section faults. Furthermore, DOM reduces the number of variables compared to the original model, with reductions varying across scenarios. Even when the number of variables remains constant (The independent regions involved in the faulty sections encompass the entire distribution network), the complexity of the objective function is reduced, as DOM's switching function involves only the sections within the independent region of the node.

Next, this paper presents experimental statistics on the average runtime per trial (based on 40 experiments) for all fault scenarios, with detailed results shown in Tab. 5-7.

\begin{table}
\centering
\caption{Comparison of average runtime for single-section fault scenarios}
\begin{tabular}{cccc}
\hline
\multirow{2}*{Fault scenario} & \multicolumn{2}{c}{Average runtime/s}      &        \multirow{2}*{Decrease/\%} \\
\cline{2-3}

~ & Original model  & DOM  &    ~                   \\
\hline
1 & 1.056 & 0.637 & 39.7\\
2 & 1.026 & 0.816 & 20.5\\
3 & 2.054 & 0.565 & 72.5\\
4 & 1.827 & 0.693 & 62.1\\
5 & 3.428 & 0.739 & 78.4\\
6 & 3.664 & 0.598 & 83.7\\
7 & 25.667 & 0.624 & 97.6\\
8 & 25.624 & 0.713 & 97.2\\
9 & 26.511 & 0.602 & 97.7\\
10 & 26.590 & 0.918 & 96.5\\
\hline
\end{tabular}
\end{table}

\begin{table}
\centering
\caption{Comparison of average runtime for double-section fault scenarios}
\begin{tabular}{cccc}
\hline
\multirow{2}*{Fault scenario} & \multicolumn{2}{c}{Average runtime/s}      &        \multirow{2}*{Decrease/\%} \\
\cline{2-3}

~ & Original model  & DOM  &    ~                   \\
\hline
11 & 1.104 & 0.841 & 23.8\\
12 & 1.082 & 0.833 & 23.0\\
13 & 2.154 & 0.773 & 64.1\\
14 & 2.105 & 0.717 & 65.9\\
15 & 3.771 & 0.924 & 75.5\\
16 & 3.639 & 0.955 & 73.8\\
17 & 27.140 & 1.930 & 92.9\\
18 & 26.482 & 1.369 & 94.8\\
19 & 26.550 & 0.687 & 97.4\\
20 & 25.814 & 1.565 & 93.9\\
\hline
\end{tabular}
\end{table}

\begin{table}
\centering
\caption{Comparison of average runtime for multi-section fault scenarios}
\begin{tabular}{cccc}
\hline
\multirow{2}*{Fault scenario} & \multicolumn{2}{c}{Average runtime/s}      &        \multirow{2}*{Decrease/\%} \\
\cline{2-3}

~ & Original model  & DOM  &    ~                   \\
\hline
21 & 1.103 & 1.054 & 4.4\\
22 & 1.136 & 0.932 & 18.0\\
23 & 2.257 & 0.949 & 58.0\\
24 & 2.107 & 1.096 & 48.0\\
25 & 3.894 & 1.487 & 61.8\\
26 & 3.628 & 1.147 & 68.4\\
27 & 27.067 & 19.098 & 29.4\\
28 & 28.850 & 16.977 & 41.2\\
29 & 26.144 & 1.236 & 95.8\\
30 & 27.138 & 2.397 & 91.7\\
\hline
\end{tabular}
\end{table}

Based on the experimental results in Fig. 6 and Tab. 5-7, it is clear that the runtime of DOM is generally shorter than that of the original model, with a maximum decrease of 97.7\%. For single-section faults, DOM primarily reduces runtime. For double-section and multi-section faults, DOM not only reduces runtime but also accurately identifies the faulty sections. Across all fault scenarios, the reduction in runtime becomes more significant as the number of distribution network nodes increases. This is because the original model must account for all sections, while DOM limits the computation to a smaller subset, thereby simplifying the objective function. Consequently, the introduction of DOM represents a substantial advancement, with potential applications in fault location for large-scale distribution networks. Regardless of the optimization algorithm used, DOM improves computational efficiency.

Finally, this paper presents a statistical analysis of the Ising model parameters for both the original model and DOM. Ising model was proposed by Wilhelm Lenz in 1920 to explain phase transitions in ferromagnetic materials. Ernst Ising subsequently derived the analytical solution of the one-dimensional case in 1924\cite{29}. Introduced as a simplified framework for characterizing the macroscopic magnetism of ferromagnetic and related magnetic materials, the model’s Hamiltonian is typically expressed as Eq. (26).

\begin{equation}
H=\sum_{i=1}^{N}{h}_{i}{s}_{i}+\sum_{1 \le i < j \le N}{J}_{ij}{s}_{i}{s}_{j}
\end{equation}

where $N$ is the number of spins, ${s}_{i}\in \{-1,1\}$ denotes the spin state of the magnetic lattice in physics, ${s}_{i}=1$ represents the up-spin state, ${s}_{i}=-1$ represents the down-spin state; ${J}_{ij}$ denotes the interaction strength between two lattice sites, ${J}_{ij}\ne 0$ if the two sites are adjacent, and ${J}_{ij}= 0$ otherwise; ${h}_{i}$ is the coefficient representing the effect of the external magnetic field on site ${s}_{i}$. When abstracted from their physical interpretation, $h$ and $J$ in the Ising model denote the linear-term vector and the quadratic-term matrix of the optimization formulation, respectively, where ${h}^{T}=({h}_{1},{h}_{2},...,{h}_{n})$, matrix $J$ is defined in Eq. (27).

\begin{equation}
    J=\begin{pmatrix}
 &{J}_{12}  &{J}_{13}  & \cdots  &{J}_{1j} \\ 
 &  &{J}_{22}  & \cdots &{J}_{2j} \\ 
 &  &  & \cdots &  \cdots \\ 
 &  &  &  & {J}_{ij}\\ 
 &  &  &  & 
\end{pmatrix}
\end{equation}

The statistical results of the value ranges for ${h}^{T}$ and $J$ are shown in Tab. 8.

\begin{table*}
\centering
\caption{Comparison of Ising model parameters}
\begin{tabular}{ccccc}
\hline
\multirow{2}*{Fault scenario} & \multicolumn{2}{c}{Range of ${h}^{T}$}      &       \multicolumn{2}{c}{Range of ${J}$} \\
\cline{2-3}
\cline{4-5}
~ & Original model  & DOM  &    Original model   & DOM               \\
\hline
1 & [-35.75, -3.75] & [-5.25, 2.75] & [-3.75, 8.25] &[-0.75, 1.25]\\
2 & [-29.75, -7.75] & [-4.25, 1.25] & [-3.75, 8.25] &[1.25, 2.25]\\
3 & [-107.50, -5.50]  & [1.25, 1.25]  & [-6.75, 14.25] &[0.00, 0.00]\\
4 & [-100.50, 52.50] & [-6.50, 2.50] & [0.25, 12.25] &[1.25, 3.25]\\
5 & [-54.50, -22.50] & [-6.50, 2.50] & [1.25, 7.25]  &[1.25, 3.25]\\
6 & [-60.50, -22.50] & [-1.00, 0.00]     & [1.25, 7.25] &[1.25, 1.25]\\
7 & [-228.75, -38.75] & [-1.25, 0.25] & [1.25, 17.25] &[1.25, 2.25]\\
8 & [-234.75, -38.75] & [-4.25, -1.25] & [1.25, 17.25] &[1.25, 2.25]\\
9 & [-255.75, 47.25] & [-1.00, 0.00] & [-6.75, 19.25] &[1.25, 1.25]\\
10 &[-544.75, -136.75] & [-16.25, 6.25] & [-14.75, 29.25] &[1.25, 6.25]\\
11 &[-30.25, -3.25] & [-2.50, 0.50] & [-3.75, 8.25] &[-0.75, 2.25]\\
12 &[-35.25, 0.75] & [-5.50, 2.50] & [-3.75, 8.25] &[-0.75, 2.25]\\
13 &[-93.00, -29.00] & [-8.00, 2.00] & [-6.75, 14.25] &[0.00, 3.25]\\
14 &[-113.00, -17.00] & [-2.00, 2.00] & [-6.75, 14.25] &[0.25, 0.25]\\
15 &[-54.00, -22.00] & [-6.75, -0.75] & [1.25, 7.25] &[0.25, 3.25]\\
16 &[-56.00, -22.00] & [-4.00, 0.00] & [1.25, 7.25] &[0.25, 2.25]\\
17 &[-224.25, -38.25] & [-77.00, -5.00] & [1.25, 17.25] &[0.25, 11.25]\\
18 &[-224.25, -38.25] & [-22.75, -1.75] & [1.25, 17.25] &[0.25, 7.25]\\
19 &[-528.25, -174.25] & [-2.00, 2.00] & [-14.75, 29.25] &[0.25, 1.25]\\
20 &[-455.25, 28.75] &[-19.25, -0.25] & [-5.75, 26.25] &[-4.75, 5.25]\\
21 &[-17.75, -7.75] &[-4.75, -0.75] & [1.25, 4.25] &[0.25, 2.25]\\
22 &[-29.75, -2.75] &[-5.00, 3.00] & [-3.75, 8.25] &[-0.75, 2.00]\\
23 &[-104.50, -16.50] &[-4.50, 1.50] & [-6.75, 14.25] &[0.25, 3.25]\\
24 &[-112.00, -16.00] &[-6.25, 1.75] & [-6.75, 14.25] &[0.25, 3.25]\\
25 &[-49.00, -21.00] &[-5.25, -0.25] & [1.25, 7.25] &[0.25, 3.25]\\
26 &[-47.50, -20.50] &[-3.00, 1.00] & [1.25, 7.25] &[0.25, 3.25]\\
27 &[-229.75, -37.75] &[-84.00, -6.00] & [1.25, 17.25] &[0.25, 11.25]\\
28 &[-219.25, -37.25] &[-74.25, -5.75] & [1.25, 17.25] &[0.25, 11.25]\\
29 &[-252.75, 52.25] &[-28.50, 1.50] & [-6.75, 19.25] &[0.00, 6.00]\\
30 &[-563.25, -171.25] &[-19.50, -0.50] & [-14.75, 29.25] &[-4.75, 5.25]\\
\hline
\end{tabular}
\end{table*}

As shown in Tab. 8, DOM significantly reduces the parameter value ranges, which reflects the coupling strength, simplifying the Ising model. The core advantage of DOM in reducing computational complexity is inherently universal. Since these improvements are rooted in the optimization of the model architecture itself, the resulting benefits are solver-agnostic, ensuring that any optimization algorithm or solver can leverage this enhanced solvability.

In summary, DOM reduces model complexity, minimizes number of variables, coupling strength, and effectively handles multi-section faults. Moreover, by narrowing the range of fault-prone sections, it demonstrates significant scalability potential for large-scale, complex distribution network structures.

\subsection{Robustness analysis and industrial deployment strategy}

As indicated by Eq. (18), the formulation of DOM relies on the prior knowledge of the number of faulty sections $n$. In practical engineering, however, the exact number of faulty sections is typically unknown. Therefore, this paper conducts experiments on the robustness of DOM, aiming to evaluate whether accurate localization can be achieved when the preset number of faulty sections mismatches the actual one, and provides a deployment-ready workflow.

First, this paper presents a deployment-ready workflow for practical engineering, as detailed in Algorithm 2.

\begin{algorithm}
\caption{Deployment-ready workflow for DOM}
\label{alg:workflow}
\begin{algorithmic}[1]
\Require Topology diagram of the distribution network, number of nodes in distribution network $q$, node current information uploaded by FTU, overcurrent vector set $G$.
\State Initialize number of faulty sections: $n=1$, maximum search limit for the number of faulty sections ${n}_{max}=5$, empty set of visited states: $Visited = \emptyset$, and candidate set $U = \{1, 2, ..., n_{max}\}$.

\While{$n \leq {n}_{max}$}
  \State Construct and solve DOM with $n$, record the output number of faulty sections $n'$
  \State Add $n$ to $Visited$.
  \If{$n==n'$}
      \State Output the current localization result of DOM.
      \State \textbf{break}    //Terminate loop when matched
  \ElsIf{$n' \in Visited$ \textbf{or} $n' > {n}_{max}$}
  \If{$U \setminus Visited \neq \emptyset$}
      \State Select $k \in U \setminus Visited$.
      \State $n = k$.   // Explore in the complement set
  \Else
      \State Appropriately increase the value of $n_{max}$ and re-execute Algorithm 2.
  \EndIf  

  \Else
      \State $n=n'$.
  \EndIf  
\EndWhile

\If{$n > {n}_{max}$}
    \State Appropriately increase the value of $n_{max}$ and re-execute Algorithm 2.
\EndIf

\Ensure Final localized faulty sections.
\end{algorithmic}
\end{algorithm}

The experimental results in subsection 5.1 indicate that as long as the solver's performance is sufficient to guarantee a global optimal solution, the output of DOM will be the correct fault localization result when the input fault number perfectly matches the actual value. This provides a crucial guarantee for the effective implementation of the proposed workflow. In practical operation, the number of faulty sections $n$ starts from 1 for the iterative solving process. Theoretically, by continuously increasing $n$, a state will eventually be reached where the number of output faulty sections aligns with the input. At this point, the correctness of the solution is verified, and the algorithm can then output the final result.

The logic of the deployment-ready workflow in Algorithm 2 is as follows: Initially, the candidate search space $U$ is defined up to $n_{max}$, and $Visited$ set is introduced to record explored states. Starting from $n=1$, if the output $n'$ equals the input $n$, the localization result is directly output. If $n' \neq n$, the algorithm typically updates $n$ to the fault count $n'$ produced by the current DOM calculation. This is attributed to the inherent robustness of DOM; even if the input $n$ is inaccurate, the model's output is still likely to equal or approach the actual number of faulty sections (which will be verified in subsequent experiments).

Crucially, Algorithm 2 introduces a logic to prevent infinite loops and handle boundary conditions: if the output $n'$ has already been visited or exceeds the current limit $n_{max}$, the algorithm will select an unexplored state from the difference set $U \setminus Visited$. If the difference set $U \setminus Visited$ is empty, meaning all elements in $U$ have been attempted, or if the candidate set $U$ is completely traversed without reaching a match, Algorithm 2 will appropriately increase the value of $n_{max}$, redefine the candidate set $U$, and re-execute. This method effectively avoids blind enumeration, thereby reducing the number of calculations and improving localization efficiency. Most existing studies use 3 as the maximum number of faulty sections\cite{30,31,32}, indicating that this is a recognized research boundary with practical value in both academia and industry. Therefore, the upper limit for faulty sections in this workflow is set to 5 to prevent excessive iterations in extreme cases; this limit can also be adjusted based on historical fault cases in actual distribution networks. Finally, the objective function of DOM only needs to be constructed once in the entire workflow, as only the number of faulty sections $n$ changes during the solving process while the remaining parts remain constant.

Admittedly, the deployment-ready workflow in Algorithm 2 introduces additional solver calls depending on the specific case, which inevitably brings extra computational overhead and impacts overall efficiency. However, compared with the traditional mathematical model (Eq. (5)), the proposed DOM offers two distinct advantages. First, by significantly reducing model complexity, DOM lowers the computational burden, enabling high-performance exact solvers (e.g., Gurobi) to provide accurate localization results within a short time, even during iterative execution. In contrast, the original mathematical model contains logical OR and absolute values, which is extremely challenging for exact solvers to handle efficiently; when solved via heuristic algorithms, their inherent stochasticity cannot guarantee accurate localization results. Second, the penalty terms in the original model are constructed based on the minimum fault set theory, meaning the model is biased toward the solution with the fewest faulty sections, which can lead to incorrect localization results. For instance, if a 1-section fault and a 3-section fault yield identical objective values (excluding the penalty), the model will erroneously prioritize the 1-section result due to its smaller penalty. DOM effectively avoids this situation.

In this paper, experiments are conducted for all test cases in Tab. 2-4 based on the workflow of Algorithm 2. The experimental results are summarized in Tab. 9.

\begin{table*}
\centering
\caption{Experimental results of various fault scenarios under the workflow of Algorithm 2}
\label{Tab1}
\begin{tabular}{ccccc}
\hline

Fault scenario & \makecell{Actual number of \\ faulty sections} & \makecell{Number of \\ solver calls} & \makecell{Evolution of the \\ output number of faulty sections} &	Whether correct \\
\hline
1 & 1 & 1 & 1 & yes \\
2 & 1 & 1 & 1 & yes \\
3 & 1 & 1 & 1 & yes \\
4 & 1 & 1 & 1 & yes \\
5 & 1 & 1 & 1 & yes \\
6 & 1 & 1 & 1 & yes \\
7 & 1 & 1 & 1 & yes \\
8 & 1 & 1 & 1 & yes \\
9 & 1 & 1 & 1 & yes \\
10 & 1 & 1 & 1 & yes \\
11 & 2 & 2 & 2 $\rightarrow$ 2 & yes \\
12 & 2 & 2 & 2 $\rightarrow$ 2 & yes \\
13 & 2 & 2 & 2 $\rightarrow$ 2 & yes \\
14 & 2 & 2 & 2 $\rightarrow$ 2 & yes \\
15 & 2 & 2 & 2 $\rightarrow$ 2 & yes \\
16 & 2 & 2 & 2 $\rightarrow$ 2 & yes \\
17 & 2 & 2 & 2 $\rightarrow$ 2 & yes \\
18 & 2 & 2 & 2 $\rightarrow$ 2 & yes \\
19 & 2 & 2 & 2 $\rightarrow$ 2 & yes \\
20 & 2 & 2 & 2 $\rightarrow$ 2 & yes \\
21 & 3 & 2 & 3 $\rightarrow$ 3 & yes \\
22 & 3 & 2 & 3 $\rightarrow$ 3 & yes \\
23 & 3 & 2 & 3 $\rightarrow$ 3 & yes \\
24 & 4 & 3 & 3 $\rightarrow$ 4 $\rightarrow$ 4 & yes \\
25 & 4 & 3 & 3 $\rightarrow$ 4 $\rightarrow$ 4 & yes \\
26 & 5 & 3 & 3 $\rightarrow$ 5 $\rightarrow$ 5 & yes \\
27 & 3 & 2 & 3 $\rightarrow$ 3 & yes \\
28 & 4 & 3 & 3 $\rightarrow$ 4 $\rightarrow$ 4 & yes \\
29 & 3 & 2 & 3 $\rightarrow$ 3 & yes \\
30 & 4 & 2 & 4 $\rightarrow$ 4 & yes \\

\hline
\end{tabular}
\end{table*}

Tab. 9 presents the experimental results of the Algorithm 2 workflow. In all test cases, the input number of faulty sections $n$ is set to 1. The experimental results demonstrate that DOM exhibits considerable robustness under this workflow: even when the input $n$ differs from the actual value, the model still maintains a high probability of directly outputting the correct number of faulty sections in the first solve (as shown in Cases 11-23, where an input of 1 yields the actual number of faulty sections). Furthermore, DOM progressively approaches the actual number of faulty sections during the solving process based on the provided number of faulty sections, eventually achieving accurate localization.

\subsection{Fault tolerance analysis under information distortion}
As the scale of power distribution systems continues to expand, the fault information derived from FTUs may be subject to distortion. The specific causes include:

\textbf{Environmental interference:} Since most terminal indication and communication devices are installed outdoors, they are highly vulnerable to external environmental factors, which can reduce the accuracy and stability of the collected information.

\textbf{Communication transmission errors:} The acquired fault information may also experience distortion during the communication process when uploaded through the network.

This paper further evaluates the tolerance performance of DOM and compares it with the original QUBO model to verify DOM’s capability for accurate fault localization under conditions of information distortion. According to Ref. \cite{30,31,33}, such information distortion can be classified into three main categories: missed alarm, false alarm, and directional misjudgment.

\textbf{1) Missed alarm:} Missed alarm implies that despite a fault current flowing through a specific node, the FTU neither detects nor reports it. Consequently, the FTU outputs a state of 0, whereas the correct state for that node should be 1 or -1.

\textbf{2) False alarm:} False alarm occurs when the FTU incorrectly registers fault information for a node that has no fault current flowing through it, often caused by equipment faults or signal interference. Consequently, the FTU outputs a state of 1 or -1 instead of the correct value of 0.

\textbf{3) Directional misjudgment:} A directional misjudgment happens when the FTU misinterprets the flow direction of an existing fault current at a node. This is often caused by detection errors, reversed transformer polarity, or heavy signal interference. Consequently, the FTU outputs a state of -1 (or 1), whereas the true state should be 1 (or -1).

On this basis, several fault scenarios are designed in this paper to account for information distortion. Because the original QUBO model is unsuitable for multi-section fault scenarios, all double-section fault cases used for the fault-tolerance evaluation are drawn from the scenarios in Fig. 6(b) where the original QUBO model can also achieve accurate localization. This selection ensures that the presence of multi-section faults does not bias the accuracy of the QUBO model. The corresponding fault scenarios are summarized in Tab. 10. To facilitate reproducibility, Tab. 11 details the information uploaded by the FTU before and after distortion, as well as the corresponding distortion types, for every test case in Tab. 10.

Specifically, the selection logic for these distortion locations can be divided into three categories. First, once continuous distortions occur at the main trunk nodes close to the main power source (e.g., fault scenarios 4, 9 and 13), it is equivalent to negating the global energy source, posing a severe challenge to the solving process. Second, the distortion of coupling nodes (e.g., fault scenarios 7, 8 and 10) severely interferes with the current splitting logic, which easily traps the optimization algorithm in local optima. Finally, the distorted nodes on the terminal independent regions (e.g., fault scenarios 1, 3 and 6) are used to test the model's anti-interference capability when distorted signals exist in non-associated regions.

In addition to the targeted design of distortion locations, in terms of distortion types, this paper not only includes single missed alarms, false alarms, and directional misjudgments, but also specifically introduces compound distortions (e.g., multiple types of errors occurring simultaneously in fault scenarios 3, 14 and 15). Furthermore, the distortion rate in the test cases of Tab. 10 can reach up to 33.3\%. This design, combining extreme distortion locations, complex distortion types, and high distortion rates, comprehensively covers various representative cases in distribution network fault location, thereby enabling the rigorous validation of the fault-tolerance capability of DOM.
\begin{table*}
\centering
\caption{Fault scenarios in distribution networks with information distortion}
\label{Tab1}
\begin{tabular}{ccccc}
\hline
\makecell{Fault \\ scenario } & \makecell{Type of \\ distribution network} & \makecell{Faulty \\ section(s) } & \makecell{Signal \\ distortion} & \makecell{DG \\ access status}\\  
\hline

1 &  \multirow{3}*{7 nodes with distributed power} & ${L}_{4}$ & ${S}_{7}$ & /   \\

2 &  ~ & ${L}_{5}$ & ${S}_{4}$ & $k=1$  \\

3 &  ~ & ${L}_{2}$ & ${S}_{5},{S}_{6}$ & $k=1$  \\

4 &  \multirow{3}*{9 nodes with distributed power} & ${L}_{4}$ & ${S}_{1},{S}_{2},{S}_{3}$ & $k=1$  \\

5 &  ~ & ${L}_{7}$ & ${S}_{5},{S}_{6}$ & $k=1$  \\

6 &  ~ & ${L}_{7}$ & ${S}_{9}$ & /  \\

7 &  & ${L}_{12}$ & ${S}_{2},{S}_{5},{S}_{8},{S}_{9},{S}_{10}$ & $k1=k2=1$   \\

8 &  16 nodes with distributed power & ${L}_{14}$ &${S}_{1},{S}_{3},{S}_{4},{S}_{10},{S}_{11}$ & $k1=1, k2=0$ \\

9 &  & ${L}_{8},{L}_{11}$ &${S}_{1},{S}_{2},{S}_{3},{S}_{4},{S}_{9}$ & $k1=1, k2=0$ \\

10 &  & ${L}_{6}$ & ${S}_{2},{S}_{3}$ & / \\

11 & 20 nodes with single power & ${L}_{19}$ &${S}_{1},{S}_{2}$ & / \\

12 &  & ${L}_{6},{L}_{12}$ &${S}_{2},{S}_{3},{S}_{5},{S}_{9},{S}_{10}$ & / \\

13 &  & ${L}_{23}$ &${S}_{2},{S}_{3}$ & / \\

14 & 33 nodes with single power & ${L}_{8},{L}_{22}$ &${S}_{3},{S}_{4},{S}_{11},{S}_{20},{S}_{31}$ & / \\

15 &  & ${L}_{25},{L}_{33}$ &${S}_{1},{S}_{6},{S}_{15},{S}_{19},{S}_{22}$ & / \\

16 & \multirow{2}*{IEEE 33 nodes with distributed power} & ${L}_{22}$ &${S}_{2},{S}_{13},{S}_{20}$ & $k1=1,k2=k3=0$  \\

17 & ~ & ${L}_{33}$ &${S}_{4},{S}_{12},{S}_{13},{S}_{19},{S}_{27}$ & $k1=k2=k3=1$  \\
\hline
\end{tabular}
\end{table*}

\begin{table*}
\centering
\caption{Comparison of information uploaded by FTU before and after distortion and the distortion types}
\label{Tab1}
\begin{tabular}{cccc}
\hline
\makecell{Fault scenario } &  \makecell{Original information \\ uploaded by FTU } & \makecell{Distorted information \\ uploaded by FTU} & \makecell{Type of distortion}\\  
\hline
1 &  [0,0,0,1,0,0,\textbf{0}]  &   [0,0,0,1,0,0,\textbf{1}] & false alarm\\

2 &  [0,0,0,\textbf{1},1,-1,-1]  &  [0,0,0,\textbf{-1},1,-1,-1] &  directional misjudgment\\

3 &  [1,1,0,-1,\textbf{-1},\textbf{-1},-1]   &   [1,1,0,-1,\textbf{1},\textbf{0},-1] & missed alarm + directional misjudgment\\

4 &  [\textbf{1},\textbf{1},\textbf{1},1,-1,-1,0,0,0]   &   [\textbf{-1},\textbf{-1},\textbf{-1},1,-1,-1,0,0,0] & directional misjudgment\\

5 &  [1,1,1,-1,\textbf{-1},\textbf{-1},1,0,0]  &    [1,1,1,-1,\textbf{1},\textbf{1},1,0,0] & directional misjudgment\\

6 & [1,1,1,0,0,0,1,0,\textbf{0}]  & [1,1,1,0,0,0,1,0,\textbf{1}] & false alarm\\

7 & \makecell{[1,\textbf{1},1,-1,\textbf{-1},-1,-1,\textbf{-1} \\ \textbf{1},\textbf{-1},-1,1,0,0,0,0]}   &  
\makecell{[1,\textbf{-1},1,-1,\textbf{1},-1,-1,\textbf{1} \\ \textbf{-1},\textbf{1},-1,1,0,0,0,0]}  & directional misjudgment\\

8 & \makecell{[\textbf{1},1,\textbf{-1},\textbf{1},1,1,0,0 \\ -1,\textbf{-1},\textbf{-1},0,1,1,0,0]}   & 
\makecell{[\textbf{-1},1,\textbf{1},\textbf{-1},1,1,0,0 \\ -1,\textbf{1},\textbf{1},0,1,1,0,0]}  & directional misjudgment\\

9 & \makecell{[\textbf{1},\textbf{1},\textbf{1},\textbf{1},1,1,1,1 \\ \textbf{1},1,1,0,0,0,0,0]}  & 
\makecell{[\textbf{-1},\textbf{-1},\textbf{-1},\textbf{-1},1,1,1,1 \\ \textbf{-1},1,1,0,0,0,0,0]}  & directional misjudgment\\

10 & \makecell{[1,\textbf{1},\textbf{1},1,1,1,0,0,0,0 \\ 0,0,0,0,0,0,0,0,0,0]} & \makecell{[1,\textbf{0},\textbf{0},1,1,1,0,0,0,0 \\ 0,0,0,0,0,0,0,0,0,0]}  & missed alarm\\

11 & \makecell{[\textbf{1},\textbf{1},0,0,0,0,0,0,0,0 \\ 0,0,0,1,0,0,0,0,1,0]} & \makecell{[\textbf{0},\textbf{0},0,0,0,0,0,0,0,0 \\ 0,0,0,1,0,0,0,0,1,0]}  & missed alarm\\

12 & \makecell{[1,\textbf{1},\textbf{1},1,\textbf{1},1,0,0,\textbf{1},\textbf{1} \\ 1,1,0,0,0,0,0,0,0,0]} & 
\makecell{[1,\textbf{0},\textbf{0},1,\textbf{0},1,0,0,\textbf{0},\textbf{0} \\ 1,1,0,0,0,0,0,0,0,0]}  & missed alarm\\

13 & \makecell{[1,\textbf{1},\textbf{1},0,0,0,0,0,0,0,0,0,0,0,0,0,0 \\ 0,0,0,0,0,1,0,0,0,0,0,0,0,0,0,0]} & \makecell{[1,\textbf{0},\textbf{0},0,0,0,0,0,0,0,0,0,0,0,0,0,0 \\ 0,0,0,0,0,1,0,0,0,0,0,0,0,0,0,0]}  & missed alarm\\

14 & \makecell{[1,1,\textbf{1},\textbf{1},1,1,1,1,0,0,\textbf{0},0,0,0,0,0,0 \\ 0,1,\textbf{1},1,1,0,0,0,0,0,0,0,0,\textbf{0},0,0]} & 
\makecell{[1,1,\textbf{0},\textbf{0},1,1,1,1,0,0,\textbf{1},0,0,0,0,0,0 \\ 0,1,\textbf{0},1,1,0,0,0,0,0,0,0,0,\textbf{1},0,0]}  & false alarm + missed alarm\\

15 & \makecell{[\textbf{1},1,1,1,1,\textbf{1},0,0,0,0,0,0,0,0,\textbf{0},0,0 \\ 0,\textbf{0},0,0,\textbf{0},1,1,1,1,1,1,1,1,1,1,1]}  & 
\makecell{[\textbf{0},1,1,1,1,\textbf{0},0,0,0,0,0,0,0,0,\textbf{1},0,0 \\ 0,\textbf{1},0,0,\textbf{1},1,1,1,1,1,1,1,1,1,1,1]} & false alarm + missed alarm\\

16 & \makecell{[1,\textbf{1},0,0,0,0,0,0,0,0,0,-1,\textbf{-1},-1,0,0,0 \\ 0,1,\textbf{1},1,1,0,0,0,0,0,0,0,0,0,0,0]}  & \makecell{[1,\textbf{-1},0,0,0,0,0,0,0,0,0,-1,\textbf{1},-1,0,0,0 \\ 0,1,\textbf{-1},1,1,0,0,0,0,0,0,0,0,0,0,0]} & directional misjudgment\\

17 & \makecell{[1,1,-1,\textbf{-1},-1,-1,0,1,1,0,0,\textbf{-1},\textbf{-1},-1,1,1,1 \\ 1,\textbf{1},1,1,-1,0,0,0,-1,\textbf{-1},-1,-1,-1,-1,-1,1]}  & 
\makecell{[1,1,-1,\textbf{1},-1,-1,0,1,1,0,0,\textbf{1},\textbf{1},-1,1,1,1 \\ 1,\textbf{-1},1,1,-1,0,0,0,-1,\textbf{1},-1,-1,-1,-1,-1,1]} & directional misjudgment\\

\hline
\end{tabular}
\end{table*}

Based on the fault scenarios presented in Tab. 10, 40 experiments were conducted on both original QUBO model and DOM to evaluate their accuracy. The experimental results are shown in Fig. 7.

\begin{figure}
\centering\includegraphics[width=\linewidth]{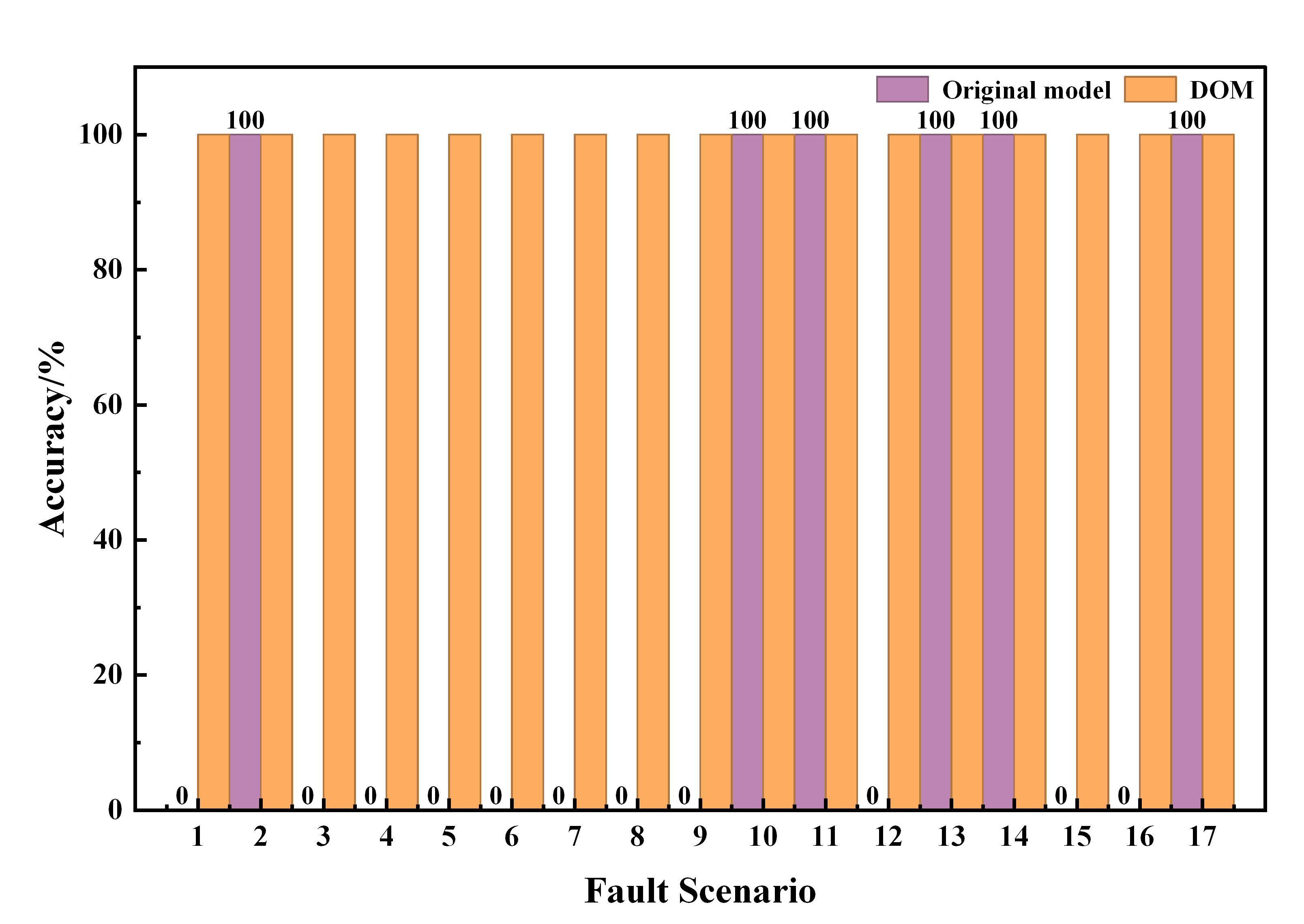}
\caption{Comparison of accuracy between DOM and original QUBO model with information distortion.}
\end{figure}

As shown in Fig. 7, DOM achieved 100\% accuracy across all 17 fault scenarios with information distortion, whereas the original QUBO model failed to identify faults accurately in most scenarios. These results confirm that DOM demonstrates substantially superior tolerance performance compared with the original QUBO model.

\subsection{Considering the switching status of tie switches}
DOM experiments were conducted on a distribution network incorporating tie switches to evaluate their effect on fault location, as shown in Fig. 8.

\begin{figure}
\centering\includegraphics[width=\linewidth]{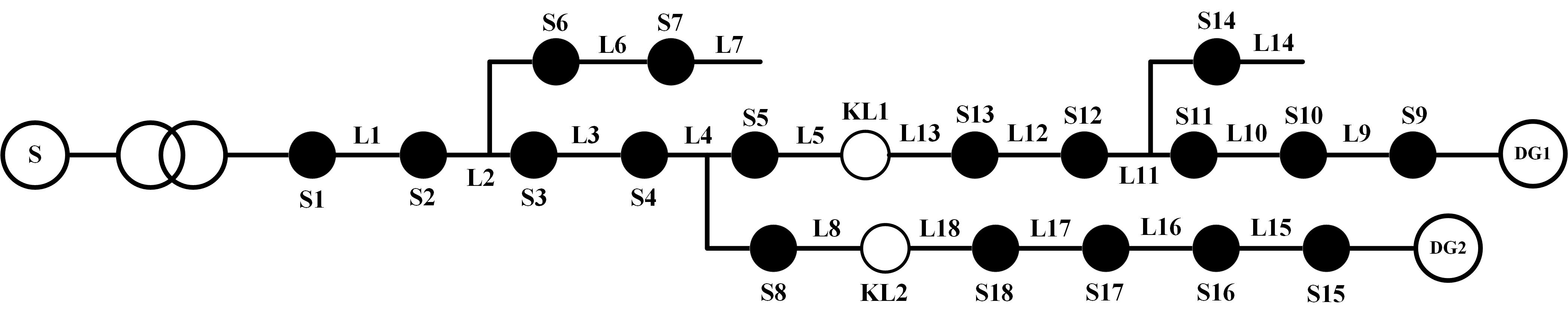}
\caption{Distribution network diagram with tie switches.}
\end{figure}

The distribution network configuration is adapted from Ref. \cite{20}. In Fig. 8, $KL1$ and $KL2$ represent tie switches, while DG1 and DG2 denote distributed generators that remain continuously connected ${k}_{DG1}={k}_{DG2}=1$. When a tie switch is closed ($KL = 1$), the corresponding line is energized; when open ($KL = 0$), the distribution network is partitioned into subnetworks at the location of the tie switch. Minimizing the objective function of each subnetwork is equivalent to minimizing the sum of the objective functions of all subnetworks. Accordingly, a switching function is formulated for each subnetwork, and the overall objective function is obtained by aggregating these subnetwork functions. The minimum value of the overall objective function is then determined through algorithmic optimization. During decoupling, the objective function for each subnetwork is formulated independently, and these resulting DOM sub-objectives are subsequently combined into a global Q matrix for optimization. In real-world distribution networks, the real-time status of tie switches is deterministically known and fixed, directly obtainable from SCADA/EMS. Consequently, the application of DOM requires only a single decoupling operation based on the current $KL$ status, thereby completely avoiding the computational overhead of enumerating alternative $KL$ statuses. However, strictly for the purpose of comprehensive evaluation in our simulation experiments, this paper intentionally enumerated all possible $KL$ statuses. The objective is to rigorously verify the robustness of the proposed DOM in adapting to different tie-switch configurations, and to demonstrate its capability to precisely locate fault sections under any given $KL$ status. The decoupled network configurations under different $KL$ statuses are illustrated in Fig. 9(a)-(d).

\begin{figure}
\centering
\subfigure[$KL = \lbrack 0,0 \rbrack$.]{
\includegraphics[width=\linewidth]{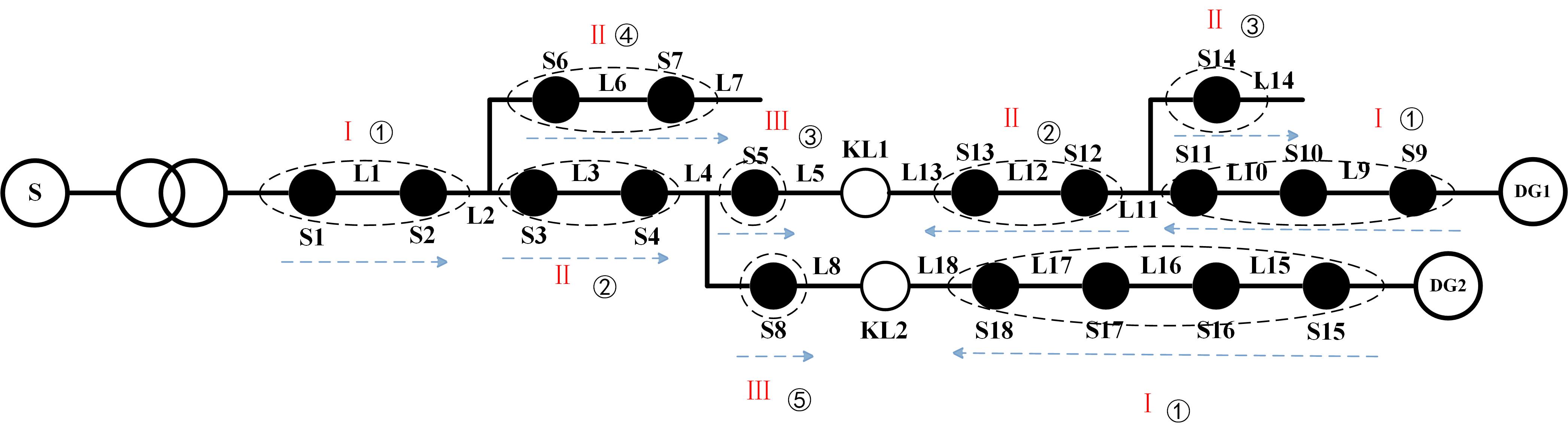}%
}
\subfigure[$KL = \lbrack 0,1 \rbrack$.]{\includegraphics[width=\linewidth]{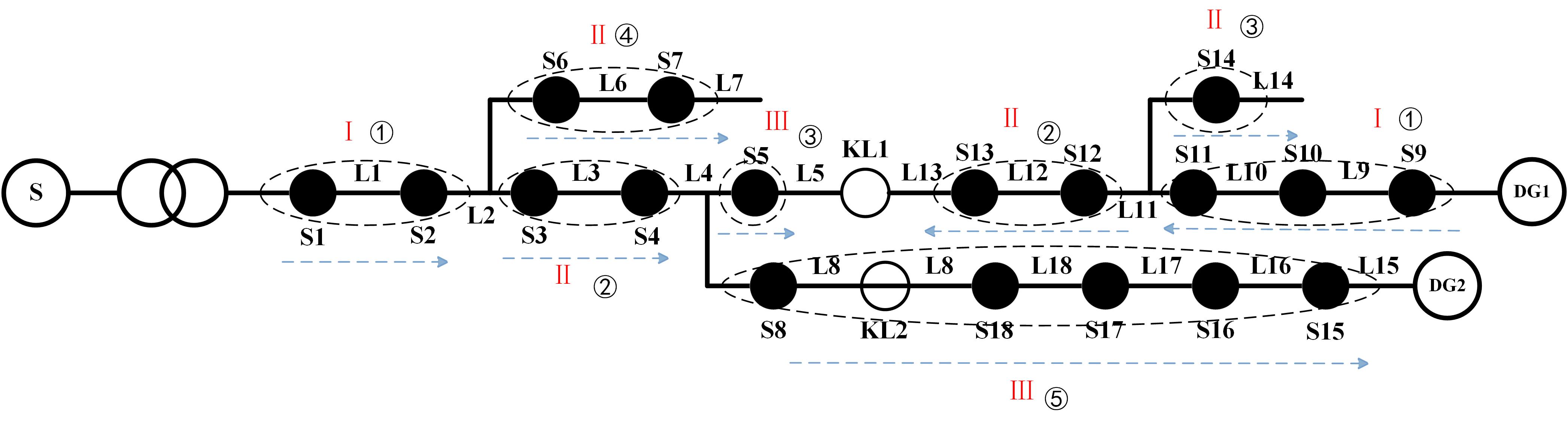}%
\centering
}
\subfigure[$KL = \lbrack 1,0 \rbrack$.]{\includegraphics[width=\linewidth]{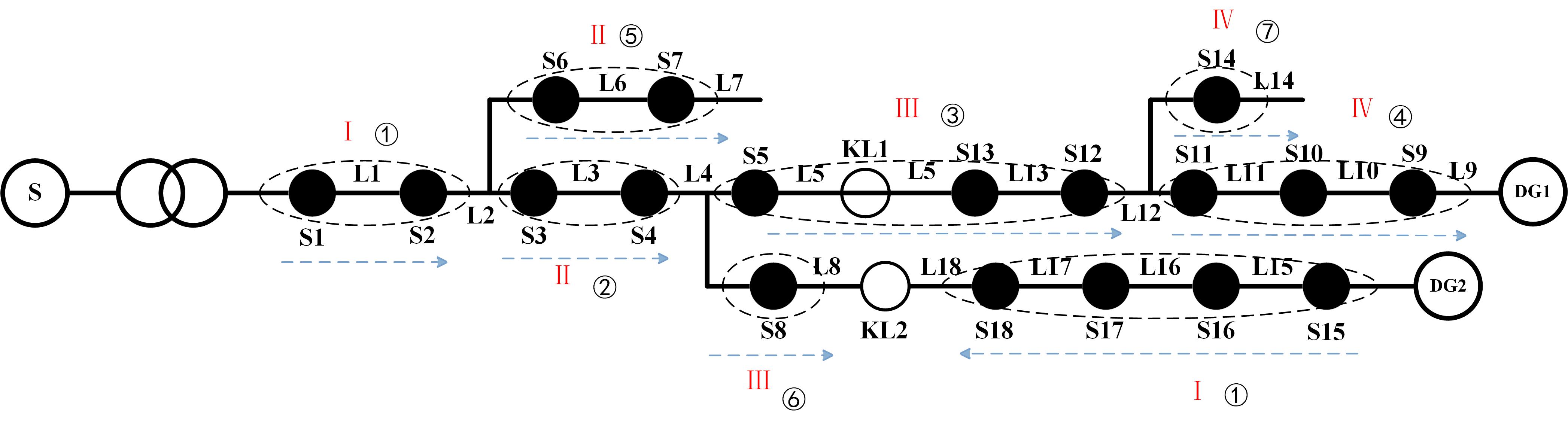}%
\centering
}
\subfigure[$KL = \lbrack 1,1 \rbrack$.]{\includegraphics[width=\linewidth]{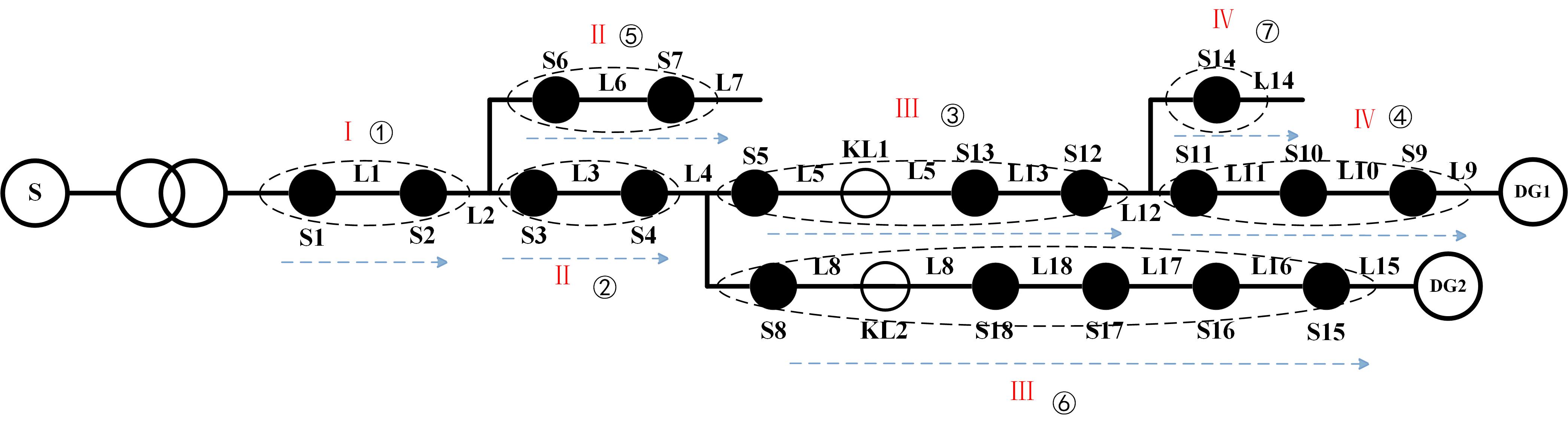}%
\centering

}
\caption{Decoupled distribution network diagram with tie switches.}
\label{fig10}
\end{figure}

The specific numerical examples and corresponding experimental results are presented in Tab. 12. For each scenario, 40 independent trials were conducted.

\begin{table*}
\centering
\caption{Fault scenarios in distribution networks with tie switches}
\label{Tab2}
\begin{tabular}{ccccc}
\hline
Fault scenario & Faulty section(s) & Status of $KL$ & Signal distortion & Accuracy(\%) \\
\hline
1 & ${L}_{10}$ & [0,0] & none & 100 \\
2 & ${L}_{10}$ & [0,1] & ${S}_{9}$ & 100 \\
3 & ${L}_{10}$ & [1,0] & none & 100 \\
4 & ${L}_{10}$ & [1,1] & none & 100 \\
5 & ${L}_{5},{L}_{13}$ & [0,0] & ${S}_{12}$ & 100 \\
6 & ${L}_{5},{L}_{13}$ & [0,1] & none & 100 \\
7 & ${L}_{7},{L}_{11}$ & [1,0] & none & 100 \\
8 & ${L}_{7},{L}_{11}$ & [1,1] & none & 100 \\
9 & ${L}_{5},{L}_{7},{L}_{8},{L}_{9}$ & [0,0] & none & 100 \\
10 & ${L}_{5},{L}_{7},{L}_{8},{L}_{9}$ & [0,1] & ${S}_{6},{S}_{16}$ & 100 \\
11 & ${L}_{6},{L}_{14},{L}_{17}$ & [1,0] & none & 100 \\
12 & ${L}_{6},{L}_{14},{L}_{17}$ & [1,1] & ${S}_{18}$ & 100 \\
\hline
\end{tabular}
\end{table*}

As evidenced by the experimental results in Tab. 12, DOM is insensitive to the opening and closing of tie switches in the distribution network and accurately locates the faulty section under all four KL configurations. Drawing on subections 5.1-5.4, its advantages over the original QUBO model can be summarized as follows: 

\textbf{(1)} Reduced model complexity (Concludes required variables and coupling strength). 

\textbf{(2)} The ability to handle multi-section faults.

\textbf{(3)} Robustness against input parameter mismatch.

\textbf{(4)} Robustness to distorted scenarios, yielding enhanced fault tolerance. 

\textbf{(5)} Invariance with respect to the switching status of tie switches, ensuring accurate fault location in all cases.

By pre-defining priority regions and priorities based on the topology of the distribution network, DOM can be rapidly constructed using the data uploaded by FTUs. This approach substantially simplifies the model and facilitates the subsequent solving process. Furthermore, acting as a universal modeling framework, DOM is completely independent of specific algorithms and solvers. Consequently, it can be seamlessly integrated with various existing methods, consistently delivering performance enhancements across the board.

\section{Implementation and validation of DOM via Coherent Ising Machine
}
Through the theoretical analysis and experimental validation in the preceding sections, the core advantages of the proposed DOM over the original QUBO model have been comprehensively demonstrated. However, given that DOM is a novel, solver-agnostic model, to fully demonstrate its applicability and potential in future active distribution networks, validating its performance on novel non-von Neumann solving paradigms is of profound prospective significance.

Since the fault location problem in distribution networks, as formulated by DOM, is essentially a QUBO model, it is theoretically well-suited for acceleration via quantum computing architectures. However, most current universal gate-model quantum computers are constrained by the limitations of the Noisy Intermediate-Scale Quantum (NISQ) era, such as severe qubit decoherence, limited connectivity, and the requirement for cryogenic environments, which hinder their practical application in large-scale power systems. To bridge this gap and fully demonstrate the execution potential of the proposed DOM, this paper employs Coherent Ising Machine (CIM)\cite{34}—a representative hybrid form of quantum computing device—as the underlying platform, to conduct application tests on physical hardware. Unlike general-purpose gate-model quantum computers, CIM is specifically designed for solving Ising models through the physical evolution of optical spins\cite{35,36,37}. It offers significant advantages in terms of large-scale scalability, high-speed computation, and room-temperature operation, making it a testing platform to validate the massive scalability and computational efficiency of the DOM in real-world complex distribution network tasks. The comparison of various quantum computing architectures is shown in Appendix A.

\subsection{Procedure of Fault Location in Distribution Networks Using CIM}

\begin{figure*}
\centering\includegraphics[width=\linewidth]{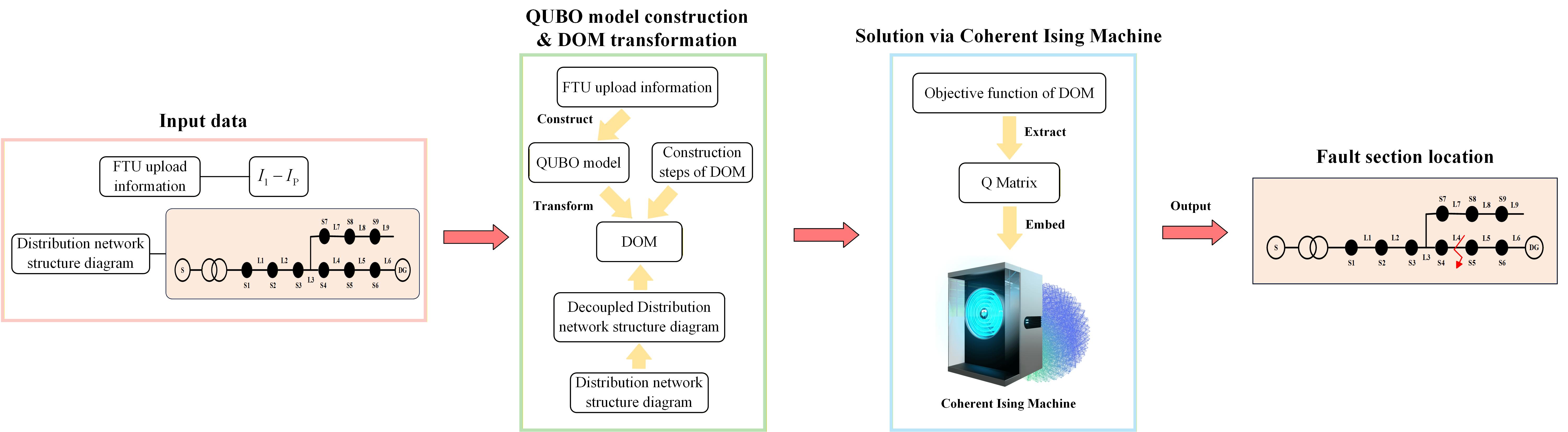}
\caption{Framework of fault location in distribution networks based on DOM-CIM approach.}
\end{figure*}

Distinct from classical bits in conventional computers, CIM employs optical spins (or optical pulses) as its fundamental computational units. Through a continuous physical evolution process, the system naturally relaxes to the ground state of the corresponding Ising Hamiltonian, which precisely corresponds to the optimal solution of the optimization problem. The specific underlying physical principles of CIM are detailed in Appendix B.

Although CIM is a hardware platform specifically designed for solving Ising model, it is inherently capable of solving QUBO problems due to the fundamental mathematical isomorphism between the two formulations\cite{38}. Specifically, the conversion between QUBO and Ising model is achieved through a simple linear transformation: $s_i = 2x_i - 1$ or $x_i = \frac{s_i + 1}{2}$. This maps the binary decision variables $x_i \in \{0, 1\}$ in QUBO model to spin variables $s_i \in \{-1, 1\}$ in Ising model. Under this transformation, the parameters of QUBO $Q$-matrix are precisely translated into Ising coupling matrix $J$ and the bias vector $h$. Consequently, problems formulated as QUBO $Q$-matrix can be successfully solved using CIM. Furthermore, the two Ising parameters ($h$ and $J$) can be integrated into an augmented Ising matrix by introducing an auxiliary variable. The detailed conversion process is provided in Appendix C.

CIM interface is compatible with both QUBO $Q$ matrix and augmented Ising matrix. Prior to matrix submission, users have the flexibility to upload either format, as the mutual transformation between $Q$ matrix and augmented Ising matrix is seamlessly handled by the Kaiwu SDK\cite{39}. If a $Q$ matrix is uploaded, the system automatically completes the conversion to the augmented Ising matrix prior to computation.

Accordingly, the fault location process for distribution networks using the proposed DOM on the CIM hardware can be outlined in the following steps:

\textbf{Step 1:} Input the distribution network topology and FTU upload data (i.e., the current status of the nodes).

\textbf{Step 2}: Calculate the expected state of each node based on the network topology and construct the switching function for each node using both the expected state and FTU data.

\textbf{Step 3:} Construct the QUBO model objective function for fault location in distribution networks based on the switching functions.

\textbf{Step 4:} Convert the QUBO model into DOM, following the QUBO objective function and DOM's construction procedure, and extract the $Q$ matrix.

\textbf{Step 5:} Input the extracted $Q$ matrix into CIM, observe the optical spins output, and use these results as the fault location for the distribution network.

By transforming the QUBO model of fault location in distribution networks into DOM and embedding DOM's $Q$ matrix into CIM, DOM is successfully solved via CIM platform. The framework of fault location based on the proposed DOM evaluated via the CIM hardware (denoted as DOM-CIM for brevity in the figures) is illustrated in Fig. 10.

\begin{table*}
\centering
\caption{Small-scale distribution network fault scenarios for CIM}
\label{Tab2}
\begin{tabular}{cccc}
\hline
Fault scenario & Type of distribution network & Faulty section(s) & DG access status \\
\hline
1 & Decoupled 7 nodes with distributed power & ${L}_{3},{L}_{7}$ & $k=1$ \\
2 & \multirow{2}*{Decoupled 9 nodes with distributed power} & ${L}_{4}$ & \multirow{2}*{$k=1$} \\
3 & ~ & ${L}_{5},{L}_{8}$ & ~ \\
4 & Decoupled 16 nodes with distributed power & ${L}_{14}$ & $k1=1,k2=0$ \\
5 & Decoupled 20 nodes with single power & ${L}_{6}$ & / \\
6 & Decoupled IEEE 33 nodes with distributed power & ${L}_{22}$ & $k1=1,k2=k3=0$ \\
\hline
\end{tabular}
\end{table*}

\subsection{Tests of small-scale distribution network}

To evaluate the practical feasibility of applying CIM to fault location in distribution networks, this paper utilizes CIM to conduct physical real-machine application tests across multiple selected fault scenarios within small-scale distribution networks. The experiments employ the following benchmark network types: a decoupled 7-node distribution network with DG, a decoupled 9-node distribution network with DG, a 16-node distribution network with DG, a decoupled 20-node single-source distribution network, and a decoupled 33-node distribution network with DG. All the corresponding distribution network topologies are derived from previous section of this paper, and the specific test cases are detailed in Tab. 13.

The numbers of variables actually involved in the calculation among the six fault scenarios are 7, 3, 6, 4, 4 and 2, respectively. Although the number of nodes in the distribution network is not small, DOM compresses the number of variables involved in the computation, so that the actual number of variables remains small. This further validates the effectiveness of the DOM.

This paper examines six fault scenarios across 40 trials, totally six solution methods. For each scenario, all methods are evaluated using same $Q$ matrix. The evaluation metrics are accuracy and average solution time. The solution times reported for all methods are strictly confined to their core solving phases. Specifically, CIM solution time solely represents the pure physical evolution time of the underlying hardware, whereas the times for the classical exact solvers and heuristic algorithms strictly represent the CPU execution time of their core search processes. The DOM objective functions are formulated based on the fault scenarios in Tab. 13. Both the construction of the QUBO model (where DOM is used in the experiments and still belongs to the QUBO model class) and the extraction of the Q matrix are implemented using the Kaiwu SDK. Six methods contain: (1) CIM. (2) qbsolv solver (Tabu search). (3) Gurobi solver. (4) Genetic Algorithm(GA). (5) Particle Swarm Optimization(PSO). (6) Simulated Annealing(SA). All classical solvers and heuristic algorithms were executed on a classical computer equipped with an Intel Core i9-13900HX processor, an NVIDIA RTX 4060 GPU, and 16 GB of RAM.

The scikit-opt library for Python 3.8 was used as the platform for the classical algorithms. The parameters for each solver and algorithm are as follows: 

qbsolv solver (Tabu search): Solver\_limit = 47, timeout=2592000s (default).

Gurobi solver: Threads = 0 (default), optimality tolerance (MIPGap)=0\%, timelimit = infinity (default).

GA: Population size = 100, mutation probability = 0.05, max\_iter = 300. 

PSO: Number of particles = 100, inertia weight = 0.8, cognitive learning factor (${c}_{1}$) = 1.5, social learning factor (${c}_{2}$) = 1.5, max\_iter = 300.

SA: Lower temperature bound = 1e-8, initial temperature = 10, Markov chain length = 200, max\_stay\_counter = 100.

The computational results of the six methods are summarized in Tab. 14 and Tab. 15. Given that the problem instances in the six fault scenarios are of very small scale—small enough for the global optima to be obtained directly via exhaustive enumeration—all methods achieve a 100\% accuracy. The fast solution times observed across all methods can be primarily attributed to the dimensionality reduction achieved by the proposed DOM. Furthermore, under the current experimental settings, the CIM hardware demonstrates highly efficient execution, completing the computation in the microsecond range. This indicates that the proposed DOM can be seamlessly integrated with emerging physical platforms like CIM, providing a highly competitive and feasible hardware-accelerated solution for distribution network fault location.

\begin{table*}
\centering
\caption{Computation results of six solution methods (Fault scenario 1-3)}
\begin{tabular}{ccccccc}
\hline
\multirow{2}*{Solution method} & \multicolumn{2}{c}{Fault scenario 1}      & \multicolumn{2}{c}{Fault scenario 2} &
\multicolumn{2}{c}{Fault scenario 3} \\

\cline{2-7}

~&Accuracy/\%  & Time/s & Accuracy/\%  & Time/s              &     Accuracy/\%  & Time/s    \\
\hline
CIM               & \textbf{100}                  & \textbf{0.00089}   & \textbf{100}               & \textbf{0.000053} & \textbf{100}    &\textbf{0.00058}                      \\

qbsolv solver               & 100                 & 0.022   & 100              & 0.018 & 100 &0.0021                          \\

Gurobi solver               & 100                 &0.0010    & 100              &  0.0011& 100 & 0.0022\\

GA                  & 100   & 0.29              &100  & 0.18 &100 &0.27                           \\  

PSO & 100   & 0.22               &100  & 0.13 &100 &0.20                           \\   

SA                 & 100   & 0.12               &100  & 0.086 &100&0.46                          \\  
\hline
\end{tabular}
\end{table*}

\begin{table*}
\centering
\caption{Computation results of six solution methods (Fault scenario 4-6)}
\begin{tabular}{ccccccc}
\hline
\multirow{2}*{Solution method} & \multicolumn{2}{c}{Fault scenario 4}      & \multicolumn{2}{c}{Fault scenario 5} &
\multicolumn{2}{c}{Fault scenario 6} \\
\cline{2-7}

~&Accuracy/\%  & Time/s & Accuracy/\%  & Time/s              &     Accuracy/\%  & Time/s    \\
\hline
CIM               & \textbf{100}                  & \textbf{0.000029}   & \textbf{100}               & \textbf{0.000007} & \textbf{100}    &\textbf{0.000010}                      \\

qbsolv solver               & 100                 & 0.019   & 100              & 0.019 & 100 &0.75                           \\
Gurobi solver & 100   & 0.0040               &100  & 0.0040 &100 &0.0019                          \\  

GA & 100   & 0.20               &100  & 0.21 &100 &0.15                          \\  
PSO & 100   & 0.15               &100  & 0.15 &100 &0.11                          \\   

SA                 & 100   & 0.27               &100  & 0.26 &100&0.14                           \\  
\hline
\end{tabular}
\end{table*}

However, it must be objectively noted that CIM solution time solely represents the pure physical evolution time of the underlying hardware. In a practical end-to-end engineering deployment, since the CIM fundamentally operates by seeking the ground state of an Ising model, the overall system latency inevitably includes additional overheads, such as the QUBO construction, DOM formulation mapping, the parameter conversion from the QUBO to the Ising model, and network communication delays (I/O latency). Therefore, the microsecond-level time reported here should not be interpreted directly as the overall engineering response time.

Furthermore, given the extremely small scale of the test cases presented in Tab. 13, although CIM demonstrates a speed advantage of several orders of magnitude, the absolute solution times of classical solvers and heuristic algorithms remain at a comparably low level. Consequently, when evaluating the practical engineering value of utilizing CIM for fault location in distribution networks, it is essential to comprehensively weigh its underlying microsecond-level acceleration advantages against the relatively high hardware deployment costs at the current stage.

Beyond classical algorithms and solvers, the proposed method is also benchmarked against intelligent optimization algorithms reported in the reference. All algorithms are evaluated on the same test system, namely the USA PG\&E 69 nodes distribution network with distributed generation, as adopted in Ref. \cite{20}. This system comprises 69 nodes and six distributed powers, and its network topology is depicted in Fig. 11. After decoupled, its decoupled diagram is depicted in Fig. 12.

\begin{figure*}
\centering\includegraphics[width=\linewidth]{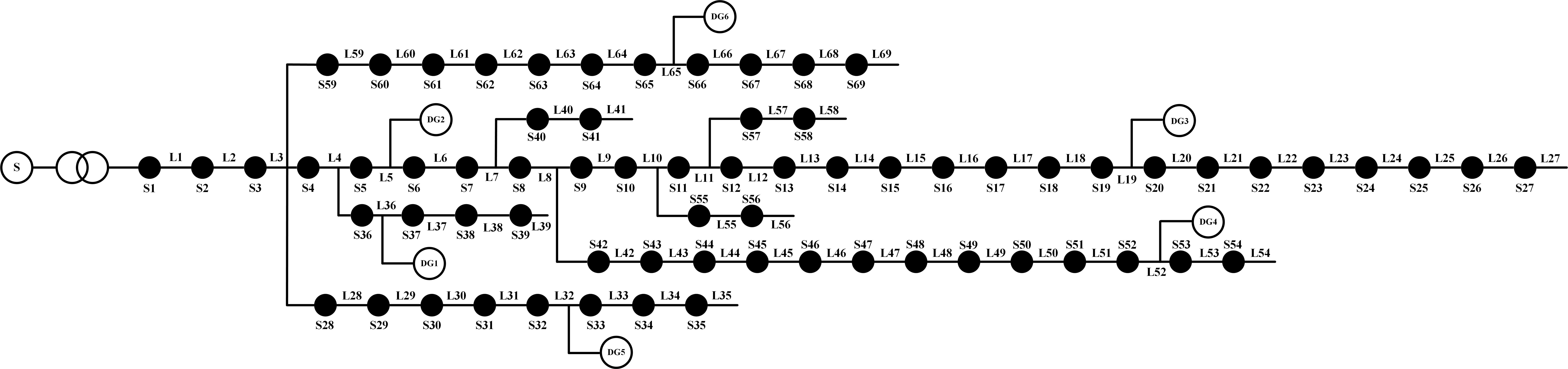}
\caption{Distribution network diagram of USA PG\&E 69 nodes with distributed power.}
\end{figure*}

\begin{figure*}
\centering\includegraphics[width=\linewidth]{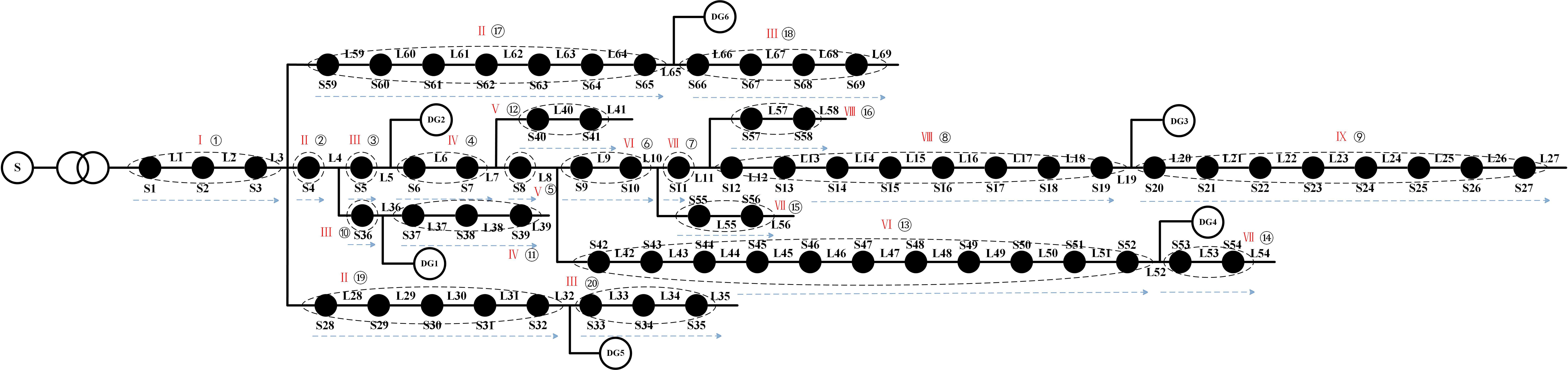}
\caption{Decoupled distribution network diagram of USA PG\&E 69 nodes with distributed power.}
\end{figure*}

The distribution network consists of 20 independent regions, which are grouped into nine priorities. The test case described in Ref. \cite{20} is employed to conduct experiments on CIM, and the resulting fault-location accuracy is compared against that of BABC\cite{20}, BBA\cite{20}, BBBO\cite{20}, BDA\cite{20}, BDE\cite{20}, BPSO\cite{20}, MBPSO\cite{20}, BTLBO\cite{20}, bWOA\cite{20}, JayaX\cite{20}, OBSO\cite{20}, GSK\cite{20}, BGSK\cite{20}, and IBGSK\cite{20}. The fault-location accuracy is evaluated over 100 independent trials, and the corresponding results are presented in Fig. 13.

\begin{figure}
\centering\includegraphics[width=\linewidth]{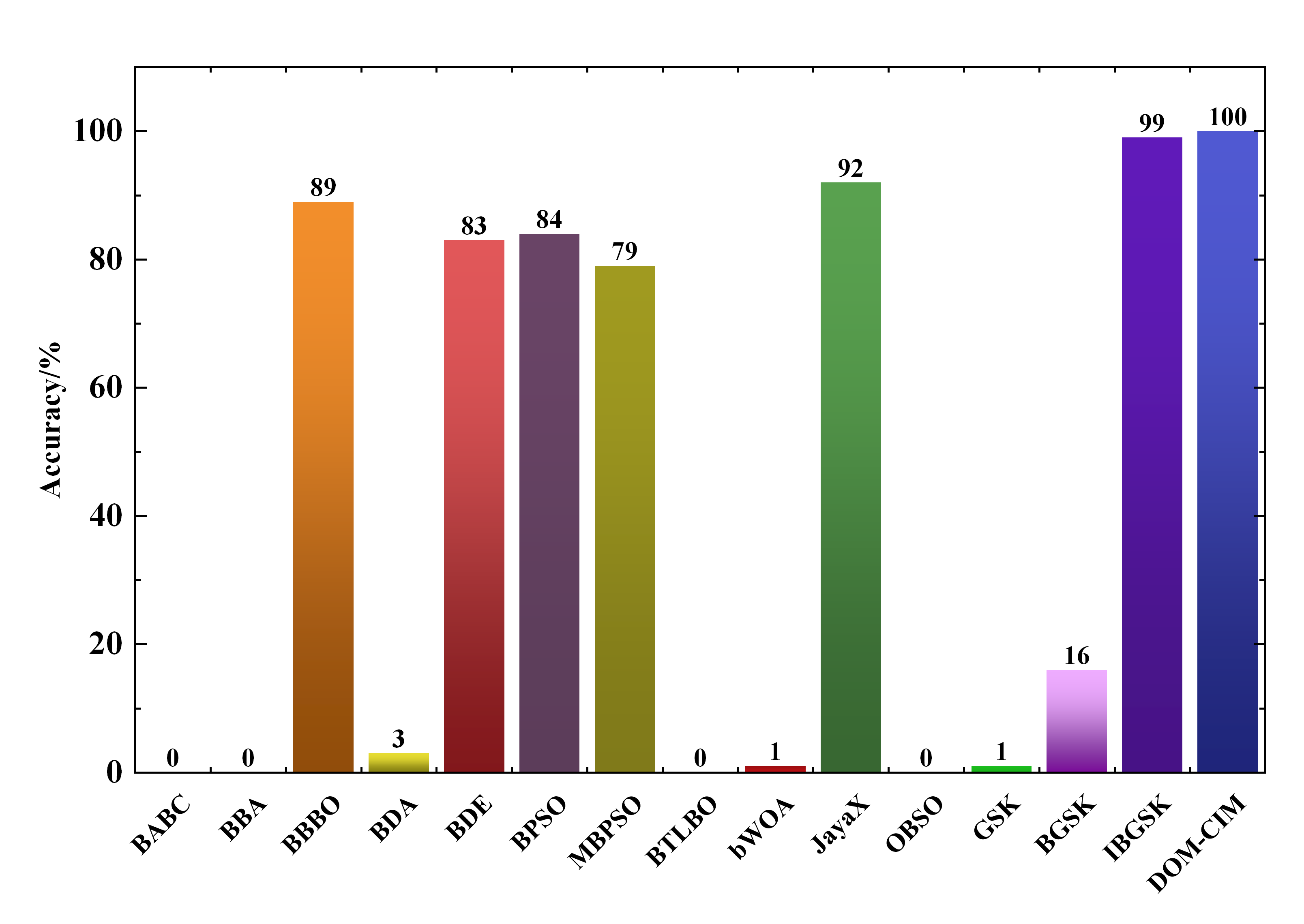}
\caption{Accuracy statistics of the USA PG\&E 69-node distribution network.}
\end{figure}

As illustrated by the experimental results in Fig. 13, the proposed DOM which executed on the CIM hardware consistently maintains a 100\% location accuracy across 100 independent trials. This highly consistent performance indicates excellent compatibility between the proposed DOM and the CIM hardware. While various classical heuristic algorithms exhibit a certain degree of stochastic fluctuations in this case, the results from the physical CIM platform further substantiate the effectiveness of the DOM in mapping complex fault scenarios into hardware-solvable structures. Collectively, the results presented in Tab. 14, Tab. 15 and Fig. 13 verify the mathematical rigor of the mapping logic between the proposed DOM and physical Ising hardware, further demonstrating the structural validity and solver-agnosticism of the proposed DOM.

\subsection{Scalability analysis on large-scale distribution networks}

At present, the vast majority of studies on fault location in distribution networks—whether based on mathematical programming or heuristic algorithms—are confined to testing and validation on small-scale networks (e.g., the standard IEEE 33-node system). Constrained by the high complexity inherent in traditional modeling methodologies and the performance bottlenecks of classical computing power, existing research rarely addresses massive distribution networks approaching the thousand-node scale. To bridge this critical research gap and comprehensively validate the engineering potential of the proposed methodology for future deployment in real-world large-scale distribution networks, this paper extends the solving scale of fault location to a 906-node system.

The 906 nodes test system used in this section is based on the IEEE European Low Voltage Test Feeder provided by the IEEE PES Distribution Systems Analysis Subcommittee. The network consists of 906 low-voltage nodes and 906 sections, exhibiting a typical radial topology. It reflects the actual wiring configuration and operational characteristics of European urban low-voltage distribution networks under 230/400 V and 50 Hz conditions, including long feeders, multiple lateral structures, mixed three-phase and single-phase connections, and pronounced load unbalance.

This test feeder has been widely used in studies on low-voltage power flow analysis, the impact assessment of distributed energy resource integration, and evaluations of electric-vehicle and photovoltaic penetration levels, and is regarded as a representative large-scale benchmark model for low-voltage distribution systems.

In this paper, the 906 nodes feeder is adopted as the benchmark large-scale distribution network, without integrating any distributed power. This massive scenario is utilized to evaluate the scalability of the proposed DOM framework and to demonstrate how its dimensionality-reduction advantages, when coupled with CIM hardware, facilitate the efficient handling of engineering-scale systems with complex network structures. The detailed dataset for this test feeder is available at:
\url{https://cmte.ieee.org/pes-testfeeders/wp-content/uploads/sites/167/2017/08/European_LV_Test_Feeder_v2.zip}. The method for constructing the topology of this distribution network is detailed in Appendix D.

After decoupled, the distribution network is partitioned into 198 independent regions. The experiments consider 14 faulty sections, namely $L35$, $L103$, $L109$, $L120$, $L141$, $L157$, $L267$, $L638$, $L686$, $L720$, $L786$, $L834$, $L870$, and $L906$. It should be emphasized that the simultaneous occurrence of 14 faults is extremely rare in practical distribution networks. Therefore, this specific scenario is intentionally designed to construct a highly challenging, large-scale Q-matrix, aimed at verifying the scalability of DOM in large-scale networks under the premise that the exact number of faulty sections is known. Given the known-$n$ nature of this instance, the iterative workflow of Algorithm 2 is not adopted in this experiment. The practical deployment feasibility of Algorithm 2 in large-scale networks will be explicitly validated through realistic multi-fault scenarios later in this section.

After constructing the fault identification coefficient matrix, the resulting number of decision variables is 249. The evaluation metrics are accuracy and average solution time across 40 trials. The evaluated methods remain identical to those introduced in subsection 6.2; however, specific adjustments were implemented for this large-scale case study. Specifically, the Gurobi solver was evaluated under two distinct configurations: (1) The optimality tolerance (MIPGap) was strictly set to 0\% with no time limit imposed, aiming to record the exact solution time required to reach a certified global optimum; (2) A strict maximum time limit was enforced to evaluate the achieved optimality gap within a constrained timeframe. Furthermore, the parameters of the heuristic algorithms were specifically tuned to accommodate the increased complexity of this large-scale instance. The detailed parameter configurations for all methods are as follows:

qbsolv solver (Tabu search): Solver\_limit = 47, timeout=2592000s (default).

Gurobi solver1: Threads = 0 (default), optimality tolerance (MIPGap)=0\%, timelimit = infinity (default).

Gurobi solver2: Threads = 0 (default), optimality tolerance (MIPGap)=0\%, timelimit = 1s.

GA: Population size = 500, mutation probability = 0.05, max\_iter = 5000. 

PSO: Number of particles = 500, inertia weight = 0.8, cognitive learning factor (${c}_{1}$) = 1.5, social learning factor (${c}_{2}$) = 1.5, max\_iter = 5000.

SA: Lower temperature bound = 1e-8, initial temperature = 10000, Markov chain length = 20000, max\_stay\_counter = 10000.

\begin{table}
\centering
\caption{Computation results for 906 nodes distribution network (without Algorithm 2)}
\begin{tabular}{ccc}
\hline
Solution method & Accuracy/\%  & Time/s \\
\hline
CIM & \textbf{100}  & \textbf{0.036} \\
qbsolv solver& 0  & 119.31 \\
Gurobi solver1 & 100  & 116.00 (gap=0\%) \\
Gurobi solver2 & 100  & 1.00 (gap=36.7990\%)\\
GA & 0  & 1779.24  \\
PSO & 0  & 1924.34 \\
SA & 0  & 598.86 \\

\hline
\end{tabular}
\end{table}

\begin{table}
\centering
\caption{Fault scenarios and computation results for 906 nodes distribution network (based on Algorithm 2)}
\label{Tab1}
\begin{tabular}{ccc}
\hline

 Faulty sections  & \makecell{Number of \\ decision variables} & \makecell{Evolution of $n'$} \\
\hline
 ${L}_{30}$,${L}_{890}$ & 48 & 2 $\rightarrow$ 2  \\
 ${L}_{94}$,${L}_{155}$,${L}_{206}$ & 29 & 3 $\rightarrow$ 3  \\
 ${L}_{120}$,${L}_{264}$,${L}_{470}$,${L}_{862}$ & 69 & 4 $\rightarrow$ 4  \\

\hline
\end{tabular}
\end{table}

As shown in Tab. 16, for the 906 nodes distribution network, the proposed DOM achieves 100\% fault location accuracy when solved by either the CIM or the Gurobi solver, whereas the other four classical methods fail to correctly locate the fault. This demonstrates the scalability and solver-agnosticism of the proposed DOM in large-scale instances. When the MIPGap is strictly fixed, the execution of DOM on the CIM achieves a solution time several orders of magnitude faster than the Gurobi solver. It should be noted that the 116 seconds recorded for Gurobi includes the time required for a rigorous optimality proof, ensuring its result is the exact global optimum. As a representative Ising model solving platform, although the CIM exhibits a distinct advantage in computational speed, its physical solving mechanism inherently remains a heuristic strategy. Consequently, the obtained solutions exhibit stochastic fluctuations, and it lacks the capability to guarantee absolute solution optimality.

On the other hand, when a strict maximum solution time is imposed, although Gurobi's powerful preprocessing mechanisms enable it to successfully locate the true global optimal solution within a strict 1-second time limit, it reports a significant optimality gap of 36.7990\%. In this context, it is necessary to clearly distinguish between the two concepts of 'finding the correct fault location' and 'proving global optimality'. The results indicate that while Gurobi is capable of rapidly finding the correct faulty section (within 1 second), the strong non-convexity of the problem causes it to fall into a predicament of extremely slow convergence when mathematically proving that no better solution exists. It struggles to close the optimality gap within a limited timeframe, which further substantiates the combinatorial explosion dilemma faced by classical computers when tackling large-scale QUBO problems.

To further verify the actual engineering deployment capability of the Algorithm 2 workflow in large-scale distribution networks, additional experiments are supplemented using CIM in this paper, and the specific test cases and their experimental results are shown in Tab. 17. To maximally align with real-world engineering, all instances in Tab. 17 strictly follow the procedure of Algorithm 2 and are iteratively solved under the condition of an unknown number of faulty sections. The experimental results show that, thanks to the dimensionality reduction capability of DOM, the decision variables are still successfully compressed to a very small scale. This enables the solver to complete the iterative matching with extremely high efficiency, and all instances ultimately achieve accurate fault location. This fully demonstrates that the DOM not only has high scalability, but also possesses the deployment conditions for implementation in real-world large-scale distribution networks.

Ultimately, the experiments on the large-scale 906-node distribution network validate the fundamental advantages of the proposed DOM. Crucially, the experimental outcomes demonstrate that the proposed DOM consistently achieves high accuracy and remarkable efficiency across entirely different computing paradigms—ranging from classical solvers like Gurobi to emerging physical hardware platforms (CIM). This cross-platform consistency firmly substantiates that the DOM functions as a highly adaptable, solver-agnostic optimization framework whose mathematical characteristics are not contingent upon any specific hardware acceleration. By effectively mitigating the combinatorial explosion, DOM demonstrates substantial potential for both solver-agnosticism and scalability in large-scale distribution networks. Notably, while current physical CIM hardware is limited to 1000 optical spins, the drastic dimensionality reduction achieved by DOM completely enables the robust solution of distribution networks with a scale significantly exceeding 1000 nodes. Furthermore, although the iterative nature of the deployment-ready workflow in Algorithm 2 inevitably introduces additional computational overhead, the ultra-fast execution time achieved by the proposed DOM on the CIM hardware renders its practical application in real-world large-scale distribution networks highly feasible.

\section{Conclusion \& Prospect}
This paper presents a novel fault location framework for distribution networks by reformulating the problem into a Quadratic Unconstrained Binary Optimization (QUBO) structure and introducing a Decoupled Optimization Model (DOM). The methodology addresses the escalating computational complexity of modern grids and is validated through hardware implementation on the Coherent Ising Machine (CIM). The findings are summarized as follows: (i) The proposed QUBO model systematically eliminates non-linear operators (logical OR and absolute value), ensuring theoretical global optimality and seamless compatibility with high-performance exact solvers such as Gurobi and CPLEX. (ii) As a solver-agnostic architectural innovation, the DOM significantly reduces model complexity by decreasing both the number of variables and the coupling strength, thereby remarkably enhancing performance in multi-section fault scenarios, distorted information handling, and complex topologies with tie-switches. (iii) Experimental validations across diverse computing platforms, including classical solvers and CIM hardware, demonstrate that the proposed DOM functions as a solver-agnostic optimization framework capable of being widely applied across various algorithms and solvers, and even extending to novel computing paradigms based on non-von Neumann architectures. This profound solver-agnostic nature not only provides robust support for the engineering deployment of accurate and rapid fault location in real-world, large-scale distribution networks, but also opens up broader scientific value and promising application prospects for the DOM in future advanced classical optimization algorithms, novel solvers, and next-generation computing hardware.

Although the current workflow of Algorithm 2 ensures accurate fault location when the true number of faulty sections is unknown, the necessity of multiple iterations during practical deployment inevitably impacts localization efficiency. Therefore, future research will focus on eliminating or mitigating the impact of an unknown fault number. Possible directions include: (1) integrating AI-based inference to enable the adaptive estimation of the fault number or its upper bound $n_{max}$; (2) developing more advanced iterative optimization strategies to dynamically adjust the assumed number of faulty sections during the solution process, rather than exhaustively enumerating all possible fault counts, thereby minimizing the number of solver calls and enhancing the efficiency of the deployment-ready workflow; and (3) exploring the introduction of penalty formulations through sparse regularization techniques to fundamentally eliminate the dependency on prior knowledge of the fault number by reformulating the objective function. Furthermore, the core philosophy of DOM will be extended to broader optimization challenges, such as service restoration and network reconfiguration, to support the transition toward next-generation modern power systems.

\clearpage

\begin{appendices}

\setcounter{table}{0}   
\setcounter{figure}{0} 
\setcounter{equation}{0}

\renewcommand{\thetable}{\Alph{section}\arabic{table}}
\renewcommand{\thefigure}{\Alph{section}\arabic{figure}}
\renewcommand{\theequation}{\Alph{section}\arabic{equation}}

\section{Analysis of quantum computing construction schemes}

\begin{table*}
\centering
\caption{Construction schemes of quantum computer}
\begin{tabular}{cc}
\hline
Construction scheme & Advantage/Disadvantage  \\
\hline

 \multirow{2}*{Superconducting\cite{40}} & Advantage: high scalability and fast computation speed\\
 ~                                                    & Disadvantage: requires extremely low temperatures and high costs\\

\multirow{2}*{Trapped-ion\cite{41}} & Advantage: high fidelity of quantum gates and low error rate\\
 ~                                                    & Disadvantage: poor qubit scaling and slower computation speed 
\\

\multirow{2}*{Photonic\cite{42}} & Advantage: low environmental requirements and fast computation speed\\
 ~                                                    & Disadvantage: difficult quantum gates implementation and high costs
\\

\multirow{2}*{Neutral atom\cite{43}} & Advantage: large number of qubits and flexible high connectivity\\
 ~                                                    & Disadvantage: relatively slow gate operation speed and high system complexity
 \\

\multirow{2}*{Topological\cite{44}} & Advantage: strong resistance to noise interference and low error rates\\
 ~                                                    & Disadvantage: requires specific materials and high implementation difficulty
\\

\multirow{2}*{Semiconductor\cite{45}} & Advantage: capable of large-scale integration and with high stability\\
 ~                                                    & Disadvantage: high operational complexity and limited qubit fidelity
\\

\hline
\end{tabular}
\end{table*}


Common quantum computing architectures include superconducting circuits, trapped ions, photonics, neutral atoms, topological qubits, and semiconductors. As detailed in Tab. A1, although these architectures possess distinct advantages, the current Noisy Intermediate-Scale Quantum (NISQ) era remains constrained by limited coherence times and hardware scalability mean that fully error-corrected, large-scale universal quantum computation is still an ongoing pursuit. Consequently, for certain industrial-grade combinatorial optimization problems—such as fault location in extensive distribution networks—the practical application of current gate-model quantum computers remains computationally intensive and technically challenging.

In this context, it should be emphasized that CIM employed in this paper is categorized as a hybrid form of quantum computing device rather than a general-purpose gate-model quantum computer. This comparison of universal architectures serves to highlight their current limitations, thereby justifying the selection of CIM as a more robust, scalable, and room-temperature-operable platform for addressing the computational demands of real-world power systems.

\section{Principles of CIM}
CIM features an integrated system comprising optical and electrical components: the optical system prepares and stores optical spins, while the electrical system handles their control and computation.

As depicted in Fig. B1, the optical system comprises pump pulse preparation, phase-sensitive amplification, and fiber cavity. A femtosecond fiber laser generates pulsed laser, which are subsequently amplified by Erbium-Doped Fiber Amplifier (EDFA). The frequency of the optical pulses is doubled using Periodically Polarized Lithium Niobate (PPLN1) crystal. The doubled pulses are then introduced into a fiber cavity for DOPO, producing light pulses with specific phases and amplitudes, which are referred to as optical spins. These spin states are stored in an optical loop for subsequent computation.

The electrical system consists of a measurement and feedback module that includes Balanced Homodyne Detection (BHD), Field-Programmable Gate Array (FPGA), host computer (PC), and Intensity Modulator (IM). The Ising network is constructed by converting the input Q matrix into an Ising model matrix through PC. This matrix is subsequently uploaded to the FPGA, which controls the optical pulse intensity via the IM. The FPGA facilitates the generation and timed injection of new pulses to enable inter-pulse interactions, then build out the Ising network. Finally, the evolution of the Ising spin chain is facilitated by modulating the pump light intensity near the threshold, which directs the optical pulses toward the Hamiltonian minimum of the Ising model. The final solution of the Ising model, representing the optimal solution to the optimization problem, is determined by measuring the phase of the optical spins at the conclusion of the evolution process.

\begin{figure}
\centering\includegraphics[width=\linewidth]{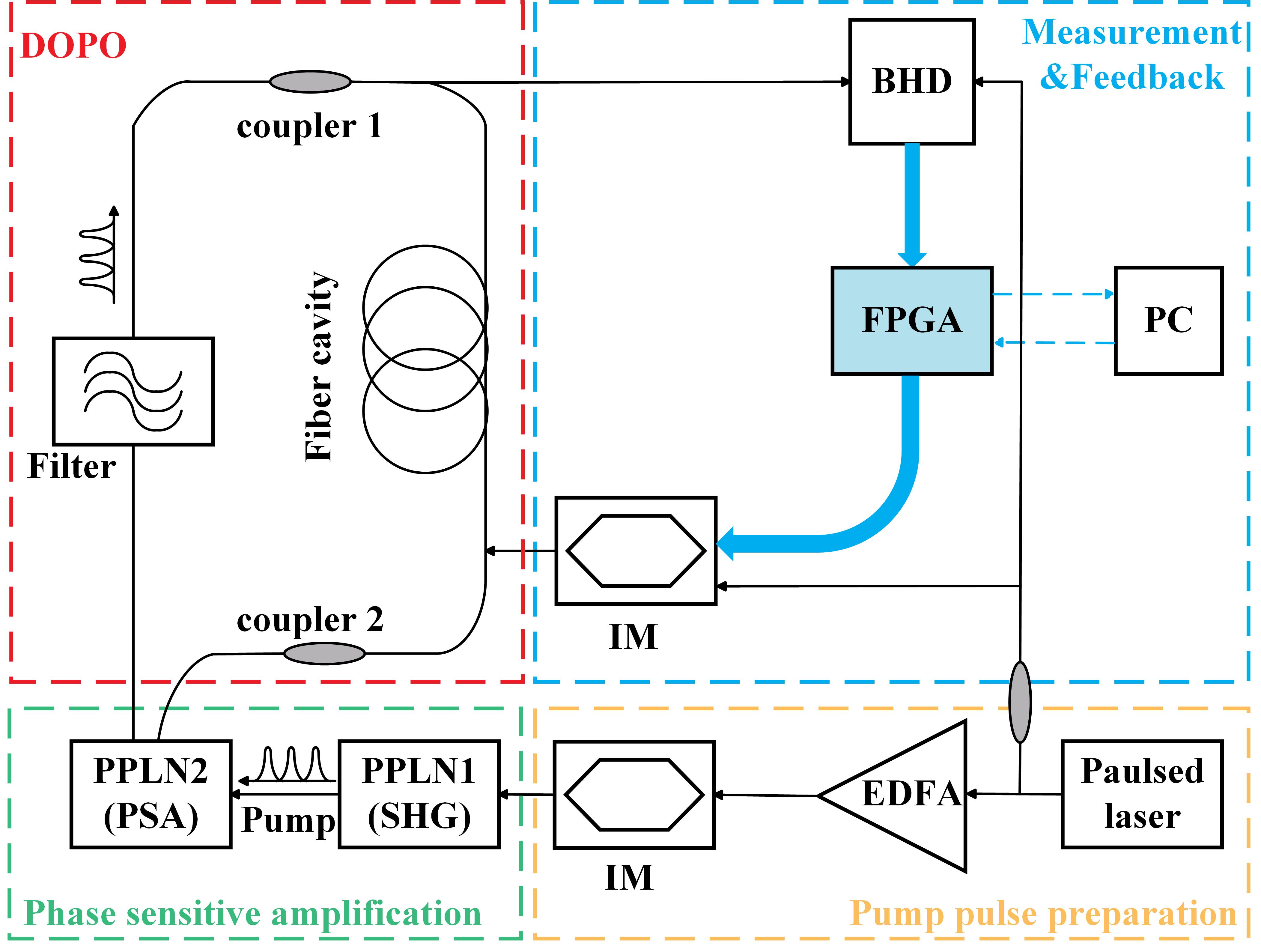}
\caption{Principle diagram of CIM.}
\end{figure}

In essence, the functionality of CIM mirrors that of a programmable network of artificial spins, akin to a one-dimensional Ising spin system. This system comprises multiple interacting electron spins, each constrained to one of two states: "up" or "down", represented as ±1. These spin states correspond to the two possible light phases: 0 and $\pi$. The system evolves naturally toward its lowest energy configuration, which represents its most stable state. The structure of this system is illustrated in Fig. B2. 

\begin{figure}
\centering\includegraphics[width=\linewidth]{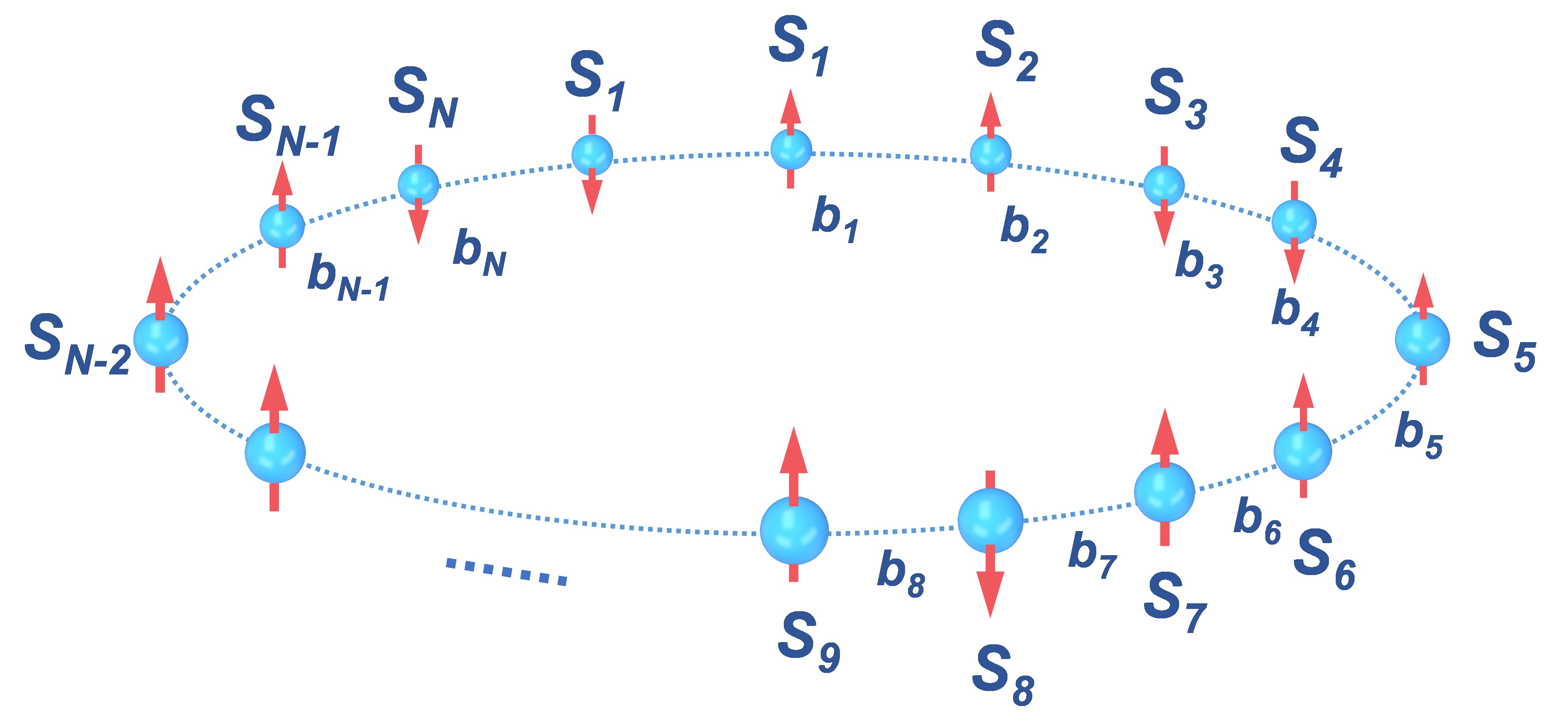}
\caption{One-dimensional Ising spin system.}
\end{figure}

As shown in Fig. B2, $S$ represents an electron, which also functions as a spin variable, where each electron can either spin up or down. The parameter $b$ denotes the coupling strength between adjacent spin variables, determining whether the interaction between neighboring spins is aligned or anti-aligned. The coupling of spin variables drives the system’s energy toward its lowest state, thereby providing the optimal solution for the Ising problem.

\section{Transformation from QUBO to Ising model.}
First, we present the general formulations of the QUBO and Ising model. The QUBO model is defined over binary variables $x_i \in \{0, 1\}$ as Eq. (C.1):

\begin{equation}
    f(x) = \sum_{i=1}^{N} Q_{ii} x_{i} + \sum_{1 \le i < j \le N} Q_{ij} x_{i} x_{j}
\end{equation}

where ${x}_{i}$ represents a 0-1 binary variable, ${Q}_{ii}$ and ${Q}_{ij}$ represent the linear and quadratic coefficients of the QUBO model, respectively, and $N$ is the number of variables.

The Hamiltonian of Ising model defined over spin variables $s_i \in \{-1, 1\}$ as Eq. (C.2):

\begin{equation}
H=\sum_{i=1}^{N}{h}_{i}{s}_{i}+\sum_{1 \le i < j \le N}{J}_{ij}{s}_{i}{s}_{j}
\end{equation}

where $s_i \in \{-1, 1\}$ represents the spin variable, $J_{ij}$ represents the coupling strength between spins, and $h_i$ denotes the local bias. 

The transformation between the QUBO and Ising models is achieved through the following linear mapping in Eq. (C.3):

\begin{equation}
x_i = \frac{s_i + 1}{2}
\end{equation}

Substituting Eq. (C.3) into Eq. (C.1), we expand the linear and quadratic terms respectively:

\textbf{Expansion of the linear term:}

\begin{equation}
Q_{ii} x_i = Q_{ii} \left( \frac{s_i + 1}{2} \right) = \frac{Q_{ii}}{2} s_i + \frac{Q_{ii}}{2}
\end{equation}

\textbf{Expansion of the quadratic term:}

\begin{equation}
\begin{split}
Q_{ij} x_i x_j = Q_{ij} \left( \frac{s_i + 1}{2} \right) \left( \frac{s_j + 1}{2} \right) \\
= \frac{Q_{ij}}{4} s_i s_j + \frac{Q_{ij}}{4} s_i + \frac{Q_{ij}}{4} s_j + \frac{Q_{ij}}{4}
\end{split}
\end{equation}

When utilizing CIM, the ${Q}$ matrix is assumed to be an upper-triangular matrix by default. Under this assumption, by substituting $x_i = \frac{s_i + 1}{2}$ into Eq. (C.1), expanding the expression, and grouping like terms, we obtain the complete Ising model Hamiltonian in terms of the spin variables $s_i \in \{-1, 1\}$, as shown in Eq. (C.6):

\begin{equation}
\begin{split}
H &= \sum_{1 \le i < j \le N} \frac{Q_{ij}}{4} s_i s_j \\
  &\quad + \sum_{i=1}^{N} \left[ \frac{Q_{ii}}{2} + \frac{1}{4} \left( \sum_{1 \le j < i} Q_{ji} + \sum_{i < j \le N} Q_{ij} \right) \right] s_i \\
  &\quad + \left( \sum_{i=1}^{N} \frac{Q_{ii}}{2} + \sum_{1 \le i < j \le N} \frac{Q_{ij}}{4} \right)
\end{split}
\end{equation}

Eq. (C.6) consists of three terms: the coupling term (quadratic) and the bias term (linear), which correspond to the parameters $J$ and $h$ respectively, followed by a constant energy offset. Because the constant term merely shifts the value of the Hamiltonian uniformly without altering the spin configuration of its ground state, it does not affect the system's search for the optimal solution. Furthermore, since the physical evolution of the CIM aims to find the ground-state spin distribution rather than calculating the exact Hamiltonian value, this constant term can be safely neglected during the system's evolution. The corresponding relationships between the parameters $h$ and $J$ and the elements of the $Q$ matrix are given by Eq. (C.7) and Eq. (C.8), respectively:

\begin{equation}
h_i = \frac{Q_{ii}}{2} + \frac{1}{4} \left( \sum_{1 \le j < i} Q_{ji} + \sum_{i < j \le N} Q_{ij} \right)
\end{equation}

\begin{equation}
J_{ij} = \frac{Q_{ij}}{4} \quad (1 \le i < j \le N)
\end{equation}

For comparison, if the QUBO model is formulated using a symmetric matrix rather than an upper-triangular one, the corresponding Ising parameters would be simplified as $h_i = \frac{1}{2} \sum_{j=1}^{N} Q_{ij}$ and $J_{ij} = \frac{Q_{ij}}{2} $ ($i \neq j$).

Furthermore, since CIM requires a unified $Q$ matrix or Ising matrix as input rather than separate $h$ and $J$, these parameters must be transformed into a single matrix format. In the QUBO model, the binary variables satisfy $x^2 = x$, which allows the linear terms to be directly represented by the diagonal elements of the matrix. However, in the Ising model, the spin variables satisfy $s^2 = 1$, meaning the linear bias $h$ cannot be directly placed on the main diagonal. To unify $h$ and $J$ into a single Ising matrix, we introduce an auxiliary spin variable strictly fixed to $s_0 = 1$. By introducing this additional auxiliary variable, Eq. (C.2) can be rewritten as Eq. (C.9):

\begin{equation}
H=\sum_{i=1}^{N}{h}_{i}{s}_{0}{s}_{i}+\sum_{1 \le i < j \le N}{J}_{ij}{s}_{i}{s}_{j}
\end{equation}

Similar to the matrix formulation of the QUBO model, $f(x) = x^TQx$, we can rewrite Eq. (C.9) in the form of Eq. (C.10):

\begin{equation}
\begin{split}
&H={s}^{T}A{s}=\sum_{i=0}^{N}\sum_{j=0}^{N}{A}_{ij}{s}_{i}{s}_{j}\\
&=\sum_{i=0}^{N}{A}_{ii}{s}_{i}^{2}+\sum_{j=1}^{N}({A}_{0j}+{A}_{j0}){s}_{0}{s}_{j}+\sum_{1 \le i < j \le N}({A}_{ij}+{A}_{ji}){s}_{i}{s}_{j}
\end{split}
\end{equation}

In Eq. (C.10), the three components represent the constant offset, the linear bias terms, and the quadratic interaction terms, respectively. Here, $s$ denotes the augmented spin vector after incorporating the auxiliary variable $s_0=1$, and $A$ is the corresponding augmented Ising matrix, which serves as the actual input for the hardware solver. If the original $Q$ matrix has a dimension of $N \times N$, the augmented spin vector $s$ will have a dimension of $(N+1)$, and $A$ will be a symmetric matrix of size $(N+1) \times (N+1)$.

Since $A$ is a symmetric matrix, it satisfies $A_{ij} + A_{ji} = 2A_{ij}$. Additionally, the spin variables satisfy $s_i^2 = 1$. As the constant term can still be safely neglected, we set $A_{ii} = 0$. Consequently, Eq. (C.10) can be simplified to Eq. (C.11):

\begin{equation}
H=\sum_{j=1}^{N}({A}_{0j}+{A}_{j0}){s}_{0}{s}_{j}+\sum_{1 \le i < j \le N}2{A}_{ij}{s}_{i}{s}_{j}
\end{equation}

The model remains mathematically identical to Eq. (C.1) upon introducing the auxiliary spin variable $s_0=1$. Therefore, by comparing Eq. (C.9) with the original Ising formulation in Eq. (C.2), the following relations can be established:

\begin{equation}
A_{0j} = h_j / 2
\end{equation}

\begin{equation}
A_{ij} = J_{ij} / 2\ (i\neq j)
\end{equation}

Based on these relations, the general formulation of the desired augmented Ising matrix $A$, expressed in terms of $h$ and $J$, is obtained as shown in Eq. (C.14):

\begin{equation}
\mathbf{A} = 
\begin{bmatrix}
0 & \frac{h_1}{2} & \frac{h_2}{2} & \dots & \frac{h_N}{2} \\
\frac{h_1}{2} & 0 & \frac{J_{12}}{2} & \dots & \frac{J_{1N}}{2} \\
\frac{h_2}{2} & \frac{J_{12}}{2} & 0 & \dots & \frac{J_{2N}}{2} \\
\vdots & \vdots & \vdots & \ddots & \vdots \\
\frac{h_N}{2} & \frac{J_{1N}}{2} & \frac{J_{2N}}{2} & \dots & 0
\end{bmatrix}
\end{equation}

In summary, we have fully derived the mapping from the QUBO matrix to the Ising matrix ($Q \rightarrow A$). The specific procedure involves first determining the Ising parameters $h$ and $J$ through the correspondences defined in Eq. (C.7) and Eq. (C.8), and then substituting them into Eq. (C.14) to obtain the final CIM-compatible Ising matrix.

\textbf{A simple example:}

We illustrate the transformation from the $Q$ matrix to the Ising matrix with a simple example. The $Q$ matrix (upper-triangular matrix) with size of $3 \times 3$ is:

\begin{equation}
\begin{bmatrix} 
2 & 4 & 4 \\ 
0 & 4 & 8 \\ 
0 & 0 & 6 
\end{bmatrix}
\end{equation}

Calculate each element of $h$ and $J$ based on Eqs (C.7) and (C.8): $h_1 = \frac{Q_{11}}{2} + \frac{Q_{12} + Q_{13}}{4} = \frac{2}{2} + \frac{4+4}{4} = 1 + 2 = 3$, $h_2 = \frac{Q_{22}}{2} + \frac{Q_{12}+Q_{23}}{4} = \frac{4}{2} + \frac{4+8}{4} = 2 + 3 = 5$, $h_3 = \frac{Q_{33}}{2} + \frac{Q_{13}+Q_{23}}{4} = \frac{6}{2} + \frac{4+8}{4} = 6$, $J_{12} = \frac{Q_{12}}{4} = \frac{4}{4} = 1$, $J_{13} = \frac{Q_{13}}{4} = \frac{4}{4} = 1$, $J_{23} = \frac{Q_{23}}{4} = \frac{8}{4} = 2$.

By substituting the derived $h$ and $J$ values into Eq. (C.14), the resulting $4 \times 4$ Ising matrix is obtained as:

\begin{equation}
\begin{split}
&\mathbf{A} = 
\begin{bmatrix}
0 & \frac{h_1}{2} & \frac{h_2}{2}  & \frac{h_3}{2} \\
\frac{h_1}{2} & 0 & \frac{J_{12}}{2}  & \frac{J_{13}}{2} \\
\frac{h_2}{2} & \frac{J_{12}}{2} & 0  & \frac{J_{23}}{2} \\
\frac{h_3}{2} & \frac{J_{13}}{2} & \frac{J_{23}}{2} & 0
\end{bmatrix} \\
&=\begin{bmatrix}
0 & 3/2 & 5/2  & 3 \\
3/2 & 0 & 1/2  & 1/2 \\
5/2 & 1/2 & 0  & 1 \\
3& 1/2 & 1 & 0
\end{bmatrix}\\
\end{split}
\end{equation}

Furthermore, using this simple example, an enumeration verification is performed to demonstrate that the QUBO objective function and the corresponding Ising Hamiltonian share the exact same minimum points (optimal solutions). According to Eq. (C.6), the constant term generated during the transformation from the QUBO objective function to the Ising Hamiltonian is given by:

\begin{equation}
\begin{split}
C&=\sum_{i=1}^{N} \frac{Q_{ii}}{2} + \sum_{1 \le i < j \le N} \frac{Q_{ij}}{4}\\
&=\frac{Q_{11} + Q_{22} + Q_{33}}{2} + \frac{Q_{12} + Q_{13} + Q_{23}}{4}\\
&=\frac{2 + 4 + 6}{2} + \frac{4 + 4 + 8}{4}=10
\end{split}
\end{equation}

We can enumerate all 8 possible states formed by the 3 variables and compare the calculated results in Tab. C1.

\begin{table*}[htbp]
\setcounter{table}{0}
\centering
\caption{Enumeration verification of the QUBO-to-Ising transformation for the 3-variable example.}
\label{tab:enumeration_verification}
\begin{tabular}{ccccc}
\hline
QUBO State ${x}$ & Ising State ${s}$ & QUBO Value $f(x)$ & Ising Value $H(s)$ & Difference $f(x) - H(s)$ \\ \hline
\textbf{(0, 0, 0)} & \textbf{(-1, -1, -1)} & \textbf{0}  & \textbf{-10} & \textbf{10} \\
(1, 0, 0) & (1, -1, -1) & 2  & -8 & 10 \\
(0, 1, 0) & (-1, 1, -1) & 4  & -6 & 10 \\
(0, 0, 1) & (-1, -1, 1) & 6  & -4 & 10 \\
(1, 1, 0) & (1, 1, -1)  & 10 & 0  & 10 \\
(1, 0, 1) & (1, -1, 1)  & 12 & 2  & 10 \\
(0, 1, 1) & (-1, 1, 1)  & 18 & 8  & 10 \\
(1, 1, 1) & (1, 1, 1)   & 28 & 18 & 10 \\ \hline
\end{tabular}
\end{table*}

As can be clearly seen from Tab. C1, there is an identical constant difference (10) between the function values of the two models across all corresponding states. Furthermore, both models achieve their global minimum—representing the optimal solution—at state $(0,0,0)$ and its corresponding state $(-1,-1,-1)$.

\section{Topology construction process of IEEE European Low Voltage Test Feeder.}

IEEE European Low Voltage Test Feeder, its original dataset archive (European\_LV\_Test\_Feeder\_v2.zip) provides comprehensive engineering configurations of the system, including load profiles, transformer specifications, geographical coordinates of the nodes, and electrical parameters of the lines. Traditionally, this standard benchmark system has been predominantly applied in scenarios such as time-series power flow calculations, three-phase unbalance analysis, and hosting capacity evaluations for the integration of distributed energy resources.

In the context of fault location in distribution networks, the network topology depends strictly on logical connectivity (i.e., the upstream and downstream relationships between nodes) and is irrelevant to specific geographical distances and electrical parameters. Consequently, during the topology generation phase, we exclusively extracted the Lines.csv file—which documents the line connection relationships—from the dataset archive. By reading the row[Bus1] (start node) and row[Bus2] (end node) data fields within this file, the original 906-bus physical power grid was abstracted into a radial network topology comprising 906 nodes and 906 sections, serving as the foundational distribution network topology for experiments. 

Given the inherent radial topology of distribution networks, the indexing sequence can directly reflect the upstream and downstream relationships among nodes. Furthermore, in fault location calculations, it is imperative that nodes within each independent region of the constructed DOM are assigned continuous indices; otherwise, the extracted $Q$ matrix will exhibit a scattered structure. Consequently, the original discrete IDs in the \textit{Lines.csv} file cannot be utilized directly, necessitating a re-indexing process via Depth-First Search (DFS). The specific steps are detailed as follows:

\textbf{Step 1:} Adjacency List Construction: Based on the line connection information (start and end nodes) extracted from the Lines.csv file, the algorithm first constructs an adjacency list for the 906-bus distribution network. This data structure functions as a mapping dictionary: each unique Bus ID acts as a key, and its corresponding value is a direct array containing the Bus IDs of all its immediate neighboring nodes. This adjacency list exclusively records the pure topological connectivity among the nodes, providing an efficient lookup mechanism for the subsequent pathfinding process.

\textbf{Step 2:} Deterministic Node Re-indexing based on DFS: The original node indices (Bus IDs) in the dataset are discrete and fail to reflect the top-down radial characteristics of the distribution network. Consequently, the algorithm designates the node with Bus ID = 1 as the first node ($S_1$, which is directly connected to the upstream power source) and initiates DFS traversal across the entire network. To guarantee the absolute reproducibility of the re-indexing process—ensuring that the exact same topology can be replicated—a strict indexing rule is enforced: When the DFS visits a node for the first time, it immediately assigns the node a new, continuous integer index (incrementing from 1 to 906) based on the exact sequence of visitation. Subsequently, upon encountering a coupling node, the algorithm queries the previously constructed adjacency list to retrieve the original Bus IDs of all unvisited adjacent nodes. These nodes are then sorted in ascending order to determine the exploration priority. Following the core principle of DFS, the algorithm prioritizes advancing along the path with the smallest Bus ID. Only when the path has been exhaustively explored (i.e., reaching the terminal end) does the algorithm backtrack to the most recent coupling node, enter the path with the next highest priority, and resume the incremental numbering. In this way, the topological numbering of the distribution system conforms to the standard practices typically employed in distribution network fault location.

The specific procedure of the deterministic topological mapping and re-indexing is summarized in Algorithm 3. Furthermore, the standardized adjacency list ($dfs\_adj$) output by this algorithm serves as the unified mathematical foundation for subsequent modeling. Based on this standardized output, the logical topology diagram of the distribution network can be directly visualized. The distribution network diagram of the 906 nodes is provided as supplementary material.

\begin{algorithm}
\caption{Generation of distribution network topology via deterministic DFS re-indexing}
\begin{algorithmic}[1]
\renewcommand{\algorithmicrequire}{\textbf{Input:}}

\Require Lines.csv dataset $\boldsymbol{L}$, source bus $\boldsymbol{r}$, total number of nodes $\boldsymbol{q}$.

\State Initialize an empty mapping dictionary $\boldsymbol{Adj}$ (Bus ID $\rightarrow$ List of Original Neighbor IDs), empty mapping dictionary $\boldsymbol{dfs\_index}$, empty mapping dictionary $\boldsymbol{dfs\_adj}$, empty set $\boldsymbol{Visited}$, empty list $\boldsymbol{dfs\_order}$.
\For{each row in $L$ } //construct adjacency list
    \State $u$ = row.Bus1, $v$ = row.Bus2
    \State Add $v$ to $Adj[u]$, add $u$ to $Adj[v]$
\EndFor

\Function {$DFS$}{$u$}
\State Add $u$ to \textit{Visited}
\State $DFS\_Order.append(u)$ //record the visitation sequence
\State $neighbors = \{v \mid v \in Adj[u] \ and \  v \notin Visited \} $
\State $neighbors.sort()$ //ascending order

\For {each $v$ in $neighbors$}
    \If{$v \notin Visited$}
        \State \textit{DFS(v)}
    \EndIf
\EndFor
\EndFunction

\State $DFS(r)$
\For{$i, bus$ \textbf{in enumerate}($dfs\_order$)} 
    \State $dfs\_index[bus] = i + 1$;
\EndFor

\For{each $u \in Adj.keys()$} 
    \State $u_{new} = dfs\_index[u]$;
    \State $dfs\_adj[u_{new}] = \{dfs\_index[v] \mid v \in Adj[u]\}$;
\EndFor

\renewcommand{\algorithmicensure}{\textbf{Output:}}
\Ensure Adjacency list $dfs\_adj$, and mapping dictionary $dfs\_index$.
\end{algorithmic}
\end{algorithm}

\end{appendices}

\section*{Acknowledgments}
This work was supported by National Natural Science Foundation of China (62402307). The Coherent Ising Machine employed in the experimental platform of this study was provided by Beijing QBoson Quantum Technology Company, with significant support from Beijing QBoson Quantum Technology staff. Jiawei Lu thanks Zhihang Liu for valuable and useful discussions that improved this work.

\bibliographystyle{elsarticle-num}
\bibliography{Manuscript}

\end{document}